\documentclass[11pt,a4paper]{article}
\usepackage[T1]{fontenc}
\usepackage[utf8]{inputenc}
\usepackage{lmodern}
\usepackage[a4paper,margin=27mm,headheight=15pt]{geometry}
\usepackage{amsmath,amssymb,amsthm,mathtools}
\usepackage{booktabs,tabularx,array,float}
\usepackage{enumitem}
\usepackage{microtype}
\usepackage{xurl}
\usepackage[numbers,sort&compress]{natbib}
\usepackage{xcolor}
\usepackage[unicode,colorlinks=true,linkcolor=blue!35!black,
  citecolor=blue!35!black,urlcolor=blue!35!black]{hyperref}
\usepackage[nameinlink,noabbrev]{cleveref}
\hypersetup{bookmarksdepth=3}
\usepackage{fancyhdr}
\hypersetup{
 pdftitle={Probabilistic PCF in the Full Scott Model: Full Abstraction, Type Isomorphisms, and Definability},
 pdfauthor={Yuxu Chen},
 pdfsubject={Program equality, classification of type domains, and effective definability},
 pdfkeywords={probabilistic PCF, continuous domains, full abstraction, type-domain classification, effective definability, sequential profiles, effective categories}
}
\setlist{topsep=4pt,itemsep=2pt,parsep=0pt,leftmargin=*}
\setlist[enumerate]{label=\textup{(\roman*)}}
\numberwithin{equation}{section}
\theoremstyle{plain}
\newtheorem{theorem}{Theorem}[section]
\newtheorem{lemma}[theorem]{Lemma}
\newtheorem{proposition}[theorem]{Proposition}
\newtheorem{corollary}[theorem]{Corollary}
\theoremstyle{definition}
\newtheorem{definition}[theorem]{Definition}
\theoremstyle{remark}
\newtheorem{remark}[theorem]{Remark}
\newcommand{\N}{\mathbb N}
\newcommand{\R}{\mathbb R}
\newcommand{\Vsub}{\mathcal V_{\leq 1}}
\newcommand{\den}[1]{\mathopen{[\![}#1\mathclose{]\!]}}
\newcommand{\ctxeq}{\mathrel{\simeq_{\mathrm{ctx}}}}
\newcommand{\ctxleq}{\mathrel{\preceq_{\mathrm{ctx}}}}
\newcommand{\id}{\mathrm{id}}
\newcommand{\PurePCFX}{X}
\newcommand{\PurePCFCone}{C}
\newcommand{\PurePCFComplex}{\mathbb C}
\newcommand{\PurePCFLfp}{\operatorname{lfp}}
\newcommand{\PurePCFId}{\mathrm{id}}

\newcommand{\PurePCFCoin}{\mathsf{coin}}
\newcommand{\PurePCFFix}{\mathsf{fix}}
\newcommand{\PurePCFSucc}{\mathsf{succ}}
\newcommand{\PurePCFIf}[3]{\mathsf{if}(#1,#2,#3)}
\newcommand{\PurePCFNum}[1]{\underline{#1}}
\newcommand{\doi}[1]{\href{https://doi.org/#1}{doi:\nolinkurl{#1}}}

\title{Probabilistic PCF in the Full Scott Model:\\
Full Abstraction, Type Isomorphisms, and Definability}
\author{Yuxu Chen\\[3pt]\small School of Mathematics, Sichuan University}
\date{5 December 2026}
\begin{document}
\maketitle

\begin{abstract}
We interpret call-by-name probabilistic PCF over subdistributions on
the natural numbers, using all Scott-continuous maps at arrow types.
At every simple type two terms have equal denotations exactly when all
closing contexts give them the same probability of returning zero.
The proof converts a distinction at an arbitrary Scott input into a
finite dyadic polynomial test, by a reflection theorem for countable
recursive systems. Order reflection for closed terms holds exactly
through first order. A second-order pair is strictly ordered by the
contextual preorder and has incomparable Scott denotations.
The order of a type carrier determines its unordered argument tree
with multiplicities. Effective tables of query histories characterize
program denotations at every Scott environment. They support computable
substitution, currying and parameterized recursion. Under the promise
of legal names, extensional equality at closed ground type is
\(\Pi^0_2\)-complete.
\end{abstract}


\begingroup\small
\tableofcontents
\endgroup
\clearpage

\section{Introduction}\label{sec:introduction}

A context can supply a program only with arguments expressible in its
language. Equality in a full Scott function space quantifies over a
larger class of arguments. For deterministic PCF, these two tests of
equality already differ at higher types~\cite[Section~4]{plotkin77}.
We compare them for call-by-name probabilistic PCF (pPCF) with rational
coins, a predecessor-binding conditional and general recursion. Following
Rennela~\cite[Sections~3--4]{rennela20}, we interpret its types by
\[
 X=\Delta_{\N}=\left\{x\in[0,1]^{\N}:\sum_n x_n\leq1\right\},
 \qquad D_\iota=X,\qquad D_{\sigma\to\tau}=[D_\sigma\to D_\tau].
\]
The order on \(X\) is coordinatewise, and the exponential contains
all Scott-continuous maps, ordered pointwise.

For this language, Ehrhard, Pagani and Tasson proved equational full
abstraction in probabilistic coherence spaces
(PCS)~\cite[Theorems~24, 27 and~28]{ept18}. There the functions are
given by nonnegative power series. Crubill\'e identified the corresponding
power-series representation for stable functions on discrete
cones~\cite{crubille18}. The full Scott exponential also contains
the map \(x\mapsto\mathbf1_{\{x_0>0\}}\delta_0\), which has a jump
along \(t\mapsto t\delta_0\). A proof for the full exponential must turn
a distinction at an arbitrary Scott input into a program test.

Our proof reduces a distinction to two outputs of a countable recursive
system with finitely many first-order function parameters. If some
Scott instantiation separates the outputs, a finite dyadic polynomial
instantiation separates them as well. Independent sampling implements
the latter in pPCF. The countable reflection argument and its
application to equational full abstraction grew out of joint work
with Hui Kou and Zhenchao Lyu. For order, a second-order counterexample
adapts Goubault-Larrecq's obstruction~\cite[Proposition~8.5]{gl15}.
Two maps polynomial in the ground coordinate witness strict inequalities
in opposite directions at the two inputs.
Definable retractions carry the counterexample to every higher type.

For a nonempty pointed dcpo \(D\) with sober Scott topology, the order
of \([D\to X]\) determines \(D\) up to isomorphism. At a type carrier
\(D\) is a finite product of argument domains. Recovering these
factors recursively identifies the type tree. Comparing two given
types therefore requires only a finite tree comparison. Recognition
among arbitrary posets additionally quantifies over real scales and
probability bounds. On a fixed carrier, effective tables of finite
interaction histories characterize definability at every Scott input.

Section~\ref{sec:language} establishes the operational and denotational
conventions and recalls ground adequacy. Section~\ref{sec:full-abstraction}
uses the reflection theorem of Appendix~\ref{sec:reflection} to obtain
a definable separating context. The definability results in
Section~\ref{sec:effectivity} reuse finite samplers and retractions
from Section~\ref{sec:full-abstraction} and are independent of
reflection. Table~\ref{tab:four-levels} locates the results.

\begin{table}[H]
\centering\small
\setlength{\tabcolsep}{4pt}
\renewcommand{\arraystretch}{1.15}
\caption{Results for the full Scott interpretation.}
\label{tab:four-levels}
\begin{tabularx}{\textwidth}{@{}>{\raggedright\arraybackslash}p{.22\textwidth}>{\raggedright\arraybackslash}X>{\raggedright\arraybackslash}p{.19\textwidth}@{}}
\toprule
Question & Characterization & Main result\\
\midrule
Program comparison & Equality at all types. For closed terms, order agrees exactly through first order. &
Theorem~\ref{pure-pcf:thm:efa}, Corollary~\ref{ord:exact-type-boundary}\\
Type isomorphism & The carrier order recovers the argument tree. Finite type isomorphism is decidable. &
\S\S\ref{sec:l4-type-domains}--\ref{sec:carrier-recognition}\\
Definability & Uniformly left-c.e. coordinates at ground type. Effective sequential profiles at all types. &
\S\S\ref{sec:l4-points}--\ref{sec:sequential-definability}\\
Effective operations & Faithful interpretation in \(\omega\mathbf{FVA}\). Computable operations on names. Closed ground equality is \(\Pi^0_2\)-complete on legal names. &
\S\ref{sec:l4-effective-category}\\
\bottomrule
\end{tabularx}
\end{table}

\section{Operational semantics and the Scott model}\label{sec:language}\label{pure-pcf:sec:language}

For a closed ground term \(M\), evaluation gives a probability of
returning each numeral \(n\), while the Scott interpretation gives a
vector \(\den M\). Computational adequacy identifies the two quantities,
\(\Pr(M\Downarrow n)=(\den M)_n\). We define both sides using the
syntax of Rennela~\cite[Section~3]{rennela20} and the weak-head
reductions of Ehrhard, Pagani and Tasson~\cite[Sections~1.1--1.2]{ept18}.

\subsection{Typed terms and weak-head reduction}\label{sec:syntax}\label{sec:operational}

The ground type \(\iota\) is the type of natural-number computations.
The type \(\sigma\to\tau\) is the type of functions taking an argument
of type \(\sigma\) and returning a result of type \(\tau\).
Types and terms are generated by
\[
\begin{aligned}
 \sigma,\tau&::=\iota\mid\sigma\to\tau,\\
 M,N&::=x\mid\PurePCFNum n\mid\PurePCFCoin(p)\mid\PurePCFSucc(M)
       \mid\PurePCFIf{M}{P}{z.Q}\mid\lambda x^\sigma.M
       \mid MN\mid\PurePCFFix_\sigma M.
\end{aligned}
\]
Here \(n\in\N\) and \(p\in[0,1]\cap\mathbb Q\).
Throughout, a \emph{type} is a finite expression generated by this
grammar; there is no fixed bound on type order. Thus statements
\emph{at all types} concern the entire type hierarchy of this language.
Application associates to the left and arrows to the right.

The ordinary simple typing rules apply to variables, abstraction and
application. Numerals and coins have ground type, successor takes a
ground term to a ground term, and \(\PurePCFFix_\sigma\) takes an endomap of
\(\sigma\) to its fixed point. In
\(\PurePCFIf{M}{P}{z.Q}\), the guard has type \(\iota\) and the two
branches have the same result type. The positive branch binds
\(z:\iota\) to the predecessor of the numeral obtained from \(M\).
A context \(\Gamma\) lists distinct typed variables.
Substitution \(M[N/x]\) is capture-avoiding.

\paragraph{Reduction paths.}

Write \(L\mathrel{\leadsto^{q}}L'\) when contracting the outermost constructor of \(L\) gives
\(L'\) with probability \(q\). The deterministic head steps have
probability one:
\[
\begin{aligned}
 (\lambda x.M)N&\mathrel{\leadsto^{1}}M[N/x],&
 \PurePCFFix_\sigma M&\mathrel{\leadsto^{1}}M(\PurePCFFix_\sigma M),\\
 \PurePCFSucc(\PurePCFNum n)&\mathrel{\leadsto^{1}}\PurePCFNum{n+1},&
 \PurePCFIf{\PurePCFNum0}{P}{z.Q}&\mathrel{\leadsto^{1}}P,\\
 \PurePCFIf{\PurePCFNum{n+1}}{P}{z.Q}
     &\mathrel{\leadsto^{1}}Q[\PurePCFNum n/z].
\end{aligned}
\]
The probabilistic steps are
\[
 \PurePCFCoin(p)\mathrel{\leadsto^{p}}\PurePCFNum0,
 \qquad
 \PurePCFCoin(p)\mathrel{\leadsto^{1-p}}\PurePCFNum1.
\]
Only edges of positive weight are retained. An \emph{evaluation context}
specifies the active position in a term. The rule below defines a
single small step \(M\xrightarrow{q}N\) by contracting the head at that position.
\[
 E::=[-]\mid EM\mid\PurePCFSucc(E)\mid\PurePCFIf{E}{P}{z.Q},
 \qquad
 \frac{L\mathrel{\leadsto^{q}}L'}{E[L]\xrightarrow{q}E[L']}.
\]
Values are numerals and lambda abstractions. The frames specify
call-by-name weak-head evaluation. In an application only the operator
is evaluated before substitution, so separate demands for its argument
can make independent draws. The substitution lemma and typing of the
frames give subject reduction. Induction on a closed nonvalue locates
its unique active position: a value in function position is a lambda,
and a value in a ground test or successor position is a numeral.
A coin may have two positive edges at that one position.

Write \(K(M,N)\) for the total probability of one-step transitions
from \(M\) to \(N\). A closed nonvalue has finitely many successors and
\(\sum_N K(M,N)=1\). Values have no outgoing steps. The notation
\(M\to^*N\) means zero or more successive small steps. A finite path
either has length zero or consists of a first edge followed by a path
from its successor. Its weight is defined recursively by
\(w(\epsilon)=1\) and \(w(e\pi)=q_e w(\pi)\), where \(q_e\)
is the weight of the first edge.

For every type, the finite term
\[
 \Omega_\sigma=\PurePCFFix_\sigma(\lambda x^\sigma.x)
\]
repeats its unfolding and never reaches a value.
Nevertheless \((\lambda x^\iota.\PurePCFNum0)\Omega_\iota
\xrightarrow{1}\PurePCFNum0\): an unused argument is not evaluated.
Repeated uses of an argument perform separate computations. For example,
put \(Q=\PurePCFCoin(1/2)\) and
\[
 M_{\mathrm{twice}}=
 \lambda x^\iota.
 \PurePCFIf{x}{\PurePCFIf{x}{\PurePCFNum0}{w.\Omega_\iota}}
                  {z.\Omega_\iota}.
\]
After substitution, the two tests evaluate two occurrences of \(Q\).
The program \(M_{\mathrm{twice}}Q\) therefore returns zero with
probability \(1/4\) and otherwise diverges. In contrast, a variable
bound by a conditional is an obtained numeral: using it again does
not repeat the conditional's random test.

For terms \(P,Q\) of the same type, the abbreviation
\[
 P\oplus_p Q:=\PurePCFIf{\PurePCFCoin(p)}{P}{z.Q},
\]
with fresh \(z\), chooses \(P\) or \(Q\) with probabilities \(p\)
and \(1-p\). Every rational coin can be implemented by fair coins
and one ground fixed point. For \(p=a/b\), choose \(k\) with
\(2^k\geq b>0\). A depth-\(k\) fair-coin tree draws
\(j\in\{0,\ldots,2^k-1\}\), returns zero if \(j<a\), returns one
if \(a\leq j<b\), and retries otherwise. Each attempt accepts with
probability \(b/2^k>0\), so it terminates almost surely and returns
zero with probability \(a/b\). This finite construction gives an
effective translation of rational-coin programs into the fair-coin
fragment.

\subsection{Evaluation and ground observations}\label{sec:big-step}\label{sec:observations}

For a closed term \(M\) and a value \(V\) of the same type, write
\(M\Downarrow^a V\) for a finite ordered derivation of weight \(a\).
Appendix~\ref{app:operational-proof} gives the rules. A value has
weight one, a coin leaf has its branch probability, and premises for
successive evaluations multiply their weights. An application
substitutes the unevaluated argument, a positive conditional substitutes
the numeral already obtained, and a fixed point unfolds once per rule
instance. Dal Lago and Zorzi compare the outcome distributions of
call-by-name big and small steps in the untyped fair-choice calculus
\cite[Theorem~6.4]{dlz12}. Here the comparison keeps the individual
derivations and their costs.

Write \(\mathcal D(M,V)\) for the set of these derivation trees with
initial term \(M\) and result \(V\), allowing all weights, and write
\(w(d)\) for the weight at the root of \(d\). We sum over distinct
derivation trees, as in the weighted big-step semantics of qPCF in
\cite[Section~5.1, Definition~5]{ppz19}. Thus
\begin{equation}\label{ppcf:op:big-sum}
 \Pr(M\Downarrow V)=\sum_{d\in\mathcal D(M,V)}w(d).
\end{equation}
Each derivation contributes separately. For example, the two coin
outcomes in \(\PurePCFNum0\oplus_{1/2}\PurePCFNum0\) yield two
derivations with the same result and weight, hence total mass one.
For \(G=\PurePCFFix_\iota(\lambda x^\iota.\PurePCFNum0\oplus_{1/2}x)\),
the derivation with exactly \(k\) retries has weight \(2^{-(k+1)}\);
summing over \(k\geq0\) again gives one.

\paragraph{Agreement with small steps.}
Write \(\mathcal P(M,V)\) for the finite paths
whose initial state is \(M\) and whose first value is \(V\).
A path records its sequence of reduction edges, including the position
of each contracted redex and the outcome of each coin. Terms are taken
modulo \(\alpha\)-equivalence throughout. If \(\pi\) is a path, write
\(|\pi|\) for its number of edges and \(w(\pi)\) for the product of
their weights. Thus \(\mathcal P(W,V)\) for a value \(W\) consists of
the empty path when \(W=V\), and is empty otherwise.

\begin{proposition}[Big-step derivations and first-arrival paths]
\label{op:big-small-agreement}
For every closed well-typed \(M\) and closed value \(V\) of the same
type, there is a bijection \(\Phi_{M,V}:\mathcal D(M,V)\to\mathcal
P(M,V)\). If \(c(d)\) is the number of rule instances other than
\(\mathrm{Val}\) in the derivation \(d\), then
\[
     |\Phi_{M,V}(d)|=c(d),\qquad w(\Phi_{M,V}(d))=w(d).
\]
In particular, at every type and for each \(k\in\mathbb N\),
\[
 \sum_{\substack{d\in\mathcal D(M,V)\\c(d)\le k}}w(d)
 =\sum_{\substack{\pi\in\mathcal P(M,V)\\|\pi|\le k}}w(\pi),
 \qquad
 \Pr(M\Downarrow V)=\sum_{\pi\in\mathcal P(M,V)}w(\pi).
\]
\end{proposition}
The bijection splits an application or conditional path at its first
root contraction. Its prefix evaluates the operator or guard, and its
suffix evaluates the selected body. Appendix~\ref{app:operational-proof}
gives the unique factorization and constructs the inverse by induction
on path length.

\paragraph{Ground observations.}

For a closed ground term \(M\), we abbreviate
\(\Pr(M\Downarrow\PurePCFNum n)\) to \(\Pr(M\Downarrow n)\).
By Proposition~\ref{op:big-small-agreement}, the ground instance of
\eqref{ppcf:op:big-sum} is
\begin{equation}\label{ppcf:op:path-probability}
 \Pr(M\Downarrow n)
   =\sum_{\pi\in\mathcal P(M,\PurePCFNum n)} w(\pi).
\end{equation}
Let \(h_k(M,n)\) be the same sum restricted to paths of length at
most \(k\)~\cite[Lemma~3]{ept18}. In the ground kernel \(K_{\rm abs}\),
make each numeral absorbing~\cite[Definition~3.3]{rennela20}.
Padding a first-arrival path by weight-one loops, with inverse given
by stopping at the first numeral, yields
\begin{equation}\label{eq:absorbing-bounds}
 K_{\rm abs}^k(M,\underline n)=h_k(M,n),\qquad
 \sup_k K_{\rm abs}^k(M,\underline n)=\Pr(M\Downarrow n).
\end{equation}
At each depth the mass of the live paths is \(1-\sum_n h_k(M,n)\):
each live node distributes its full mass among its children. Monotone
convergence gives the eventual output subdistribution
\(\operatorname{Op}(M)=(\Pr(M\Downarrow n))_n\); its missing mass is
the probability of infinite execution. The two conditional rules
decompose probabilities by the numeral returned by the guard
\cite[Lemma~19]{ept18}.

\paragraph{Closing contexts.}
A \emph{program context} \(C[-]\) is a source expression with one
hole, into which a term can be inserted. A \emph{closing observation
context} for type \(\tau\) is such a context for which inserting a
closed term of type \(\tau\) produces a closed ground program.
An observation context may apply a function, bind variables or use
recursion. A single occurrence of its hole may therefore give rise to
repeated evaluations after substitution.

For closed \(M,N:\tau\), define the \emph{contextual preorder} and
\emph{contextual equivalence} by the following formulas, where
\(C[-]\) ranges over all closing observation contexts for \(\tau\):
\begin{align}
 M\ctxleq N
 &\quad\Longleftrightarrow\quad
 (\forall C[-])\
 \Pr(C[M]\Downarrow0)\leq\Pr(C[N]\Downarrow0)
       ,
 \label{ppcf:op:context-order}\\
 M\ctxeq N
 &\quad\Longleftrightarrow\quad
 (\forall C[-])\
 \Pr(C[M]\Downarrow0)=\Pr(C[N]\Downarrow0)
       .
 \label{ppcf:op:context-equivalence}
\end{align}
Observing zero suffices to observe every output numeral. Define
\[
\begin{aligned}
 T_0(x)&=\PurePCFIf{x}{\PurePCFNum0}{z.\Omega_\iota},\\
 T_{n+1}(x)&=\PurePCFIf{x}{\Omega_\iota}{z.T_n(z)}.
\end{aligned}
\]
The test \(T_n(M)\) returns zero exactly when \(M\) returns \(n\),
with the same probability. Indeed the two conditional rules give
\(\Pr(T_0(M)\Downarrow0)=\Pr(M\Downarrow0)\), and give
\(\Pr(T_{n+1}(M)\Downarrow0)=\sum_{m\ge0}\Pr(M\Downarrow m+1)
\Pr(T_n(\underline m)\Downarrow0)\). By induction the last factor is
\(\mathbf1_{\{m=n\}}\), proving the claim for every closed \(M\).
In particular, zero and one are
distinguishable even though both terminate with probability one.
For function terms, observation requires a ground test: for instance
\([-]\PurePCFNum1\) distinguishes
\(\lambda x^\iota.x\) from \(\lambda x^\iota.\PurePCFNum0\).
For an open judgement \(\Gamma\vdash -:\tau\), a closing context
provides the bindings specified by \(\Gamma\) at its hole, so that it
closes every filling of this judgement. This convention determines
which variables at the hole are deliberately bound.
The presentation in \cite[Sections~1.2.3--1.2.4]{ept18}
also allows finitely many occurrences of the same typed hole. It induces
the same equivalence: starting with all occurrences filled by \(M\),
replace them one at a time by \(N\). At each step the other occurrences
have been filled, leaving one closing context, with the same specified
bindings of free variables. The same argument using transitivity
applies to the preorder. We use the one-hole convention below.

\subsection{The Scott interpretation}\label{sec:denotational}

The ground observation defines the vector
\(\operatorname{Op}(M)=(\Pr(M\Downarrow n))_n\). To interpret open
terms and application, we equip these vectors with the coordinatewise
order and form full Scott function spaces.

A set is \emph{directed} if it is nonempty and any two of its
members have an upper bound in the set. A dcpo is a poset with
suprema of all directed subsets, and a Scott-continuous map is a monotone map
preserving these suprema. A dcpo is \emph{pointed} if it has a least
element \(\bot\). A subset is Scott open if it is upper and a directed
supremum in the subset already has a member in the subset; these
sets form the Scott topology.

For elements of a dcpo, \(a\ll b\) means that every directed set
whose supremum is above \(b\) contains a member above \(a\).
A continuous dcpo has \(b=\sup\{a:a\ll b\}\), with this set directed,
for every \(b\). A \emph{basis} is a subset \(B\) such that
\(\{a\in B:a\ll b\}\) is directed with supremum \(b\) for every \(b\);
a countable basis makes the domain
\emph{countably based}. An element \(a\) is compact if \(a\ll a\);
a dcpo is algebraic if it has a basis of compact elements.
Bounded completeness means that every subset with an upper bound
has a supremum. We write \([D\to E]\) for all Scott-continuous maps,
ordered pointwise.

The type domains are
\[
 \PurePCFX=\Delta_{\N}
   =\left\{x\in[0,1]^{\N}:\sum_nx_n\leq1\right\},
 \qquad D_\iota=\PurePCFX,\qquad
 D_{\sigma\to\tau}=[D_\sigma\to D_\tau].
\]
A vector in \(X\) is a \emph{subdistribution}: its coordinates are
nonnegative and its total mass is at most one.
Its order is coordinatewise, its bottom is zero, and \(\delta_n\)
denotes the vector with coordinate one at \(n\) and zero elsewhere.
Directed suprema are coordinatewise; every finite partial sum of
such a supremum remains bounded by one. The word \emph{full}
means that a function domain contains every Scott-continuous
function, including those that no source program defines.

For \(\Gamma=(x_1:\sigma_1,\ldots,x_k:\sigma_k)\), put
\(D_\Gamma=\prod_iD_{\sigma_i}\), with the empty product a singleton.
An \emph{environment} \(\rho\in D_\Gamma\) assigns a semantic value
to each free variable; \(\rho[x:=a]\) updates its value at \(x\).
The denotation of a judgement is a
Scott-continuous map
\[
 \den{\Gamma\vdash M:\tau}_X:D_\Gamma\longrightarrow D_\tau .
\]
A closed term is consequently identified with an element of \(D_\tau\).
For variables, abstraction and application, the clauses are
\[
\begin{aligned}
 \den x_X\rho&=\rho(x),\\
 \den{\lambda x^\sigma.M}_X\rho
       &=\bigl(a\mapsto\den M_X(\rho[x:=a])\bigr),\\
 \den{MN}_X\rho&=(\den M_X\rho)(\den N_X\rho).
\end{aligned}
\]
In particular, application supplies the argument's denotation
without first running a shared sample of that argument.

For \(a\in X\), \(p\in D_\tau\) and \(q_n\in D_\tau\), define
\[
 \operatorname{Mix}_\tau(a,p,(q_n))
       =a_0p+\sum_{n\geq0}a_{n+1}q_n .
\]
The weighted sum is taken coordinatewise at ground type and
pointwise at function types. To see joint Scott continuity, write a
result type as \(\gamma_1\to\cdots\to\gamma_s\to\iota\) and set
\(b_0=p,\ b_{n+1}=q_n\). At an argument tuple \(u\) (empty if
\(s=0\)) the \(j\)th output is \(\sum_i a_i b_i(u)_j\). Its total
mass is \(\sum_i a_i\sum_j b_i(u)_j\leq1\), by interchange of
nonnegative sums. Each finite partial sum is jointly Scott continuous
in \(a,(b_i),u\): evaluation is jointly Scott continuous, and a finite
sum of products of nonnegative coordinates preserves directed suprema
by taking a common upper index for finitely many approximants.
The increasing supremum of these partial sums has the same property,
since the suprema over finite subsets and over a directed family
commute. This both gives a Scott-continuous result in \(u\) and proves
joint continuity in the parameters by the pointwise order.

The remaining interpretation clauses are
\[
\begin{aligned}
 \den{\PurePCFNum n}_X\rho&=\delta_n,\\
 \den{\PurePCFCoin(p)}_X\rho&=p\delta_0+(1-p)\delta_1,\\
 \den{\PurePCFSucc(M)}_X\rho&=\operatorname{shift}(\den M_X\rho),\\
 \den{\PurePCFIf{M}{P}{z.Q}}_X\rho
   &=\operatorname{Mix}_\tau\bigl(\den M_X\rho,\den P_X\rho,
                  (\den Q_X(\rho[z:=\delta_n]))_{n\geq0}\bigr),\\
 \den{\PurePCFFix_\sigma M}_X\rho
   &=\operatorname{lfp}(\den M_X\rho)
     =\sup_{k\geq0}(\den M_X\rho)^k(\bot_\sigma).
\end{aligned}
\]
Here \(\operatorname{shift}(x)_0=0\) and
\(\operatorname{shift}(x)_{n+1}=x_n\).
The notation \(\operatorname{lfp}(f)\) means the least fixed point
of \(f\); the displayed increasing iteration from bottom is the
Kleene fixed-point construction.
The conditional assigns \(\delta_n\) to the bound predecessor,
since that variable stores a returned numeral.
Unless a subscript is shown, \(\den M\) means \(\den M_X\).

For a simultaneous substitution \(\theta=(N_i/x_i)_i\), let
\(\theta^*(\rho)\) assign \(x_i\) the value \(\den{N_i}_X\rho\)
and preserve the remaining free variables. Then
\[
                  \den{M\theta}_X\rho=\den M_X(\theta^*(\rho)).
\]
Induct on \(M\). For a variable this is the definition, and constants
are independent of the environment. Application uses the two induction
identities followed by evaluation. For abstraction rename the binder
\(y\) fresh for the substitution; extending by \(y:=a\) commutes with
\(\theta^*\), so the body identities agree at each argument \(a\).
In the conditional, apply that same extension identity at
\(z:=\delta_n\) for each positive branch, then apply the defining
weighted sum to the equal guard and branch denotations. Successor
applies the same shift on both sides. In a fixed point the induction
identity gives equal endomaps; their iterates from bottom and hence
their suprema coincide. The single-variable instance is
\(\den{M[N/x]}_X\rho=\den M_X(\rho[x:=\den N_X\rho])\).

For a hole accepting a closed term of type \(\tau\), a closing
observation context therefore induces
a Scott-continuous map
\[
 \den C:D_\tau\longrightarrow X,\qquad
 \den{C[M]}=\den C(\den M).
\]
For an open hole \(x_1:\sigma_1,\ldots,x_r:\sigma_r\vdash[-]:\tau\),
let \(A=\sigma_1\to\cdots\to\sigma_r\to\tau\). Replace the hole by
\(z\,x_1\cdots x_r\), with \(z:A\) fresh, retaining the bindings of
the \(x_i\) at the hole. The resulting term \(C_z\) has only \(z\)
free. Substitution and the semantic beta law give
\[
 \den{C[M]}=\den{C_z}\bigl(\den{\lambda x_1\cdots x_r.M}\bigr).
\]
The closed-hole formula is the case \(r=0\).

The interpretation also agrees with individual execution steps
in the weighted sense
\begin{equation}\label{ppcf:op:one-step}
 \den M_X=\sum_N K(M,N)\den N_X
       \qquad(M\text{ a closed nonvalue}).
\end{equation}
This is the one-step compatibility result of
\cite[Proposition~3.4]{rennela20}. It follows from substitution for
beta reduction, the fixed-point equation for unfolding, and the
displayed clauses for the other head steps. Induction on evaluation
contexts propagates the identity, since each of their constructors
preserves these weighted sums in its active position.

For example, the two successors of \(\PurePCFCoin(1/2)\) denote
\(\delta_0\) and \(\delta_1\), and their half-sum denotes the coin.
A program context that samples its argument twice, such as
\(M_{\mathrm{twice}}[-]\), can depend quadratically on its input
probabilities.

Pointwise subconvex combinations give the type domains the
Kegelspitze structure of Rennela~\cite[Section~1]{rennela20}.
The category of Kegelspitzen and all Scott-continuous maps is
cartesian closed~\cite[Proposition~2.7]{rennela20}. In particular,
abstraction and application use the exponential satisfying
\[
 [A\times B\to C]\cong[A\to[B\to C]],\qquad
 f\longmapsto(a\mapsto(b\mapsto f(a,b))).
\]

\paragraph{Approximation of the type domains.}\label{sec:domain-approximation}

A Scott-continuous map \(a:D\to D\) is \emph{finitely separated}
from the identity if a finite set \(F\subseteq D\) satisfies
\[
  (\forall x\in D)(\exists y\in F)\quad a(x)\leq y\leq x.
\]
A dcpo is an FS-domain if its identity is the pointwise
supremum of a directed family of such maps. We use the full category
of pointed FS-domains with all Scott-continuous maps; these maps need
not preserve bottom.

\begin{proposition}\label{ppcf:struct:fs}
The ground domain \(X\) is countably based, bounded complete and FS.
Every type domain \(D_\tau\) is bounded complete and FS, and its
function spaces are the full Scott exponentials.
\end{proposition}
A finite-coordinate truncation followed by subtraction of a dyadic
mesh gives the finitely separated ground approximants. The explicit
basis, the separating grids and the induction on types are given in
Appendix~\ref{app:type-approximation}.

We also record the placement of the type carriers in the
probability-closed category \(\omega\mathbf{FVA}\).
For a finite poset \(P\), write \(\Vsub P\) for the dcpo of
subprobability valuations, ordered on upper subsets of \(P\).
The class \(\omega\mathbf{FVA}\) consists of dcpos admitting
Scott-continuous factorizations
\[
 D\xrightarrow{p_n}\Vsub P_n\xrightarrow{e_n}D,
 \qquad e_np_n\leq e_{n+1}p_{n+1}\leq\id_D,
 \qquad \sup_ne_np_n=\id_D,
\]
with finite \(P_n\), as in the finite-valuation approximation criterion of~\cite[Definition~6.2]{fva26}.

\begin{proposition}\label{ppcf:struct:fva}
Every \(D_\tau\), and every finite product interpreting a typing
context, belongs to \(\omega\mathbf{FVA}\).
\end{proposition}
On \(X\), the projections retain coordinates \(0,\ldots,n\) and
the inclusions extend by zero. Their composites increase to the
identity. The product and function-space assertions then follow from
the closure theorem for \(\omega\mathbf{FVA}\)
\cite[Theorem~10.2(i)--(ii)]{fva26}.
Appendix~\ref{app:type-approximation} verifies the factorizations,
including the empty context.

These closure properties supply the ambient category for the
interpretation in Section~\ref{sec:l4-effective-category}.

\subsection{Adequacy and contextual soundness}\label{sec:adequacy}

For a closed ground term, the path probabilities and the Scott
coordinates can now be compared directly.

\begin{proposition}[Computational adequacy, Rennela~\cite{rennela20}]
\label[proposition]{pure-pcf:prop:adequacy}
For every closed term \(M:\iota\) and every \(n\in\N\),
\[
 \bigl(\den M_X\bigr)_n=\Pr(M\Downarrow n).
\]
Consequently, for any two terms of the same judgement
\(\Gamma\vdash M,N:\tau\), equality of denotations implies \(M\ctxeq N\).
\end{proposition}
\begin{proof}
For each closed ground \(M\) and \(n\in\N\), Rennela's
theorem~\cite[Theorem~4.4]{rennela20} gives the first equality and
\eqref{eq:absorbing-bounds} gives the second:
\[
 (\den M_X)_n=\sup_k K_{\rm abs}^k(M,\underline n)=\Pr(M\Downarrow n).
\]

For closed \(M,N:\tau\) with \(\den M_X=\den N_X\), each closing ground context \(C\) satisfies
\[
 \Pr(C[M]\Downarrow0)
 =(\den C(\den M_X))_0=(\den C(\den N_X))_0=\Pr(C[N]\Downarrow0).
\]
For a common open judgement, set \(\widehat L=\lambda\vec x.L\) for
\(L=M,N\). Equality of the two environment maps gives
\(\den{\widehat M}=\den{\widehat N}\) by currying. For every closing
\(C\), the substitution formula of Section~\ref{sec:denotational} gives
\[
 (\den{C[M]})_0=(\den{C_z}(\den{\widehat M}))_0
                =(\den{C_z}(\den{\widehat N}))_0=(\den{C[N]})_0 .
\]
Ground adequacy identifies the end coordinates with their observations.
Equation~\eqref{ppcf:op:context-equivalence} now gives \(M\ctxeq N\).
\end{proof}

Thus the ground denotation is the operational subdistribution
\(\operatorname{Op}(M)\). For example,
\(\den{M_{\mathrm{twice}}}(x)=x_0^2\delta_0\), so its application
to \(\PurePCFCoin(1/2)\) denotes \(\tfrac14\delta_0\), in agreement
with the two independent executions described above.
The missing ground mass is the probability of nontermination.

The corresponding \emph{contextual order soundness} is
\begin{equation}\label{ppcf:adequacy:order-sound}
 \den M_X\leq\den N_X\quad\Longrightarrow\quad M\ctxleq N.
\end{equation}
For \(\Gamma=x_1:\sigma_1,\ldots,x_r:\sigma_r\), write
\(\widehat M=\lambda x_1\cdots x_r.M\) and define \(\widehat N\)
likewise. Pointwise order gives \(\den{\widehat M}\leq\den{\widehat N}\).
For each closing context \(C\), the Scott-continuous map
\(\den{C_z}\) defined in Section~\ref{sec:denotational} is monotone.
Ground adequacy and substitution give
\[
 \Pr(C[M]\Downarrow0)
   =\bigl(\den{C_z}(\den{\widehat M})\bigr)_0
   \leq\bigl(\den{C_z}(\den{\widehat N})\bigr)_0
   =\Pr(C[N]\Downarrow0).
\]
Taking all \(C\) gives \eqref{ppcf:adequacy:order-sound}, including
the closed case \(r=0\). Section~\ref{sec:full-abstraction} asks
when the corresponding converses hold for equality and for order.

\section{Full abstraction}\label{sec:full-abstraction}

Ground adequacy identifies a program's output probabilities. At a function
type the Scott order quantifies over every semantic argument, including
arguments with no pPCF definition. We first show that a difference between
two program denotations always has a source-language witness. We then
determine precisely which types admit the same conclusion for inequalities.

\subsection{Contextual tests and semantic equality}
\label{sec:fa-definition}

\begin{definition}[Full abstraction]\label{ppcf:def:full-abstraction}
At a type \(\tau\), the interpretation is
\emph{equationally fully abstract} if, for all closed \(M,N:\tau\),
\[
 \den M=\den N
 \quad\Longleftrightarrow\quad
 M\ctxeq N.
\]
It is \emph{order fully abstract}, also called
\emph{inequationally fully abstract}, if, for all such \(M,N\),
\[
 \den M\leq\den N
 \quad\Longleftrightarrow\quad
 M\ctxleq N.
\]
It has either property \emph{at all types} when the corresponding
condition holds for every type of the grammar.
\end{definition}

The contextual relations use the closing ground contexts of
\eqref{ppcf:op:context-order} and \eqref{ppcf:op:context-equivalence}.
Adequacy gives the implications from denotations to observations.
We call the converses \emph{equality reflection} and \emph{order
reflection}. Order full abstraction implies equational full abstraction
by antisymmetry. We use \emph{full abstraction} without qualification
for the equational property. Ehrhard, Pagani and Tasson establish this
property for probabilistic coherence spaces (PCS) and exhibit a failure
of order reflection in their model~\cite[Theorem~28 and Section~4.3.2]{ept18}.

For example, \(\lambda x^\sigma.\Omega_\tau\) and
\(\Omega_{\sigma\to\tau}\) both denote the bottom function. Although
only the first term is a value, their observations agree in every
closing ground context by \eqref{ppcf:adequacy:order-sound}. The
following theorem establishes the converse for all closed programs.

\begin{theorem}\label{pure-pcf:thm:efa}
For every type \(\tau\) and all closed original pPCF
terms \(M,N:\tau\),
\[
  M\ctxeq N
  \quad\Longleftrightarrow\quad
  \den{M}_X=\den{N}_X.
\]
The contexts are arbitrary closing observation contexts of the original
language, and general recursion is allowed at every internal type.
\end{theorem}

The proof constructs a separating context in three steps. First, finitely
many auxiliary arguments distinguish the denotations. Each argument can
use external Scott functions of ground inputs. Second, a countable system
of ground equations describes every call to these functions, even when the
program contains higher-type recursion. Polynomial reflection
(Theorem~\ref{pure-pcf:thm:cone-reflection} in Appendix~\ref{sec:reflection})
then supplies finite dyadic polynomials that still distinguish the two
outputs. Third, implementing those polynomials in pPCF produces a
closing context for the original language.

\subsection{Finite witnesses at higher types}
\label{pure-pcf:sec:source}\label{sec:source}

The auxiliary interpretation enlarges the ground domain from subdistributions
to arbitrary nonnegative vectors. Its ground space and that of the Scott
model are
\[
 X=\Delta_{\N}
   =\{x\in[0,\infty]^\N:\textstyle\sum_n x_n\leq1\},
 \qquad C=[0,\infty]^\N ,
\]
both ordered coordinatewise. Two subdistributions with a common upper
bound in \(X\) have a join there. Any two vectors in \(C\) have
a coordinatewise maximum.
This total maximum lets us express the bounded joins needed at
higher types.  On extended nonnegative scalars we use
\(0\cdot\infty=\infty\cdot0=0\), and an exponent zero contributes
the factor one.

The inclusion \(\PurePCFX\hookrightarrow\PurePCFCone\) preserves directed
suprema.  Indeed, if a directed family in \(\PurePCFX\) has coordinatewise
supremum \(x\), every finite sum of coordinates of \(x\) is at
most one, by directedness.  Hence \(x\in\PurePCFX\), and the supremum
is the same in both dcpos.

\paragraph{The auxiliary interpretation and its logical relation.}

Put \(C_\iota=\PurePCFCone\) and
\(C_{\sigma\to\tau}=[C_\sigma\to C_\tau]\). Use extended nonnegative
addition and multiplication with \(0\cdot\infty=\infty\cdot0=0\).
These operations and their countable sums are Scott-continuous by
Lemma~\ref{pure-pcf:lem:extended-arithmetic}.

Use the clauses of Section~\ref{sec:denotational} to define
\(\den M_C\), with no mass restriction on the guard of a conditional.
To check that the clauses take values in the stated spaces, define
weighted sums on \(C_\iota\) coordinatewise. At a result arrow set
\((\sum_j a_jg_j)(v)=\sum_j a_jg_j(v)\). Joint Scott continuity
at ground type follows from Lemma~\ref{pure-pcf:lem:extended-arithmetic};
at an arrow it follows by applying joint continuity of evaluation
and the induction hypothesis at the result type, then currying.
For a continuous endomap \(g\) of \(C_\sigma\), the maps
\(g\mapsto g^n(\bot)\) are Scott continuous by induction on \(n\).
Their pointwise increasing supremum is the fixed-point clause.

Define a relation between the two type interpretations by
\[
\begin{aligned}
 c\mathrel{\mathcal R_\iota}x
   &\quad\Longleftrightarrow\quad c=x\text{ as coordinate vectors},\\
 F\mathrel{\mathcal R_{\sigma\to\tau}}f
   &\quad\Longleftrightarrow\quad
   \forall c\mathrel{\mathcal R_\sigma}x,
       \ F(c)\mathrel{\mathcal R_\tau}f(x),
\end{aligned}
\]
where \(c\in C_\sigma\) and \(x\in D_\sigma\). The function clause
compares applications to related arguments. For fixed points we also
need \emph{admissibility}: the relation contains the bottom pair and
is closed under directed suprema of related pairs. We verify these
conditions for the two interpretations, following the logical-relations
method used for adequacy in~\cite[Section~4]{rennela20}.

\begin{lemma}\label[lemma]{pure-pcf:lem:cross-model}
The relations \(\mathcal R_\sigma\) contain the bottom pairs and are
closed under directed suprema of related pairs. Every source term
preserves them under related environments. In particular, for a closed
ground source term,
\[
 \den M_C=\den M_X.
\]
\end{lemma}

\begin{proof}
For each type \(\tau\) we prove
\[
 (\bot_{C_\tau},\bot_{D_\tau})\in\mathcal R_\tau,\qquad
 S\subseteq\mathcal R_\tau\text{ directed}\ \Longrightarrow             \sup S\in\mathcal R_\tau ,
\]
with suprema in the product. At \(\iota\), use the inclusion
\(X\hookrightarrow C\), which preserves zero and directed suprema.
At \(\sigma\to\tau\), fix \(v\mathrel{\mathcal R_\sigma}x\).
By the result-type hypothesis,
\[
 (F_t,f_t)_t\text{ directed in }\mathcal R_{\sigma\to\tau}
 \ \Longrightarrow (\sup_tF_t)(v)=\sup_tF_t(v)\ \mathcal R_\tau \sup_tf_t(x)=(\sup_tf_t)(x).
\]
The bottom functions take \(v,x\) to the related result bottoms.

A second type induction gives, for \(a\in X\),
\[
 (\forall j)\ p_j\mathrel{\mathcal R_\tau}q_j
 \quad\Longrightarrow\quad
 \textstyle\sum_j a_jp_j\ \mathcal R_\tau\ \sum_j a_jq_j .
\]
At ground type the sums coincide coordinatewise and
\(\sum_n\sum_j a_j(q_j)_n\le\sum_j a_j\le1\).
At arrow type evaluate both sums at any related pair, then use the
result-type implication.

Fix related environments \(\eta\mathrel{\mathcal R_\Gamma}\xi\)
(componentwise). We prove
\(\den T_C\eta\mathrel{\mathcal R_\tau}\den T_X\xi\) by induction
on \(\Gamma\vdash T:\tau\). Variables use the environment hypothesis.
Numeral and coin vectors coincide, and shift preserves coordinate
equality. For abstraction use the body hypothesis in
\(\eta[y:=v]\mathrel{\mathcal R_{\Gamma,y:\sigma}}\xi[y:=x]\)
for every \(v\mathrel{\mathcal R_\sigma}x\); application is the
elimination clause of \(\mathcal R_{\sigma\to\tau}\).
For a conditional the guard hypotheses give a common \(a\in X\).
Use the zero-branch hypothesis and the positive-branch hypotheses at
\(\eta[z:=\delta_n],\xi[z:=\delta_n]\), then the weighted-sum implication.
For a fixed point the operand hypothesis and the arrow clause give
\[
 F\mathrel{\mathcal R_{\sigma\to\sigma}}f
 \ \Longrightarrow\ (\forall k)\ F^k(\bot)\mathrel{\mathcal R_\sigma}f^k(\bot)
 \ \Longrightarrow\ \mu F\mathrel{\mathcal R_\sigma}\mu f .
\]
The first implication is induction from the bottom pair, the second is
directed closure. At empty context and ground result the asserted
relation is equality.
\end{proof}

\paragraph{Finite representatives at all types.}\label{pure-pcf:sec:representatives}

We use the auxiliary interpretation over \(\PurePCFCone\) and the relations
\(\mathcal R_\tau\) of Lemma~\ref{pure-pcf:lem:cross-model}.
An \emph{auxiliary representative} is a closed finite term obtained from
the original language by adjoining finitely many first-order constants
\(K:\iota^d\to\iota\), with specified Scott-continuous interpretations
\(\PurePCFCone^d\to\PurePCFCone\). The source type has \(d\) curried ground
arguments; here \(d\geq0\), and \(\iota^0\to\iota\) means
\(\iota\). Representatives use no recursion except
\(\Omega_\sigma=\PurePCFFix(\lambda x^\sigma.x)\).
An element \(b\in D_\sigma\) is \emph{representable} if some such term
\(B:\sigma\) satisfies
\[
  \den{B}_C\mathrel{\mathcal R_\sigma}b.
\]
In defining \(\mathcal A_\sigma(x)\) below we use three kinds of
external constant: finite-support subdistributions, finite conjunctions
of coordinate-threshold predicates, and coordinatewise maximum.
The separation argument will subsequently replace this finite list
of external constants by terms of the original language.

Function-space continuity follows from the step-function construction
of Abramsky and Jung~\cite[Propositions~4.0.2 and~4.1.5]{aj94}.
When both domains are pointed, continuous and bounded complete,
Goubault-Larrecq gives the evaluation subbasis
explicitly~\cite[Proposition~11.2]{gl15}. We include the argument for
the hypotheses used below. For \(a\) in a continuous dcpo \(D\), write
\(\mathord{\Uparrow}a=\{x\in D:a\ll x\}\).

\begin{lemma}\label[lemma]{pure-pcf:lem:step-neighborhoods}
Let \(D\) be a continuous dcpo and let \(E\) be a pointed continuous
bounded-complete dcpo. Then \([D\to E]\) is pointed, continuous, and
bounded complete. If \(f\) belongs to a Scott-open subset \(U\) of
\([D\to E]\), there are finitely many \(a_i\in D\) and \(b_i\in E\)
such that
\[
  f\in\{g:b_i\ll g(a_i)\text{ for every }i\}\subseteq U.
\]
\end{lemma}

\begin{proof}
The bottom map is \(x\mapsto\bot\). For a family \((f_i)_i\) with
upper bound \(h\), define \(g(x)=\sup_i f_i(x)\le h(x)\), also for the
empty family. For directed \(A\subseteq D\),
\[
 g(\sup A)=\sup_i\sup_{a\in A}f_i(a)
          =\sup_{a\in A}\sup_i f_i(a)=\sup_{a\in A}g(a).
\]
Both iterated suprema are the least upper bound of the doubly indexed
family bounded by \(h(\sup A)\). Hence \(g=\bigvee_i f_i\) in the
function space.

Fix \(f\). For \(a\in D\) and \(b\ll f(a)\), let
\(s_{a,b}(x)=b\) on \(\mathord{\Uparrow}a\) and \(\bot\) elsewhere.
Scott openness of \(\mathord{\Uparrow}a\) gives continuity.
Let \(S_f\) contain all finite joins \(s=\bigvee_i s_{a_i,b_i}\)
of these steps, including the empty join. Each step lies below \(f\);
the first paragraph supplies each join, and union of finite index sets
makes \(S_f\) directed. If \(f\le\sup_j g_j\) for directed \((g_j)\), then
\[
 b_i\ll f(a_i)\le\sup_jg_j(a_i)
 \quad\Longrightarrow\quad (\exists j_0)(\forall i)\ b_i\le g_{j_0}(a_i)
 \quad\Longrightarrow\quad s\le g_{j_0}.
\]
The common index exists by finiteness; the last inequality holds at
each \(x\) since \(a_i\ll x\) implies \(g_{j_0}(a_i)\le g_{j_0}(x)\).
Thus \(s\ll f\). Continuity of \(D,E,f\) gives
\[
 f(x)=\sup_{a\ll x}f(a)
     =\sup_{a\ll x}\sup_{b\ll f(a)} b
     \le \sup_{s\in S_f}s(x)\le f(x).
\]
Consequently \(S_f\) is a directed family of way-below approximants
with supremum \(f\), and is cofinal in \(\{g:g\ll f\}\).
If \(f\in U\), choose \(s=\bigvee_i s_{a_i,b_i}\in S_f\cap U\).
Evaluation at \(a_i\) is Scott continuous, and
\[
 f\in\bigcap_i\operatorname{ev}_{a_i}^{-1}(\mathord{\Uparrow}b_i)
 \subseteq {\uparrow}s\subseteq U.
\]
The finite intersection gives the required neighbourhood.
\end{proof}

Proposition~\ref{ppcf:struct:fs} gives pointedness, continuity and
bounded completeness of every original type domain. Thus
Lemma~\ref{pure-pcf:lem:step-neighborhoods} applies throughout the
type hierarchy. Its finite evaluation conditions will make higher-type
neighbourhoods accessible to auxiliary source tests.

The auxiliary helpers are genuine Scott maps on the whole extended cone.
A finite-support \(b\in\PurePCFX\) gives a constant helper. For a finite
\(F\subseteq\N\) and numbers \(r_i\geq0\), the set
\[
 \{c\in\PurePCFCone:c_i>r_i\text{ for every }i\in F\}
\]
is Scott open, and its characteristic with values \(\delta_0\) and
\(0\) is Scott continuous. The empty conjunction gives the constant
\(\delta_0\). Finally, let
\[
 \mathsf J(c,d)_n=\max\{c_n,d_n\}.
\]
This defines a Scott map \(\PurePCFCone^2\to\PurePCFCone\). Its value need not be a
subdistribution, as \(\mathsf J(\delta_0,\delta_1)\) illustrates.

Define auxiliary terms \(\mathsf j_\sigma\) by
\[
 \mathsf j_\iota=\mathsf J,\qquad
 \mathsf j_{\alpha\to\beta}
 =\lambda f.\lambda g.\lambda x.
     \mathsf j_\beta(fx)(gx),
\]
with the uniquely determined types.

\begin{lemma}\label[lemma]{pure-pcf:lem:representable-joins}
Bottom is representable at every type. If representable elements
\(a,b\in D_\sigma\) have a common upper bound, then their join is
representable. Consequently, for each \(x\in D_\sigma\), the set
\[
 \mathcal A_\sigma(x)
 =\{b\leq x:b\text{ is representable}\}
\]
is directed and nonempty.
\end{lemma}

\begin{proof}
The interpretation of \(\Omega_\sigma\) in each model is
\(\mu(\mathrm{id})=\bot\); the bottom pair belongs to
\(\mathcal R_\sigma\) by Lemma~\ref{pure-pcf:lem:cross-model}.
Let \(J_\sigma=\den{\mathsf j_\sigma}_C\). We prove by induction
on \(\sigma\) that
\[
 v\mathrel{\mathcal R_\sigma}a,\quad
 w\mathrel{\mathcal R_\sigma}b,\quad a,b\le h
 \quad\Longrightarrow\quad
 J_\sigma(v)(w)\mathrel{\mathcal R_\sigma}(a\vee b).
\]
For \(\sigma=\iota\), \(v=a,\ w=b\), and
\(J_\iota(v)(w)_n=\max(a_n,b_n)\le h_n\) for every \(n\).
The maximum belongs to \(X\) and is the least upper bound of \(a,b\).
For \(\sigma=\alpha\to\beta\), fix \(c\mathrel{\mathcal R_\alpha}x\).
The pairs \(v(c),a(x)\) and \(w(c),b(x)\) lie in \(\mathcal R_\beta\)
and \(a(x),b(x)\le h(x)\). The induction hypothesis gives
\[
 J_{\alpha\to\beta}(v)(w)(c)
 =J_\beta(v(c))(w(c))\ \mathcal R_\beta a(x)\vee b(x)=(a\vee b)(x).
\]
The arrow clause finishes the induction. If \(A,B\) represent \(a,b\),
the finite term \(\mathsf j_\sigma A B\) represents \(a\vee b\).
Thus \(\bot\in\mathcal A_\sigma(x)\) and
\(a,b\in\mathcal A_\sigma(x)\Rightarrow a\vee b\in\mathcal A_\sigma(x)\).
\end{proof}

We represent approximants and tests for open sets by simultaneous
induction on types, following Goubault-Larrecq's construction of basis
elements and open-set tests for probabilistic and angelic PCF with
statistical termination testers~\cite[Lemma~11.6]{gl15}. Here the representatives must respect
\(\mathcal R_\sigma\) and use only first-order external functions on
\(C\). For a Scott-open \(V\subseteq D_\sigma\), its test is the Scott
map \(\chi_V:D_\sigma\to X\) with value \(\delta_0\) on \(V\) and
\(0\) elsewhere.

\begin{proposition}\label[proposition]{pure-pcf:prop:representatives}
For every type \(\sigma\), the following assertions hold.
\begin{enumerate}
\item For every \(x\in D_\sigma\),
      \(x=\sup\mathcal A_\sigma(x)\).
\item If \(x\) belongs to a Scott-open \(U\subseteq D_\sigma\),
      there is a Scott-open \(V\) with \(x\in V\subseteq U\)
      such that \(\chi_V\) is representable.
\end{enumerate}
\end{proposition}

\begin{proof}
Prove (i) and (ii) simultaneously by induction on type size.
At \(\iota\), the finite truncations \(x|_F\) are representable and
\(x=\sup_{F\subseteq_{\rm fin}\N}x|_F\). For \(x\in U\), select a
finite-support approximant \(b\in U\) with \(b_i<x_i\) on
\(F=\mathrm{supp}(b)\) by Proposition~\ref{ppcf:struct:fs} and its
ground approximation. Pick \(b_i<r_i<x_i\) on \(F\). Then
\[
 x\in V=\bigcap_{i\in F}\{y:y_i>r_i\}\subseteq{\uparrow}b\subseteq U .
\]
The threshold helper represents \(\chi_V\), including \(F=\varnothing\).

Let \(\sigma=\alpha\to\beta\). For (ii), fix \(f\in U\). By
Lemma~\ref{pure-pcf:lem:step-neighborhoods} choose finitely many
\(a_i,W_i\), with \(W_i\) Scott open, such that
\(f\in\bigcap_i\{g:g(a_i)\in W_i\}\subseteq U\).
By (i) at \(\alpha\), directedness and Scott continuity give
\[
 f(a_i)=\sup_{b\in\mathcal A_\alpha(a_i)} f(b)\in W_i
 \quad\Longrightarrow\quad
 (\exists b_i\in\mathcal A_\alpha(a_i))\ f(b_i)\in W_i .
\]
Apply (ii) at \(\beta\) to choose \(f(b_i)\in V_i\subseteq W_i\)
with representable \(\chi_{V_i}\). Define
\(V=\bigcap_i\{g:g(b_i)\in V_i\}\), a Scott-open neighbourhood of \(f\).
For \(g\in V\), \(g(a_i)\ge g(b_i)\in W_i\), so \(V\subseteq U\).
Let \(B_i,P_i\) represent \(b_i,\chi_{V_i}\). Write
\(L\wedge K=\PurePCFIf{L}{K}{z.\Omega_\iota}\) and
\(\bigwedge\varnothing=\underline0\). For every
\(v\mathrel{\mathcal R_\sigma}g\), successive arrow clauses yield
\[
 \den{\lambda y.\bigwedge_i P_i(yB_i)}_C(v)
 =\left(\prod_i\mathbf1_{\{g(b_i)\in V_i\}}\right)\delta_0
 =\chi_V(g).
\]

For (i), put \(g=\sup\mathcal A_\sigma(f)\le f\)
(Lemma~\ref{pure-pcf:lem:representable-joins}). Fix \(a\in D_\alpha\)
and \(c\ll f(a)\). Interpolate \(c\ll c'\ll f(a)\).
By (i) at \(\beta\), \(c'=\sup\mathcal A_\beta(c')\), so some
representable \(b\) satisfies \(c\le b\le c'\ll f(a)\).
Use (ii) at \(\alpha\) to choose
\(a\in V\subseteq f^{-1}(\mathord{\Uparrow}b)\) with representable
\(\chi_V\). If \(P,B\) represent \(\chi_V,b\), the term
\(\lambda z.\PurePCFIf{Pz}{B}{w.\Omega_\beta}\) represents the map
\(s(x)=b\) for \(x\in V\) and \(s(x)=\bot\) otherwise: the guard at
any related input equals \(\mathbf1_V(x)\delta_0\). Hence
\[
 s\le f,\qquad c\le b=s(a)\le g(a),\qquad
 f(a)=\sup_{c\ll f(a)}c\le g(a).
\]
As \(a\) is arbitrary, \(f=g\).
\end{proof}

\begin{lemma}\label[lemma]{pure-pcf:lem:finite-representative-separation}
Let \(M,N:\tau\) be closed original terms with distinct denotations,
and write \(\tau=\alpha_1\to\cdots\to\alpha_m\to\iota\).
There are auxiliary representatives \(B_i:\alpha_i\), using altogether
finitely many first-order Scott helpers, such that
\[
 \den{M B_1\cdots B_m}_C
 \neq
 \den{N B_1\cdots B_m}_C.
\]
Both ground outputs are subdistributions.
\end{lemma}

\begin{proof}
Define \(F_L(\vec x)=\den L_X(x_1)\cdots(x_m)\) for
\(L\in\{M,N\}\). By extensionality there are \(\vec a\), \(n\in\N\) and
\(q\in\mathbb Q\) such that, interchanging \(M,N\) if necessary,
\((F_N(\vec a))_n<q<(F_M(\vec a))_n\).
By Proposition~\ref{pure-pcf:prop:representatives}, the finite
product \(B=\prod_i\mathcal A_{\alpha_i}(a_i)\) is directed with
supremum \(\vec a\). Joint Scott continuity of application gives
\((F_M(\vec a))_n=\sup_{\vec b\in B}(F_M(\vec b))_n\).
Thus for some \(\vec b\in B\),
\[
 (F_N(\vec b))_n\le (F_N(\vec a))_n<q<(F_M(\vec b))_n.
\]
Choose \(B_i\) with \(\den{B_i}_C\mathrel{\mathcal R_{\alpha_i}}b_i\).
For \(L=M,N\), Lemma~\ref{pure-pcf:lem:cross-model} and \(m\)
applications of the arrow clause give
\[
 \den{L B_1\cdots B_m}_C\mathrel{\mathcal R_\iota}F_L(\vec b),
 \qquad \den{L B_1\cdots B_m}_C=F_L(\vec b)\in X .
\]
The union of the finite helper lists is finite. For \(m=0\), the
product \(B\) consists of the empty tuple and the same ground equality
applies.
\end{proof}

\subsection{Ground equations and polynomial reflection}
\label{sec:source-equations}

Apply the two programs to the finite witnesses. The resulting terms have
ground type and share a finite list of external symbols. Each saturated
call to an external symbol contributes one unknown ground reply.
Eliminating the other unknowns gives a query for every call and an
output for each term. Both are power series of total output mass at
most one for every independent choice of replies in \(X\); this is
the hypothesis needed for reflection.

For a countable set \(J\), write \(\mathcal M(J)=\N^{(J)}\) for the set
of finitely supported multiindices on \(J\).  If
\(\alpha\in\mathcal M(I\times\N)\), put
\[
 |\alpha|=\sum_{i,r}\alpha_{i,r},
 \qquad
 u^\alpha=\prod_{i,r}u_{i,r}^{\alpha_{i,r}},
\]
where factors with exponent zero are omitted.

\begin{definition}\label[definition]{pure-pcf:def:positive-series}
Let \(I\) be countable.  A normalized positive-series map
\(P:\PurePCFX^I\to\PurePCFX\) is specified by nonnegative real coefficients
\(p_{r,\alpha}\), for \(r\in\N\) and
\(\alpha\in\mathcal M(I\times\N)\), such that
\begin{equation}\label{pure-pcf:eq:refl-positive-series}
 P_r(u)=\sum_{\alpha}p_{r,\alpha}u^\alpha,
 \qquad
 \sum_r P_r(u)\leq1
 \quad (u\in\PurePCFX^I).
\end{equation}
All sums are nonnegative sums.  In particular, the mass bound is required
for every independent tuple of input vectors in \(\PurePCFX^I\).
\end{definition}

Such a map is Scott-continuous.  Indeed, every monomial is a
Scott-continuous function of finitely many coordinates, and each coordinate
of \(P\) is the directed supremum of its finite partial sums.  Directed
suprema commute with these nonnegative sums.  The same observation applies
to a family of normalized positive-series maps, with the product order
on the output.

By Lemma~\ref{pure-pcf:lem:extended-arithmetic}, the same coefficients as
in Definition~\ref{pure-pcf:def:positive-series} define a Scott-continuous
map
\[
 P^+:C^I\to C,\qquad P^+_r(u)=\sum_\alpha p_{r,\alpha}u^\alpha,
\]
which agrees with \(P\) on \(X^I\). This extension will be used for the
auxiliary interpretation of source terms.

A \emph{finite polynomial probe} is a test function of the following
form, later implemented by finite pPCF sampling. At arity \(d\), write
\begin{equation}\label{pure-pcf:eq:refl-polynomial-probe}
 p(x_1,\ldots,x_d)
 =\sum_{r,\alpha}c_{r,\alpha}x^\alpha\delta_r,
 \qquad
 \alpha\in\mathcal M(\{1,\ldots,d\}\times\N),
\end{equation}
where only finitely many coefficients are nonzero, all coefficients are
nonnegative dyadic rationals (numbers of the form \(k/2^m\)), and
\(\sum_{r,\alpha}c_{r,\alpha}\leq1\).  Such a probe maps
\(\PurePCFX^d\) to \(\PurePCFX\).

\paragraph{Head equations and their least solution.}

Fix finitely many external symbols
\(f_\ell:\iota^{d_\ell}\to\iota\), where
\(d_\ell\geq0\) is finite and the notation denotes a curried type.
Interpret them by arbitrary Scott maps
\(k_\ell:C^{d_\ell}\to C\). The case \(d_\ell=0\) is an external
ground constant. Let \(G\) be the set of all well-typed ground terms
whose free variables lie among these symbols. This set is countable,
since types, rational probability constants and finite syntax trees are countable.

For each \(t\in G\) introduce a coordinate \(x_t\in C\).
Write a term as \(H N_1\cdots N_k\), where \(H\) is not an
application. We call \(H\) its \emph{head} and the finite argument
list \((N_1,\ldots,N_k)\) its \emph{application spine}. Decompose
each ground term in this way.
The following equations define a Scott endomap of \(C^G\):
\begin{align}
 x_{\PurePCFNum n}&=\delta_n,&
 x_{\PurePCFCoin(p)}&=p\delta_0+(1-p)\delta_1,
 \label{pure-pcf:eq:head-constants}\\
 x_{\PurePCFSucc(M)}&=\operatorname{shift}(x_M),&
 x_{(\lambda y.P)N\vec N}&=x_{P[N/y]\vec N},
 \label{pure-pcf:eq:head-beta}\\
 x_{(\PurePCFFix P)\vec N}&=x_{P(\PurePCFFix P)\vec N},
 \label{pure-pcf:eq:head-fix}\\
 x_{(\PurePCFIf{A}{P}{z.Q})\vec N}
  &=(x_A)_0x_{P\vec N}
       +\sum_{r\geq0}(x_A)_{r+1}x_{Q[\PurePCFNum r/z]\vec N},
 \label{pure-pcf:eq:head-if}\\
 x_{f_\ell N_1\cdots N_{d_\ell}}
  &=k_\ell(x_{N_1},\ldots,x_{N_{d_\ell}}).
 \label{pure-pcf:eq:head-oracle}
\end{align}
In \eqref{pure-pcf:eq:head-if}, \(z\) is fresh for the spine \(\vec N\).
An external head in a ground term is saturated, and every one of its
arguments is ground. The equations therefore exhaust the ground syntax,
even when a term contains higher-type recursion or partially applied
external functions internally.

Denote the head endomap by \(H_k\) and the denotation tuple by
\(d=(\den t_C[k])_{t\in G}\). Substitution gives the beta row and
the least-fixed-point identity gives the unfolding row.
The conditional row follows by evaluating the pointwise weighted sum
at the fixed spine \(\vec N\). The other rows are semantic clauses,
so \(H_k(d)=d\). Write \(S_k(t)\) for coordinate \(t\) of \(\mu H_k\),
and abbreviate \(S_k(t)\) to \(S(t)\) at fixed \(k\). Then
\begin{equation}\label{pure-pcf:eq:head-denot-bound}
 S(t)=\sup_{j\ge0}(H_k^j(\bot))_t\le d_t=\den t_C[k].
\end{equation}
For the reverse inequality we use an adequacy-style logical predicate,
as in~\cite[Section~4]{rennela20}, with an additional case for each
external function on \(C\).

\begin{lemma}\label[lemma]{pure-pcf:lem:head-exactness}
For every external Scott tuple \(k\) and every \(t\in G\),
\[
 S_k(t)=\den t_C[k].
\]
\end{lemma}

The proof in Appendix~\ref{app:source-equation-proofs} establishes the
reverse of \eqref{pure-pcf:eq:head-denot-bound} by a logical predicate
on closing application spines. Its fixed-point case covers every
internal type.

\paragraph{Elimination of the pure equations.}

Here a row is \emph{pure} when its head is not an external call;
its right-hand side uses only the displayed arithmetic operations
and other state coordinates.

Let \(I\subseteq G\) consist of the saturated external-head states, write
\(u=(u_i)_{i\in I}\) for their values, and collect the remaining states
in \(z\). Write the equations as
\[
 z=P(z,u),\qquad
 u_i=k_{\ell(i)}(b_{i,1}(z,u),\ldots,b_{i,d_{\ell(i)}}(z,u)),
\]
where each \(b_{i,j}\) is a ground-state coordinate projection.
The output of a chosen ground term is another such projection.
The pure rows of \(P\) are constants, projections, shifts and
nonnegative countable polynomials of degree at most two.

\begin{lemma}[Normalization on independent replies]
\label{pure-pcf:lem:independent-replies}
For every \(u\in X^I\) and \(z\in X^{G\setminus I}\), every pure
row of \(P(z,u)\) is a subdistribution. In particular,
\(P(-,u)^j(0)\) is an array of subdistributions for every \(j\).
\end{lemma}

\begin{proof}
Let \(\|a\|_1=\sum_n a_n\), and assign arbitrary subdistributions to
all coordinates of \((z,u)\). The constant rows have mass one,
each projection has mass at most one, and
\(\|\operatorname{shift}(v)\|_1=\|v\|_1\). For the conditional row,
write \(a\) for its guard and \(v_j\) for the branch at answer \(j\).
Nonnegativity gives
\[
 \Big\|\sum_j a_j v_j\Big\|_1
 =\sum_n\sum_j a_j(v_j)_n
 =\sum_j a_j\sum_n(v_j)_n\le\sum_j a_j\le1 .
\]
These cases exhaust the pure rows. Hence
\(P(X^{G\setminus I},u)\subseteq X^{G\setminus I}\) for every \(u\in X^I\).
The last claim follows by induction from \(0\in X^{G\setminus I}\).
\end{proof}

\begin{proposition}\label[proposition]{pure-pcf:prop:source-normal-form}
For each ground term with the fixed external symbols, there are
normalized countable positive-series maps \(A_{i,j}:X^I\to X\) and
\(R:X^I\to X\) such that, for every Scott tuple
\(k_\ell:C^{d_\ell}\to C\), its auxiliary denotation is
\[
 R^+(u^k),\qquad
 u^k=\PurePCFLfp\bigl(u\mapsto
      (k_{\ell(i)}(A_{i,1}^+(u),\ldots,
                         A_{i,d_{\ell(i)}}^+(u)))_{i\in I}\bigr).
\]
The superscript \(+\) denotes evaluation of the same nonnegative
coefficients on \(C\). All internal types and fixed points in
the source term are unrestricted.
\end{proposition}

For fixed replies \(u\), form the least pure solution
\(Z(u)=\sup_n P(-,u)^n(0)\). The maps \(A_{i,j}\) and \(R\) are
the corresponding ground projections of \((Z(u),u)\).
Appendix~\ref{app:source-equation-proofs} proves the coefficient
formula on \(C^I\) and eliminates the pure rows by Beki\'c's
identity~\cite{bekic84}.

\paragraph{The reflection step.}
For normalized queries \(A_{i,j}\), fix two normalized output maps
\(R_P,R_Q\) and let \(u^k\) denote the least solution of the common system above.
Theorem~\ref{pure-pcf:thm:cone-reflection} in
Appendix~\ref{sec:reflection} gives the implication
\[
 \bigl(\exists k\quad R_P^+(u^k)\ne R_Q^+(u^k)\bigr)
 \quad\Longrightarrow\quad
 \bigl(\exists p\quad R_P^+(u^p)\ne R_Q^+(u^p)\bigr).
\]
Here \(k\) ranges over tuples of arbitrary Scott maps
\(C^{d_\ell}\to C\), and \(p\) over tuples of finite probes
in~\eqref{pure-pcf:eq:refl-polynomial-probe}. The same \(p_\ell\)
is used at every occurrence of the external symbol \(f_\ell\).
This implication concerns the two fixed outputs of the system.
It imposes no approximation relation between \(p_\ell\) and \(k_\ell\).
Applying it to the equations of the two ground terms gives the
following source-language result.

\begin{theorem}\label{pure-pcf:thm:source-reflection}
Let \(P,Q:\iota\) be source terms closed except for finitely many
first-order external symbols. Suppose their auxiliary denotations agree
for every simultaneous assignment of finite nonnegative dyadic coordinate
polynomials with finite output support and total coefficient sum at most
one. Then their auxiliary denotations agree for every simultaneous
assignment of Scott maps \(C^{d_\ell}\to C\).
\end{theorem}

\begin{proof}
Take \(G\) to be the ground terms over the union of the external
symbols of \(P,Q\). Proposition~\ref{pure-pcf:prop:source-normal-form}
gives common normalized queries \(A_{i,j}\), outputs \(R_P,R_Q\),
and one least reply tuple \(u^k\) for each assignment \(k\), satisfying
\[
 \den P_C[k]=R_P^+(u^k),\qquad \den Q_C[k]=R_Q^+(u^k).
\]
For each finite polynomial tuple \(p\), its coordinates restrict to
maps \(X^{d_\ell}\to X\). The Kleene iterates for \(u^p\) lie in
\(X^I\), by normalization of all queries and coefficient bounds on
the probes. Thus \(u^p\in X^I\) and the hypothesis gives
\(R_P(u^p)=R_Q(u^p)\) for every \(p\).
Theorem~\ref{pure-pcf:thm:cone-reflection} applied to
\((A_{i,j},R_P,R_Q)\) yields
\((\forall k)\ R_P^+(u^k)=R_Q^+(u^k)\), as required.
\end{proof}

\subsection{Definable tests and program equations}\label{pure-pcf:sec:fullabstraction}\label{sec:equational}

The construction uses finite sampling and products of coordinate tests,
as in the PCS testing terms of~\cite[Sections~1.3.4 and~4.2--4.3]{ept18}.
For substitution in the recursive equations we verify the formula on every
input of the extended cone.

\begin{lemma}\label[lemma]{pure-pcf:lem:polynomial-definability}
Every polynomial allowed in Theorem~\ref{pure-pcf:thm:source-reflection} is denoted
by a closed original term of the appropriate curried first-order type.
Its interpretation on all of \(C\) is the same polynomial formula.
The term uses no recursion except ground bottom.
\end{lemma}

\begin{proof}
For \(c\in C\), the ground tests of Section~\ref{sec:observations}
satisfy \(\den{T_n(x)}_C(c)=c_n\delta_0\). Indeed the zero clause gives
\(c_0\delta_0\), and at the induction step
\[
 \den{T_{n+1}(x)}_C(c)
 =\sum_{k\ge0}c_{k+1}\den{T_n(\underline k)}_C
 =\sum_{k\ge0}c_{k+1}\mathbf1_{\{n=k\}}\delta_0=c_{n+1}\delta_0.
\]
Fix an output \(r\). For a word \(w\) of pairs \((j,n)\), put
\(L_{\epsilon,r}=\underline r\) and
\(L_{(j,n)w,r}=\PurePCFIf{T_n(x_j)}{L_{w,r}}{z.\Omega_\iota}\).
The conditional clause gives
\[
 \den{L_{(j,n)w,r}}_C(\vec c)=(c_j)_n\den{L_{w,r}}_C(\vec c),
 \qquad
 \den{L_{w,r}}_C(\vec c)=\left(\prod_{(j,n)\ {\rm in}\ w}(c_j)_n\right)\delta_r ,
\]
where the second identity follows by word induction, counting repeated
positions separately. For a polynomial \(p\), take a common denominator
\(2^h\), write \(c_{r,\alpha}=m_{r,\alpha}/2^h\), and choose a word
\(w_\alpha\) with multiplicities \(\alpha\).
In a complete depth-\(h\) fair-coin tree label \(m_{r,\alpha}\) leaves
by \(L_{w_\alpha,r}\) for each pair, and the remaining
\(2^h-\sum_{r,\alpha}m_{r,\alpha}\ge0\) leaves by \(\Omega_\iota\).
Induction on the depth gives the average of all leaf denotations,
\(\sum_{r,\alpha}2^{-h}m_{r,\alpha}\vec c^\alpha\delta_r=p(\vec c)\).
Abstraction of the \(d\) inputs produces the claimed term, also when
\(d=0\).
\end{proof}

\begin{proof}[Proof of Theorem~\ref{pure-pcf:thm:efa}]
If \(\den M_X=\den N_X\), compositionality gives
\(\den{C[M]}_X=\den{C[N]}_X\) for every closing ground context \(C[-]\).
Proposition~\ref{pure-pcf:prop:adequacy} at coordinate zero gives \(M\ctxeq N\).

Suppose \(\den M_X\ne\den N_X\).
Lemma~\ref{pure-pcf:lem:finite-representative-separation} gives
auxiliary terms \(B_i\) and a finite tuple \(k\) of external Scott
maps such that for \(P=M B_1\cdots B_m,\ Q=N B_1\cdots B_m\),
\(\den P_C[k]\ne\den Q_C[k]\).
The contrapositive of Theorem~\ref{pure-pcf:thm:source-reflection} gives
a polynomial tuple \(p\) with \(\den P_C[p]\ne\den Q_C[p]\).
For every symbol \(f_\ell\), take a closed original \(U_\ell\) denoting
\(p_\ell\) on \(C^{d_\ell}\) by Lemma~\ref{pure-pcf:lem:polynomial-definability}.
Put \(B'_i=B_i[\vec U/\vec f]\). Substitution in \(C\) and
Lemma~\ref{pure-pcf:lem:cross-model} at ground type give
\[
 \den{M\vec B'}_X=\den{M\vec B'}_C=\den P_C[p]
       \ne\den Q_C[p]=\den{N\vec B'}_C=\den{N\vec B'}_X .
\]
Choose a differing coordinate \(n\), and set \(C[-]=T_n([-]\,\vec B')\).
For \(L=M,N\), adequacy and the numeral-test identity give
\(\Pr(C[L]\Downarrow0)=\bigl(\den{L\vec B'}_X\bigr)_n\).
Therefore \(M\not\simeq_{\mathrm{ctx}}N\).
\end{proof}

The PCS separation theorem uses a test indexed by a web point and a
finite tuple of rational parameters~\cite[Theorem~27]{ept18}.
In the Scott model the preceding proof bounds the recursion required
in the arguments of a separating context.

\begin{corollary}\label[corollary]{pure-pcf:cor:finite-separation-contexts}
If two closed original terms of the same type have different denotations, they can be
distinguished by applying them to closed arguments with no recursion
except typed bottom, and then performing an exact numeral test.
\end{corollary}

\begin{proof}
Let \(\mathcal F\) be the fragment allowing \(\mathsf{fix}\)
only in the terms \(\Omega_\sigma\). In the proof of
Theorem~\ref{pure-pcf:thm:efa} each \(B_i\) lies in \(\mathcal F\)
extended by external symbols, and each substituent \(U_\ell\) lies in
\(\mathcal F\) by Lemma~\ref{pure-pcf:lem:polynomial-definability}.
Substitution for a free symbol introduces only the fixed points
already present in the substituted term, so
\(B'_i=B_i[\vec U/\vec f]\in\mathcal F\). For the separating \(n\),
\[
 \Pr(T_n(M\vec B')\Downarrow0)\ne\Pr(T_n(N\vec B')\Downarrow0).\qedhere
\]
\end{proof}

To pass from closed to open terms, abstract the free variables and
apply the closed theorem at the resulting function type.

\begin{corollary}\label[corollary]{pure-pcf:cor:open-efa}
Let \(\Gamma\vdash M,N:\tau\), and define contextual equivalence by
all well-typed closing observation contexts, including contexts that bind
the variables specified by \(\Gamma\). Then
\[
 \Gamma\vdash M\ctxeq N:\tau
 \quad\Longleftrightarrow\quad
 \den{\Gamma\vdash M:\tau}_X
 =\den{\Gamma\vdash N:\tau}_X.
\]
\end{corollary}

\begin{proof}
Write \(\Gamma=(x_1:\sigma_1,\ldots,x_k:\sigma_k)\) and
\(\bar L=\lambda x_1\cdots x_k.L\). For every closing test \(C[-]\)
of the abstracted type, \(D[-]=C[\lambda x_1\cdots x_k.[-]]\) is
a permitted closing context for \(\Gamma\). Hence
\[
\begin{aligned}
 (\Gamma\vdash M\ctxeq N)
 &\Longrightarrow \bar M\ctxeq\bar N
 \Longrightarrow \den{\bar M}_X=\den{\bar N}_X\\
 &\Longrightarrow
  (\forall\vec a\in D_\Gamma)\
  \den M_X(\vec a)=\den{\bar M}_X(\vec a)
                  =\den{\bar N}_X(\vec a)=\den N_X(\vec a).
\end{aligned}
\]
The second implication is Theorem~\ref{pure-pcf:thm:efa}, and the
displayed applications are uncurried. Conversely, equality of the two
maps on \(D_\Gamma\) gives \(\den{\bar M}_X=\den{\bar N}_X\) by
currying. For every well-typed closing context \(C[-]\), the context
interpretation of Section~\ref{sec:denotational} then gives
\[
 \den{C[M]}_X=\den{C_z}_X(\den{\bar M}_X)
             =\den{C_z}_X(\den{\bar N}_X)=\den{C[N]}_X .
\]
Ground adequacy identifies the two zero-return probabilities.

\end{proof}

Both interpretations can now be compared on the same open judgement
and the same family of closing contexts.

\begin{corollary}[Agreement with PCS on program equations]
\label{fa:pcs-equations}
For two terms of the same judgement \(\Gamma\vdash M,N:\tau\),
\[
 \den{M}_X=\den{N}_X
 \quad\Longleftrightarrow\quad
 \den{M}_{\mathrm{PCS}}=\den{N}_{\mathrm{PCS}} .
\]
\end{corollary}
\begin{proof}
Let \(O_\Gamma(M,N)\) denote equality of the zero-return probabilities
in every closing context of \(\Gamma\vdash[-]:\tau\).
The rational coin and predecessor-binding reduction rules coincide in
the two presentations. Section~\ref{sec:observations} proves equivalence
of the one-hole and repeated-hole tests. We therefore have
\[
 \den M_X=\den N_X
 \ \Longleftrightarrow\ O_\Gamma(M,N)\
 \Longleftrightarrow\ \den M_{\mathrm{PCS}}=\den N_{\mathrm{PCS}} .
\]
The first equivalence is Corollary~\ref{pure-pcf:cor:open-efa}.
For the second, PCS soundness and reflection are stated for terms
in an arbitrary typing context \(\Gamma\)
in~\cite[Theorems~24 and~28]{ept18}.
\end{proof}

\subsection{The type boundary for order reflection}
\label{ppcf:ord:section}\label{sec:order}

Goubault-Larrecq uses a probability-threshold test to exhibit a
second-order obstruction in a model with a prevision layer at each
type~\cite[Propositions~8.5--8.6]{gl15}. We adapt the obstruction to
the full Scott function spaces. At first order, the PCS example
in~\cite[Section~4.3.2]{ept18} distinguishes the coefficient order
from contextual order: its two functions \(x\mapsto x_0\delta_0\) and
\(x\mapsto x_0^2\delta_0\) are pointwise comparable in the Scott model.

Write
\[
 \operatorname{ord}(\iota)=0,
 \qquad
 \operatorname{ord}(\sigma\to\tau)
   =\max\{\operatorname{ord}(\sigma)+1,\operatorname{ord}(\tau)\}.
\]
Thus the types of order at most one are exactly
\(\iota^k\to\iota\), where this notation denotes \(k\) curried
ground arguments and includes \(k=0\).  Semantic order always implies
contextual order, by compositional monotonicity and computational
adequacy.  The converse holds throughout this fragment.

\begin{lemma}\label{ppcf:ord:rational-tests}
Every finite-support rational subdistribution \(b\in\Delta_\N\)
is the denotation of a closed pPCF term \(R_b:\iota\).
Moreover, for every \(x\in\Delta_\N\), the finite-support rational
subdistributions below \(x\) form a directed set with supremum \(x\).
\end{lemma}

\begin{proof}
If \(b=0\), take \(R_b=\Omega_\iota\). Otherwise put
\(N=\max\operatorname{supp}(b)\). The finite rational sampler
\(R_b=\mathsf{ran}(b_0,\ldots,b_N)\)
of~\cite[Section~1.3.4]{ept18} is a term of the present rational-coin
language, with \(\Pr(R_b\Downarrow n)=b_n\) for all \(n\). Ground
adequacy yields \(\den{R_b}=b\).
For \(x\in X\), let \(B(x)\) consist of the finite rational vectors
below \(x\). Then \(0\in B(x)\) and
\(b,c\in B(x)\Rightarrow b\vee c\in B(x)\) since \(b\vee c\le x\).
For each \(n\),
\[
 x_n=\sup\{q\in\mathbb Q:0\le q\le x_n\}
 \le\sup_{b\in B(x)}b_n\le x_n,
\]
using the vectors \(q\delta_n\). Hence \(\sup B(x)=x\).
\end{proof}

At first order, ground adequacy~\cite[Theorem~4.4]{rennela20} lets a
context observe each output coordinate on rational inputs. Scott
continuity extends these inequalities to all inputs.

\begin{theorem}\label{ppcf:ord:first-order}
For closed pPCF terms \(M,N:\iota^k\to\iota\),
\[
 M\ctxleq N
 \quad\Longleftrightarrow\quad
 \den M\leq\den N.
\]
Consequently the model is equationally and order fully abstract at every
type of order at most one.
\end{theorem}

\begin{proof}
For \(L=M,N\) write \(F_L(\vec x)=\den L(x_1)\cdots(x_k)\).
Let \(B\) be the finite rational subdistributions. For \(\vec b\in B^k\)
and \(n\in\N\), Lemma~\ref{ppcf:ord:rational-tests} supplies the
source context \(C_{\vec b,n}[-]=T_n([-]R_{b_1}\cdots R_{b_k})\).
If \(M\ctxleq N\), ground adequacy and the defining test identity give
\[
 (F_M(\vec b))_n=\Pr(C_{\vec b,n}[M]\Downarrow0)
 \le\Pr(C_{\vec b,n}[N]\Downarrow0)=(F_N(\vec b))_n .
\]
For \(\vec x\in X^k\), put \(B_{\vec x}=\prod_{i=1}^k(B\cap{\downarrow}x_i)\).
The preceding lemma gives \(\sup B_{\vec x}=\vec x\);
joint Scott continuity therefore yields
\[
 F_M(\vec x)=\sup_{\vec b\in B_{\vec x}}F_M(\vec b)
       \le\sup_{\vec b\in B_{\vec x}}F_N(\vec b)=F_N(\vec x).
\]
For \(k=0\) the indexing product is the singleton empty tuple.
This proves \(\den M\le\den N\). For the converse apply
\eqref{ppcf:adequacy:order-sound}. Applying the resulting equivalence
in both directions and using antisymmetry yields equational full
abstraction.
\end{proof}

At second order, the contextual comparison follows from coefficient
order in PCS and its adequacy theorem~\cite[Theorem~22]{ept18}.
Two concrete inputs give opposite strict comparisons in the full Scott
space.

Let \(r\in(0,1)\cap\mathbb Q\).  Let \(R_r:\iota\) return zero
with probability \(r\) and otherwise diverge, so
\(\den{R_r}=r\delta_0\).  Write
\(P\oplus_r Q\) for the original-language macro choosing \(P\) with
probability \(r\) and \(Q\) with probability \(1-r\).  Define
\[
\begin{aligned}
 M_r&=\lambda f^{\iota\to\iota}.\,T_0(fR_r),\\
 N_r&=\lambda f^{\iota\to\iota}.\,
          \bigl(T_0(f\,\PurePCFNum0)
                   \oplus_r T_0(f\Omega_\iota)\bigr).
\end{aligned}
\]

\begin{theorem}\label{ppcf:ord:counterexample}
The closed terms \(M_r,N_r:(\iota\to\iota)\to\iota\) satisfy
\(M_r\ctxleq N_r\), and the contextual inequality is strict.
Their denotations are incomparable in the full Scott model. Both
directions of failure are witnessed by maps polynomial in \(x_0\).
\end{theorem}

\begin{proof}
Let \(u=(u_{\alpha,n})\) be a PCS input of type \(\iota\to\iota\);
\(\alpha\) ranges over finite multisets of naturals and
\(u(x)_n=\sum_\alpha u_{\alpha,n}x^\alpha\).
Write \(k[0]\) for the multiset of \(k\) zeros and
\(a_k=u_{k[0],0}\). Evaluation at \(r\delta_0,\delta_0,0\), followed by
the ground test \(T_0\), gives
\[
 \den{M_r}_{\rm PCS}(u)=\Bigl(\sum_{k\ge0}r^ka_k\Bigr)\delta_0,\qquad
 \den{N_r}_{\rm PCS}(u)=\Bigl(a_0+r\sum_{k\ge1}a_k\Bigr)\delta_0.
\]
As power series in the parameter \(u\), both expressions are supported
on singleton monomials \(a_k\) with output zero. Their coefficient
arrays are valid PCS morphisms: the coefficients are nonnegative and
evaluation sends every admissible input into the ground PCS by the
displayed semantic identities. The PCS morphism characterization and
uniqueness of coefficients \cite[Proposition~10 and Theorem~11]{ept18}
thus identify the arrays with the two denotations.
At \(k=0\) both coefficients are one, and at \(k\ge1\) they satisfy
\(r^k\le r\). All other coefficients vanish. For a closing ground context \(C[-]\)
put \(T=\den{\lambda h.C[h]}_{\rm PCS}\), with \(h\) fresh.
For PCS points \(v\le v'\) coefficientwise, its series satisfies
\(T(v)_0=\sum_\mu T_{\mu,0}v^\mu
         \le\sum_\mu T_{\mu,0}(v')^\mu=T(v')_0\).
Applying this inequality to the two coefficient arrays and using
PCS adequacy gives
\[
 \Pr(C[M_r]\Downarrow0)=\bigl(\den{C[M_r]}_{\rm PCS}\bigr)_0
 \le\bigl(\den{C[N_r]}_{\rm PCS}\bigr)_0=\Pr(C[N_r]\Downarrow0).
\]

For strictness take \(F_2=\lambda x^\iota.
\PurePCFIf{x}{T_0(x)}{z.\Omega_\iota}\). Its Scott denotation
is \(x\mapsto x_0^2\delta_0\), so Scott adequacy gives
\[
 \Pr(M_r F_2\Downarrow0)=r^2<r=\Pr(N_r F_2\Downarrow0).
\]
This also witnesses \(\den{N_r}\nleq\den{M_r}\).
For the other direction take
\(G(x)=(2x_0-x_0^2)\delta_0\).
The scalar polynomial \(g(t)=2t-t^2\) is increasing and continuous
on \([0,1]\), with values in that interval. Hence it preserves
directed suprema there, and \(G\) is a Scott-continuous map \(X\to X\).
Using \(g(0)=0\) and \(g(1)=1\) gives
\[
 \bigl(\den{M_r}(G)\bigr)_0=2r-r^2>r
   =\bigl(\den{N_r}(G)\bigr)_0 .\qedhere
\]
\end{proof}

The strict excess is \(r(1-r)\). The original threshold witness
\(H(x)=\mathbf1_{\{x_0>0\}}\delta_0\) also gives the second
comparison: \(H(r\delta_0)_0=1>r\).
The polynomial witness shows that the comparison already fails along
an ordinarily continuous scalar curve. Its negative quadratic
coefficient distinguishes it from the nonnegative power series in the
PCS argument.

Every type \(\rho\) has a unique curried decomposition
\(\beta_1\to\cdots\to\beta_k\to\iota\), where \(k\geq0\).
Define the constant-function embedding \(c_\rho:X\to D_\rho\) and its
left inverse \(p_\rho:D_\rho\to X\) by
\[
 c_\rho(x)(y_1,\ldots,y_k)=x,\qquad
 p_\rho(f)=f(\bot_{\beta_1},\ldots,\bot_{\beta_k}).
\]
For \(k=0\) both maps are identities. They are denoted by fixed
source terms, and \(p_\rho c_\rho=\id_X\). Write \(F=D_{\iota\to\iota}\).
For any arrow type \(\tau=\alpha_1\to\cdots\to\alpha_m\to\iota\),
\(m\geq1\), define
\begin{equation}\label{ppcf:eff:arrow-retract}
\begin{aligned}
 E_\tau(g)(x_1,\ldots,x_m)&=g(p_{\alpha_1}(x_1)),\\
 R_\tau(h)(x)&=h(c_{\alpha_1}(x),\bot_{\alpha_2},\ldots,\bot_{\alpha_m}).
\end{aligned}
\end{equation}
Again these maps are source-definable, and \(R_\tau E_\tau=\id_F\).

\begin{corollary}[Exact type boundary for order full abstraction]
\label{ord:exact-type-boundary}
For closed terms of type \(\tau\), contextual order agrees with Scott
order exactly when \(\operatorname{ord}(\tau)\leq1\). For a fixed open
judgement \(x_1:\sigma_1,\ldots,x_k:\sigma_k\vdash -:\tau\), the
corresponding condition is
\(\operatorname{ord}(\sigma_1\to\cdots\to\sigma_k\to\tau)\leq1\).
\end{corollary}
\begin{proof}
For \(\operatorname{ord}(\tau)\le1\) apply
Theorem~\ref{ppcf:ord:first-order}.
Write \(\tau=\alpha_1\to\cdots\to\alpha_m\to\iota\) with
\(\operatorname{ord}(\tau)\ge2\). Choose \(j\) with
\(\operatorname{ord}(\alpha_j)\ge1\).
For \(\nu=(\iota\to\iota)\to\iota\), define
\(e:D_\nu\to D_\tau\) and \(p:D_\tau\to D_\nu\) by
\[
 e(h)(\vec x)=h(R_{\alpha_j}(x_j)),\qquad
 p(k)(g)=k(\bot_{\alpha_1},\ldots,E_{\alpha_j}(g),\ldots,\bot_{\alpha_m}).
\]
Use the source terms from \eqref{ppcf:eff:arrow-retract} and typed
bottoms to denote \(e,p\) by \(\widehat e,\widehat p\).
For every \(h,g\),
\((pe)(h)(g)=h(R_{\alpha_j}E_{\alpha_j}(g))=h(g)\).
Write \(A=\widehat e M_r,\ B=\widehat e N_r\).
For every closing \(C[-]\) at \(\tau\), the context
\(C[\widehat e\,[-]]\) at \(\nu\) gives \(A\ctxleq B\) by
Theorem~\ref{ppcf:ord:counterexample}. Monotonicity of \(p\) gives
\[
 \den A\le\den B\ \Longrightarrow\
 \den{M_r}=p(\den A)\le p(\den B)=\den{N_r},
\]
contradicting the same theorem. Moreover \(C[-]=(\widehat p\,[-])F_2\)
has observation probabilities \(r^2<r\) at \(A,B\) by \(pe=\id\)
and ground adequacy. Thus the lifted contextual inequality is strict.

For the open case put \(\chi=\sigma_1\to\cdots\to\sigma_k\to\tau\)
and \(\bar L=\lambda x_1\cdots x_k.L\). Pointwise order of the open
denotations is equivalent by currying to order at \(\chi\).
The contextual preorders also correspond: a closed test \(D[-]\) of
\(\chi\) yields the open test \(D[\lambda\vec x.[-]]\), while an
open test \(C[-]\) yields the closed test \(C[[-]\,x_1\cdots x_k]\),
with the same bindings for the \(x_i\) at the hole. On insertion of
\(\bar L\), the latter has the observation of \(C[L]\) by the
semantic substitution law and ground adequacy. Thus the closed result
applies when \(\operatorname{ord}(\chi)\le1\). If the order is higher,
take the closed counterexample \(P,Q:\chi\) just obtained and use
\(P\,x_1\cdots x_k,Q\,x_1\cdots x_k\) in the open judgement.
Their abstractions denote \(P,Q\) by the semantic \(\eta\)-law,
so adequacy and the same context correspondence transfer both the
strict contextual comparison and the failure of Scott order.
\end{proof}

\section{Type domains and definability}
\label{ppcf:eff:section}\label{sec:effectivity}

Section~\ref{sec:l4-type-domains} classifies the orders \(D_\tau\)
arising from given types. Section~\ref{sec:carrier-recognition}
starts instead with an arbitrary poset \(A\) and recovers a type
whenever \(A\cong D_\tau\). We then fix a type and ask which of its
elements a program can denote. Section~\ref{sec:ground-definability}
answers this at ground type. Section~\ref{sec:function-effectivity}
exhibits effective maps at arrow types that no program denotes, and
Section~\ref{sec:intrinsic-definability} shows why definability
depends on the choice of coordinates. Section~\ref{sec:sequential-definability}
gives the criterion for definability at every type.

\subsection{Type isomorphism from the carrier order}
\label{sec:l4-type-domains}

In the pure arrow calculus, permutations of curried arguments generate
the provable type isomorphisms. Solov'ev gave a decision procedure for
universal isomorphism of product and arrow types~\cite{soloviev83}.
Bruce, Di~Cosmo and Longo give the arrow-only characterization, a
proof for cartesian closed categories, and the argument-matching algorithm~\cite[Proposition~4.8, Theorem~4.9 and
Corollary~4.10]{bdl92}. For the full Scott model with ground carrier
\(X\), we prove the converse specific to this interpretation. Namely,
every order isomorphism between two type carriers forces their types to
have the same tree.

Write a type uniquely in right-associated form
\(\tau=\alpha_1\to\cdots\to\alpha_m\to\iota\).
Define \(\mathcal T(\tau)\) to be the finite unordered rooted tree
whose immediate subtrees are
\(\mathcal T(\alpha_1),\ldots,\mathcal T(\alpha_m)\).
These form a \emph{multiset}: repeated arguments give repeated
subtrees. The ground type is a single node. A finite context is
represented by the multiset, or forest, of its type trees; the
empty context gives the empty forest.

In a product of pointed posets, the \emph{factor face} for coordinate
\(i\) consists of the elements whose other coordinates are bottom.

A \emph{pure lambda term} uses only variables, abstraction and
application. The semantic \(\beta\)-law is the substitution identity,
and the \(\eta\)-law is \(\lambda x.fx=f\) when \(x\) is fresh;
extensional equality in the function space gives this identity.

\begin{theorem}[Classification of full type carriers]
\label{l4type:classification}
For types \(\sigma,\tau\), the following
are equivalent:
\begin{enumerate}
\item \(D_\sigma\cong D_\tau\) as ordered sets;
\item \(\mathcal T(\sigma)\cong\mathcal T(\tau)\) as unordered
      rooted trees, with multiplicities;
\item a pair of pure \(\lambda\)-terms denotes mutually inverse
      functions on the full carriers \(D_\sigma,D_\tau\).
\end{enumerate}
For finite contexts, carrier isomorphism is equivalently forest
isomorphism, again retaining multiplicities.
\end{theorem}

The third clause asserts the existence of a defining pair of pure
terms. The proof constructs them by permuting curried arguments and
applying the recursively obtained witnesses at their types. For a type with argument domains
\(D_1,\ldots,D_m\), currying gives
\(D_\tau\cong[\prod_iD_i\to X]\). The converse rests on recovering
\(\prod_iD_i\) from this function space and recovering its individual
factors from the product order.

Put \(I=[0,1]\), and, for a nonempty pointed dcpo \(D\), write
\[
 F(D)=[D\to X],\qquad L(D)=[D\to I].
\]
Both function spaces carry the pointwise order. In \(L(D)\) arbitrary
joins and binary meets are computed pointwise. Indeed, for a family
\((u_j)_{j\in J}\subseteq L(D)\) and directed \(H\subseteq D\),
\[
 \sup_{j\in J}u_j(\sup H)
   =\sup_{j\in J}\sup_{x\in H}u_j(x)
   =\sup_{x\in H}\sup_{j\in J}u_j(x).
\]
For \(f,g\in L(D)\) and \(t\in[0,1)\),
\(\{f\wedge g>t\}=\{f>t\}\cap\{g>t\}\) is Scott open, so
\(f\wedge g\in L(D)\). Since minimum in \([0,1]\)
distributes over arbitrary suprema, \(L(D)\) is a frame. Its arbitrary
infima exist as joins of lower bounds.

A pointed poset is \emph{directly indecomposable} if every
presentation as a product of two posets has a one-element factor.
For a pointed poset \(A\), define the order invariants
\[
 J(A)=\{a\ne\bot:\downarrow a\text{ is directly indecomposable}\},
 \qquad M(A)=\operatorname{Max}J(A).
\]
Maximality here is taken in \(J(A)\), not in \(A\).

\begin{lemma}[Intrinsic output axes]\label{l4type:axes}
For every nonempty pointed dcpo \(D\), let \(c_n\) be the constant
function with value \(\delta_n\). Then
\[
 M(F(D))=\{c_n:n\in\N\},\qquad
 \downarrow c_n\cong L(D),
\]
and \(F(D)\) is directly indecomposable.
\end{lemma}
\begin{proof}
For \(f\in F(D)\) set \(f_n(x)=f(x)_n\). The maps
\[
 g\longmapsto(g_n)_n,\qquad
 (u_n)_n\longmapsto\bigl[x\mapsto(u_n(x))_n\bigr]
\]
are inverse order maps between \(\downarrow f\) and
\(\prod_n\downarrow_{L(D)} f_n\). Indeed,
\(\sum_nu_n(x)\le\sum_nf_n(x)\le1\), and for directed \(H\subseteq D\)
each coordinate satisfies \(u_n(\sup H)=\sup_{x\in H}u_n(x)\).
Consequently \(f\in J(F(D))\) implies that precisely one \(f_n\)
is nonzero, since two nonzero coordinates give a decomposition into
two nontrivial factors. In particular \(f\le c_n\) for some \(n\).

To determine the maximal such elements, observe that
\(\downarrow c_n\cong L(D)\). If \(h,k\in L(D)\) satisfy
\(h\wedge k=0\) and \(h\vee k=1\), then
\(\{h(\bot_D),k(\bot_D)\}=\{0,1\}\). Monotonicity of the function
taking value one at \(\bot_D\) forces \(\{h,k\}=\{0,1\}\).
If a bounded lattice is order-isomorphic to \(A\times B\), its two
factors inherit bounds and binary meets and joins by taking sections
of the product. For nontrivial \(A,B\) the elements \((1_A,0_B)\) and
\((0_A,1_B)\) would give a nontrivial complementary pair.
Hence \(L(D)\) is directly indecomposable and \(c_n\in J(F(D))\).
The mass bound implies \(c_n\le f\Rightarrow f=c_n\). Since every
member of \(J(F(D))\) lies below some \(c_n\), its maximal elements
are precisely the \(c_n\).

Suppose \(F(D)\cong A\times B\). For each \(n\), indecomposability
of \(\downarrow c_n\) places \(c_n\) in one of the two factor faces.
Since \(n\ne m\Rightarrow\{c_n,c_m\}\) has no upper bound and elements
of different faces have a common upper bound, all \(c_n\) belong to the
same face. For every \(f\in F(D)\),
\[
 f=\bigvee_n \bigl[x\mapsto f_n(x)\delta_n\bigr],
 \qquad [x\mapsto f_n(x)\delta_n]\le c_n .
\]
The join is bounded by \(f\) and computed coordinatewise. A factor
face is lower and contains the supremum of any subset having a
supremum in the product: the other coordinate of the supremum is
bottom. Hence the face is the whole product.
\end{proof}

\begin{lemma}[Canonical finite factors]\label{l4type:factor-uniqueness}
For nonempty pointed dcpos \(D_i,E_j\), an order isomorphism
\[
 \prod_{i=1}^{m}F(D_i)\cong\prod_{j=1}^{n}F(E_j)
\]
forces \(m=n\) and, after a permutation, isomorphisms of the
corresponding factors. Every such isomorphism acts factorwise after
this permutation. Empty products are included.
\end{lemma}
\begin{proof}
Each \(F(D_i)\) has a least element, hence is connected in its
comparability graph, and is directly indecomposable by
Lemma~\ref{l4type:axes}. The uniqueness and factorwise action
therefore follow from Hashimoto's product refinement
theorem~\cite[Theorem~1]{hashimoto48}; see also~\cite{hashimoto51}
and the strict formulation for a specified isomorphism
in~\cite[p.~13]{farley96}. The following formula recovers the
factor projections for use in the recognition theorem.
Write \(A=\prod_iF(D_i)\), and let \(\jmath_i\) insert a point into
coordinate \(i\), filling the remaining coordinates by bottom. Since
\(\downarrow a\cong\prod_i\downarrow a_i\),
\[
 J(A)=\coprod_i\jmath_i[J(F(D_i))],\qquad
 M(A)=\coprod_i B_i,\qquad B_i=\{\jmath_i(c_k):k\in\N\}
\]
by Lemma~\ref{l4type:axes}. Distinct axes in a single \(B_i\) have
no upper bound. Axes in different classes have the tuple containing
both components as an upper bound. Thus equality-or-incompatibility
on \(M(A)\) recovers exactly the sets \(B_i\).
For all \(a\in A\),
\[
 \rho_{B_i}(a):=\bigvee_{c\in B_i}(a\wedge c)=\jmath_i(a_i),
 \qquad a=\bigvee_i\rho_{B_i}(a).
\]
The first join exists below \(a\): its \(i\)-th component is the
join of the scalar-coordinate restrictions of \(a_i\).
An order isomorphism \(H:A\to\prod_jF(E_j)\) induces a bijection
\(B_i\mapsto B'_{\pi(i)}\), so \(m=n\), and
\(H\rho_{B_i}=\rho_{B'_{\pi(i)}}H\). Restricting \(H,H^{-1}\) to
the corresponding faces yields inverse factor isomorphisms
\(h_i:F(D_i)\to F(E_{\pi(i)})\). Applying \(H\) to the second
join gives \((H(a))_{\pi(i)}=h_i(a_i)\) for every \(i\).
The empty product is a singleton, with \(M(A)=\varnothing\).
Conversely a nonempty index set contributes at least one class \(B_i\).
\end{proof}

For a complete lattice \(L\), let \(P(L)\) be its proper binary
meet-prime elements:
\[
 p<1,\qquad a\wedge b\le p\Longrightarrow
                  a\le p\text{ or }b\le p.
\]
Let \(C(L)\) consist of those \(p\in P(L)\) whose upper interval
\(\uparrow_{P(L)}p\) is a chain.

A nonempty closed set \(K\) is \emph{irreducible} if any two
open sets meeting \(K\) have an intersection meeting \(K\).
A dcpo is \emph{Scott-sober} if each irreducible Scott-closed set
is \(\downarrow d\) for a unique \(d\). Continuous dcpos have
this property \cite[Proposition~7.2.27]{aj94}.

\begin{lemma}[Intrinsic input recovery]\label{l4type:input}
If \(D\) is nonempty, pointed and Scott-sober, the elements of
\(P(L(D))\) are exactly
\[
 p_{d,r}(x)=
 \begin{cases}r,&x\le d,\\1,&x\not\le d,
 \end{cases}
 \qquad d\in D,\quad 0\le r<1.
\]
Their order is
\[
 p_{d,r}\le p_{e,s}\quad\Longleftrightarrow\quad
 e\le d\text{ and }r\le s.
\]
In particular,
\[
 C(L(D))=\{p_{\bot,r}:0\le r<1\},\qquad
 \left(\downarrow_{P(L(D))}\min C(L(D))\right)^{\mathrm{op}}
       \cong D.
\]
\end{lemma}
\begin{proof}
For the Scott space \(\Sigma D\), the lattice of lower semicontinuous
\([0,1]\)-valued functions is \(L(D)\): both conditions on \(f\)
mean that \(\{x:f(x)>t\}\) is Scott open for every \(0\le t<1\).
In a distributive lattice, proper binary meet-irreducibility is
equivalent to meet-primality, since
\((a\vee p)\wedge(b\vee p)=(a\wedge b)\vee p\).
Nel's classification~\cite[Proposition~8(a), p.~672, and the
closed-interval extension on p.~673]{nel72} therefore identifies the
proper meet-primes with the functions equal to \(r\in[0,1)\) on a
nonempty irreducible closed set \(K\) and equal to \(1\) off \(K\).
By Scott sobriety \(K=\downarrow d\) for a unique \(d\in D\).

If \(p_{d,r}\le p_{e,s}\), evaluation at \(\bot_D\) gives \(r\le s\),
and evaluation at \(e\) gives \(p_{d,r}(e)\le s<1\), hence \(e\le d\).
Conversely, \(r\le s\) and \(e\le d\) imply the pointwise inequality
on \(\downarrow e\) and its complement. Thus
\[
 P(L(D))\cong D^{\rm op}\times[0,1),\qquad
 \uparrow(d,r)=(\downarrow d)^{\rm op}\times[r,1).
\]
For \(d\ne\bot_D\) and \(r<s<1\), the points \((\bot_D,r)\) and
\((d,s)\) in this upper interval are incomparable.
For \(d=\bot_D\) the interval is a chain. Hence
\[
 \min C(L(D))=p_{\bot_D,0},\qquad
 \downarrow_{P(L(D))}p_{\bot_D,0}=\{p_{d,0}:d\in D\}\cong D^{\rm op}.
 \qedhere
\]
\end{proof}

The preceding formula selects a copy of the input order inside the
meet-primes of any output axis. At the level of isomorphism classes
one can also cancel the directly indecomposable chain \([0,1)\) in
\(D^{\rm op}\times[0,1)\cong E^{\rm op}\times[0,1)\) by
Hashimoto's refinement theorem for connected posets
\cite[p.~13]{farley96}.

\begin{corollary}[Cancellation for probability-valued function spaces]
\label{l4type:cancellation}
For nonempty pointed Scott-sober dcpos \(D,E\),
\[
 [D\to X]\cong[E\to X]\quad\Longleftrightarrow\quad D\cong E
\]
as ordered sets.
\end{corollary}
\begin{proof}
Given an order isomorphism \(H:F(D)\to F(E)\), choose \(n\).
Lemma~\ref{l4type:axes} supplies \(m\) with \(H(c_n)=c_m\), and
restriction gives
\[
 L(D)\cong\downarrow c_n\xrightarrow{\ H\ }\downarrow c_m\cong L(E).
\]
An order isomorphism of these lattices preserves their proper
meet-primes, chain upper intervals and the minimum of \(C\).
Applying the reconstruction of Lemma~\ref{l4type:input} to both
lattices gives \(D\cong E\). Conversely, for an order isomorphism
\(h:E\to D\), precomposition gives inverse Scott function-space
isomorphisms \(f\mapsto f\circ h\) and \(g\mapsto g\circ h^{-1}\).
\end{proof}

\begin{proof}[Proof of Theorem~\ref{l4type:classification}]
For \(\sigma=\alpha_1\to\cdots\to\alpha_m\to\iota\) and
\(\tau=\beta_1\to\cdots\to\beta_n\to\iota\), write
\(A=\prod_iD_{\alpha_i}\), \(B=\prod_jD_{\beta_j}\).
Currying gives \(D_\sigma\cong F(A)\), \(D_\tau\cong F(B)\);
finite products of the pointed continuous carriers are pointed
continuous and Scott-sober. Therefore
\[
 \begin{aligned}
 D_\sigma\cong D_\tau &\ \Longrightarrow\ A\cong B\\
 &\ \Longrightarrow\ m=n\quad\text{and}\quad
   (\exists\pi\in S_m)(\forall i)\ D_{\alpha_i}\cong D_{\beta_{\pi(i)}} .
 \end{aligned}
\]
Corollary~\ref{l4type:cancellation} gives the first implication.
For the second, each factor is itself of the form \(F(D)\), so
Lemma~\ref{l4type:factor-uniqueness} applies. Induction on the sum of the two tree
sizes now gives isomorphic matched subtrees, and hence isomorphic
rooted trees. For \(m=0\) the second implication forces \(n=0\).

For the pure-term direction, the recursive argument permutation
of~\cite[Proposition~4.8]{bdl92} has the following witnesses.
Let \(\pi\) match the children of isomorphic rooted trees.
The induction hypothesis gives pure maps \(u_i:\alpha_i\to\beta_{\pi(i)}\)
and \(v_i:\beta_{\pi(i)}\to\alpha_i\), inverse on their carriers.
Define pure terms by abstraction in the following equations:
\[
 U(f)(\vec y)=f\bigl((v_i(y_{\pi(i)}))_i\bigr),\qquad
 V(g)(\vec x)=g\bigl((u_{\pi^{-1}(j)}(x_{\pi^{-1}(j)}))_j\bigr).
\]
For every \(f,g,\vec x,\vec y\), substitution gives
\[
 \begin{aligned}
 V(U(f))(\vec x)&=f\bigl((v_i(u_i(x_i)))_i\bigr)=f(\vec x),\\
 U(V(g))(\vec y)&=g\bigl((u_{\pi^{-1}(j)}(v_{\pi^{-1}(j)}(y_j)))_j\bigr)=g(\vec y).
 \end{aligned}
\]
At a leaf take \(U=V=\lambda x^\iota.x\). Thus (ii) implies (iii);
(iii) implies (i) since denotations of inverse terms are inverse order
maps. For a finite context apply factor uniqueness to its product;
in the converse direction take the product of the matched type
isomorphisms followed by the matching permutation. This also gives
the identity of the empty product for the empty forest.
\end{proof}

For example, take \(A=\iota\to\iota\) and \(B=\iota\).
The types \(A\to B\to\iota\) and \(B\to A\to\iota\) have the same
tree. The conversion \(f\mapsto\lambda b^B.\lambda a^A.f\,a\,b\)
and its inverse implement the root permutation.
On the other hand, \(\iota\to\iota\to\iota\) and
\((\iota\to\iota)\to\iota\) both have three nodes. The first root
has two children and the second has one, so their carriers are
nonisomorphic.

The classification concerns the existence of an isomorphism.
Even \(X\) has uncountably many individual order automorphisms:
each permutation \(\pi\) of \(\N\) sends \(x\) to
\((x_{\pi^{-1}(n)})_n\), and different permutations act differently
on the Dirac points. The grammar with rational coins has only
countably many closed terms, so uncountably many of these
automorphisms have no pPCF definition.

\subsection{Recognizing type carriers among posets}
\label{sec:carrier-recognition}

Theorem~\ref{l4type:classification} decides isomorphism for two
given type expressions: encode each node by the parenthesized,
lexicographically sorted list of its children's codes, counting
repetitions, and compare the root codes
\cite[Corollary~4.10]{bdl92}. Recognition starts from a poset
\(A\) without any given type, coordinate system, or candidate input
domain. We first recover an order \(D_L\) from a single output axis.
We then test whether all the axes together form the coordinates of
a map \(D_L\to X\). Finally, we split \(D_L\) into its argument
factors and repeat on those factors.

A \emph{frame} is a complete lattice in which finite meets
distribute over arbitrary joins. A complete lattice is
\emph{completely distributive} if
\[
 \bigwedge_{i\in I}\bigvee_{j\in J_i}x_{i,j}
 =
 \bigvee_{\phi\in\prod_{i\in I}J_i}
           \bigwedge_{i\in I}x_{i,\phi(i)}
\]
for every such family. A proper filter is an upper set containing
the top, excluding the bottom, and closed under finite meets.
It is \emph{completely prime} if membership of an arbitrary join
implies membership of some joined element.

\begin{definition}[Recognition conditions for a scalar function lattice]\label{l4type:scalar-cert}
A complete lattice \(L\) satisfies the \emph{scalar conditions} when
all three of the following hold.
\begin{enumerate}
\item \(L\) is completely distributive;
\item \(C(L)\cong[0,1)\); writing \(q=\min C(L)\), set
      \(K=\downarrow_{P(L)}q\);
\item for each \(p\in P(L)\), the elements
\[
 \kappa(p)=\max(K\cap\downarrow p),\qquad
 \lambda(p)=\min(C(L)\cap\uparrow p)
\]
exist, and \(p\mapsto(\kappa(p),\lambda(p))\) is an order
isomorphism \(P(L)\cong K\times C(L)\).
\end{enumerate}
Choose an order isomorphism \(v:[0,1)\to C(L)\) to set the numerical
scale on the recovered chain, and put
\(D_L=K^{\mathrm{op}}\). Write \(p_{d,t}\) for the prime with
rectangular coordinates \((d,v(t))\), using the underlying element
of \(K\) for \(d\), and define
\[
 e_v(b,d)=\sup\bigl(\{0\}\cup\{t\in[0,1):b\not\le p_{d,t}\}\bigr).
\]
\end{definition}

\begin{lemma}[Exact scalar reconstruction]\label{l4type:scalar}
A complete lattice satisfies the scalar conditions if and only if it is
isomorphic to \([D\to I]\) for a nonempty pointed continuous dcpo
\(D\). Under these conditions, \(D_L\) is such a dcpo and
\(b\mapsto e_v(b,-)\) is an isomorphism \(L\cong[D_L\to I]\).
\end{lemma}
The prime decomposition identifies the points of the open-set lattice
with pairs consisting of an input and a scalar threshold. The proof
in Appendix~\ref{app:order-reconstruction} constructs the isomorphism.

\begin{definition}[Recognition conditions for a probability-valued function space]
\label{l4type:prob-cert}
A nontrivial poset \(A\) satisfies the \emph{probability-function
conditions} when all of the following hold.
\begin{enumerate}
\item \(A\) is a pointed bounded-complete dcpo, and each principal
      ideal is a frame.
\item \(M=M(A)\) is countably infinite and, for every \(a\in A\),
\[
 a=\bigvee_{c\in M}(a\wedge c).
\]
\item For some \(c_*\in M\), the ideal \(L=\downarrow c_*\)
      satisfies the scalar conditions. There are order isomorphisms
      \(h_c:\downarrow c\to L\) for all \(c\in M\), with
      \(h_{c_*}=\id\).
\item There is one calibration, that is, one common scalar-coordinate
      isomorphism \(v:[0,1)\to C(L)\), such that,
      for every finite nonempty \(S_0\subseteq M\) and every
      choice \(b_c\le c\),
\[
 \{b_c:c\in S_0\}\text{ has an upper bound in }A
 \quad\Longleftrightarrow\quad
 \forall d\in D_L\quad
       \sum_{c\in S_0}e_v(h_c(b_c),d)\le1.
\]
\end{enumerate}
The quantifier order in (iii)--(iv) is \(\exists(c_*,(h_c)_c,v)\,\forall S_0\,\forall(b_c)_{c\in S_0}\). Thus a single choice of axis
identifications and scalar scale must account for every finite compatibility
test. This is where the usual real addition and the unit mass bound of
\(X\) enter the recognition criterion.
\end{definition}

\begin{theorem}[Recognition of probability function spaces]
\label{l4type:prob-recognition}
A poset \(A\) satisfies the probability-function conditions if and only if
\(A\cong[D\to X]\) for some nonempty pointed continuous dcpo
\(D\). In that case \(D\cong D_L\), so the isomorphism class of
the input is also determined by the order of \(A\).
\end{theorem}
In \(F(D)\) the axes are the constant functions with values
\(\delta_n\). Conversely, given the four conditions, enumerate the
axes as \((c_n)_n\). The map
\[
 a\longmapsto\bigl[d\mapsto
     (e_v(h_{c_n}(a\wedge c_n),d))_{n\in\N}\bigr]
\]
gives the isomorphism. Appendix~\ref{app:order-reconstruction}
proves that the common budget makes this map well defined and
surjective.

The finite factor projections used in Lemma~\ref{l4type:factor-uniqueness}
can also certify the existence of a product decomposition. The next
lemma gives sufficient conditions on the axes of the given order.

\begin{lemma}[Intrinsic finite-factor test]\label{l4type:factor-test}
Suppose a nontrivial poset \(A\) is a pointed bounded-complete dcpo
whose principal ideals are frames. Assume distinct members of
\(M(A)\) are orthogonal and
\(a=\bigvee_{c\in M(A)}(a\wedge c)\) for every \(a\).
Here orthogonality means \(c\wedge c'=\bot\), and incompatibility
means having no common upper bound. Suppose equality-or-incompatibility on \(M(A)\) is an equivalence
relation with finitely many nonempty classes \(B_1,\ldots,B_k\).
Put
\[
 \rho_B(a)=\bigvee_{c\in B}(a\wedge c),\qquad
 A_B=\operatorname{Fix}(\rho_B).
\]
If every tuple \(a_i\in A_{B_i}\) has a common upper bound in
\(A\), then
\[
 A\cong\prod_{i=1}^{k}A_{B_i},\qquad
 a\longmapsto(\rho_{B_i}(a))_i,
\]
and every \(A_{B_i}\) is directly indecomposable.
\end{lemma}
The inverse takes \((a_i)_i\) to its bounded join \(\bigvee_i a_i\).
Appendix~\ref{app:order-reconstruction} verifies that each
\(\rho_{B_i}\) retains exactly the coordinates in its class and
that the recovered faces are directly indecomposable.

For an order \(A\) satisfying the probability-function conditions,
the next theorem applies Lemma~\ref{l4type:factor-test} to its
\emph{recovered input} \(D_L\). The factor faces of this input
represent the curried arguments of the type.

\begin{theorem}[Recognition by a finite recursive decomposition]
\label{l4type:recognition}
A poset \(A\) is isomorphic to a type carrier if and only if there
is a finite rooted tree with root labelled \(A\) and nodes labelled
by posets \(A_v\) satisfying the following rules.
\begin{enumerate}
\item At each node \(v\), \(A_v\) satisfies
      Definition~\ref{l4type:prob-cert}. Let \(D_v=D_{L_v}\) be the
      input recovered from its reference axis.
\item If \(D_v\cong 1\), the node has no children. Otherwise
      \(D_v\) satisfies the hypotheses of Lemma~\ref{l4type:factor-test} and there is
      one child for each incompatibility class \(B\) of axes in
      \(M(D_v)\). Its label is the whole face
      \((D_v)_B=\operatorname{Fix}(\rho_B)\).
\end{enumerate}
A poset is isomorphic to a finite-context carrier if and only if it
is a singleton, or satisfies the hypotheses of Lemma~\ref{l4type:factor-test} and
each resulting factor face admits such a finite tree. The singleton
corresponds to the empty forest.
\end{theorem}

\begin{proof}
Suppose the finite tree exists. At a node \(v\), let \(D_v\)
denote its recovered input. By Theorem~\ref{l4type:prob-recognition},
\(A_v\cong [D_v\to X]\). Construct a type \(\tau_v\) by induction
on the height of \(v\). For a leaf \(D_v\cong1\), put
\(\tau_v=\iota\); evaluation at the unique point gives
\(A_v\cong[1\to X]\cong X\). For children \(v_1,\ldots,v_k\), choose
any ordering and put
\(\tau_v=\tau_{v_1}\to\cdots\to\tau_{v_k}\to\iota\).
Lemma~\ref{l4type:factor-test}, the induction hypothesis and currying give
\[
 D_v\cong\prod_{j=1}^k A_{v_j}\cong\prod_{j=1}^kD_{\tau_{v_j}},
 \qquad
 A_v\cong\left[\prod_{j=1}^k D_{\tau_{v_j}}\to X\right]\cong D_{\tau_v}.
\]
Apply this conclusion at the root.

Conversely, induct on the size of
\(\tau=\alpha_1\to\cdots\to\alpha_k\to\iota\).
Write \(E=\prod_jD_{\alpha_j}\).
Currying gives \(D_\tau\cong F(E)\), and
Theorem~\ref{l4type:prob-recognition} verifies the probability-function
conditions and recovers \(E\) up to isomorphism. If \(k=0\), the
recovered input is a singleton. For \(k>0\), write
\(D_{\alpha_j}=F(E_j)\) up to currying and let \(\iota_j\) insert an
element in product coordinate \(j\), with bottom elsewhere. By
Lemma~\ref{l4type:factor-uniqueness}, the incompatibility classes of
\(M(E)\) are \(B_j=\{\iota_j(c_n):n\in\N\}\), where
\(c_n\) is the constant \(\delta_n\) in \(F(E_j)\).
Principal ideals are products of frames, and distinct axes are
orthogonal. For \(x=(x_1,\ldots,x_k)\), generation by the output
coordinates gives
\[
 \rho_{B_j}(x)=\iota_j\!\left(\bigvee_n(x_j\wedge c_n)\right)
              =\iota_j(x_j),\qquad
 x=\bigvee_j\iota_j(x_j).
\]
The tuple \((y_1,\ldots,y_k)\) bounds \(\{\iota_j(y_j):1\le j\le k\}\).
Hence the factor test applies with faces precisely \(\iota_j(D_{\alpha_j})\).
Every \(\alpha_j\) is a strict subtype, so the induction hypotheses
give finite labelled trees for all children. Pull back the axis classes
and faces along the input isomorphism and attach the child trees at the root.

For a forest with roots \(v_1,\ldots,v_m\), the same factor test gives
\(A\cong\prod_j A_{v_j}\cong\prod_jD_{\tau_{v_j}}\). Conversely
the faces of a nonempty context product are exactly its factors by
the product computation above. The case \(m=0\) is the empty forest
and the singleton product. Uniqueness up to tree or forest isomorphism
follows from Theorem~\ref{l4type:classification}.
\end{proof}

For example, let \(A=[X\times X\to X]\). Each output axis has
principal ideal \(L(X\times X)\), whose prime slice recovers
\(D_L\cong X\times X\). On this input the two classes of axes are
\(\{(\delta_n,0):n\in\N\}\) and
\(\{(0,\delta_n):n\in\N\}\). Their projections send \((x,y)\)
to \((x,0)\) and \((0,y)\), respectively. Each face is a copy
of \(X\cong[1\to X]\), so each child is a leaf. The recovered tree
has two leaf children and represents \(\iota\to\iota\to\iota\).

This gives an order-theoretic characterization in the following
sense. An order isomorphism carries principal ideals, meet-primes,
upper bounds, and factor faces to their counterparts. It also
transports the witnesses \((c_*,(h_c)_c,v)\) in
Definition~\ref{l4type:prob-cert}. Existence of the decomposition
therefore depends only on the isomorphism class of \(A\).
Finiteness concerns the number of type nodes. Verifying a node
can require quantifying over entire lattices, countably many axes,
and all finite probability budgets. The string comparison for
given type expressions has no counterpart supplied here for an
arbitrary presentation of a poset.

We now fix a ground coordinate presentation and ask which
distributions a closed term can generate.

\subsection{Effective sampling at ground type}
\label{sec:l4-points}\label{sec:ground-definability}

Once a carrier has been recognized, which of its points are values of
programs? We start with closed ground terms, for which the answer is
expressed by lower approximations to the probabilities of returning
individual numerals. For a general finite context \(\Gamma\), write
\[
 \operatorname{Def}_{\Gamma,\tau}
 =\{\den M:D_\Gamma\to D_\tau\mid\Gamma\vdash M:\tau\}.
\]
Abstraction identifies these maps with definable points at the curried type.
Every type carrier contains a copy of the uncountable ground domain \(X\)
via constant functions, whereas source terms form a countable set.
We therefore ask which \emph{computable} points are denotable.
A name enumerates finite lower approximations. An effective name is
specified by an index for such an enumeration. An algorithm acting on
indices must produce its stated output whenever its input names are valid.

A set is \emph{computably enumerable} (c.e.) if an algorithm lists
exactly its members; it need not decide nonmembership. A real is
\emph{left-c.e.}, or lower semicomputable, if it is the supremum
of a computable increasing rational sequence. A family is
\emph{uniformly} left-c.e. if one algorithm supplies these sequences
from the coordinate index. No computable convergence rate or
computable total mass is required. A property is
\emph{semidecidable} when an algorithm halts precisely on its true
instances.

Let \(B\) consist of zero and all finite-support nonnegative rational
vectors of total mass strictly below one.  It is a countable basis of
\(\Delta_\N\), with
\begin{equation}\label{ppcf:eff:ground-wb}
 b\ll x
 \quad\Longleftrightarrow\quad
 b_i<x_i\quad\text{for every }i\text{ with }b_i>0.
\end{equation}
Indeed, strict inequalities at finitely many coordinates are witnessed
by one member of a directed family.  Conversely, \(b\ll x\) implies \(b\leq x\). If \(b_i=x_i>0\),
the directed sequence \((1-2^{-m})x\) has supremum \(x\) and no
member lies above \(b\).  Finite rational coordinate approximations
give the basis property.  Fix an effective enumeration \((b_j)\) of
\(B\).  A ground element \(x\) is \emph{computable} if
\(\{j:b_j\ll x\}\) is computably enumerable.

\begin{proposition}\label{ppcf:eff:ground-names}
For \(x\in\Delta_\N\), the following are equivalent:
\begin{enumerate}[label=\textup{(\roman*)}]
 \item \(x\) is a computable ground element;
 \item its coordinates \((x_n)_{n\in\N}\) are uniformly left-c.e.;
 \item there is a computable increasing sequence \((d_s)\) of
       finite-support dyadic subdistributions with supremum \(x\).
\end{enumerate}
The transformations between these names are effective.
\end{proposition}

\begin{proof}
Let \(W_x=\{j:b_j\ll x\}\), and put
\(L_x=\{(n,a):n\in\N,\ a\in\mathbb Q,\ 0<a<1,\ a<x_n\}\).
For \(0<a<1\), compute an index \(j(n,a)\) of \(a\delta_n\) by
searching the enumeration of finite rational vectors. By
\eqref{ppcf:eff:ground-wb},
\[
 (n,a)\in L_x\ \Longleftrightarrow\ j(n,a)\in W_x,\qquad
 j\in W_x\ \Longleftrightarrow\
  (\forall n\in\operatorname{supp}b_j)\ (n,b_j(n))\in L_x .
\]
The second conjunction is finite and is vacuous for \(b_j=0\).
Thus indices enumerating \(W_x\) and \(L_x\) are interconvertible.
If \(L_{x,s}\) denotes the portion enumerated by stage \(s\), then
\(q_{n,s}=\max(\{0\}\cup\{a:(n,a)\in L_{x,s}\})\uparrow x_n\).
Conversely, from computable \(q_{n,s}\uparrow x_n\) one enumerates
\(L_x\) by the test \(\exists s\ (a<q_{n,s})\). This establishes
\(\textup{(i)}\Leftrightarrow\textup{(ii)}\), including \(x_n=0,1\).

Taking \(q_{n,s}\ge0\), define
\[
 d_s(n)=\mathbf1_{\{n\le s\}}\,2^{-s}\lfloor 2^s q_{n,s}\rfloor.
\]
For \(n\le s\), \(2\lfloor2^s q_{n,s}\rfloor\le
\lfloor2^{s+1}q_{n,s+1}\rfloor\) and
\(0\le q_{n,s}-d_s(n)<2^{-s}\).
Thus \(0\le d_s\le d_{s+1}\le x\), \(\sum_n d_s(n)\le1\), and
\(\sup_s d_s(n)=x_n\) for every \(n\), proving \(\textup{(iii)}\).
Conversely \(q_{n,s}=d_s(n)\) gives \(\textup{(ii)}\).
All stage operations are computable uniformly in the input index.
\end{proof}

In fair-bit space \(2^\N\), a finite bit string \(s\) determines
a cylinder \([s]\) of probability \(2^{-|s|}\). Incomparable strings
determine disjoint cylinders. Finite unions of cylinders are clopen
and have dyadic mass. Enumerable unions are effectively open.
Shen, Uspensky and Vereshchagin characterize the output subdistributions
of fair-bit machines by uniform lower semicomputability
\cite[Section~4.1, Theorem~46]{suv17}. The next theorem realizes those
machines in typed pPCF. For distributions of total mass one, Dal~Lago
and Zorzi give a corresponding characterization in an untyped calculus
\cite[Theorems~8.5 and~8.10]{dlz12}.

\begin{theorem}\label{ppcf:eff:ground-universality}
A subdistribution \(x\in\Delta_\N\) is denoted by a closed pPCF
ground term if and only if its coordinates are uniformly left-c.e.
Equivalently, the ground denotations are exactly the computable points
of the presentation above.  Given an index for a valid effective lower
name, a finite denoting term can be produced effectively; fair coins
alone suffice for this direction.
\end{theorem}

\begin{proof}
For a closed \(M:\iota\), let \(\mathcal P_{\le s}(M,n)\) be its
first-arrival paths to \(\underline n\) of length at most \(s\).
The reduction tree is effectively finitely branching, with computable
rational edge weights. Hence
\[
 q_{n,s}=\sum_{\pi\in\mathcal P_{\le s}(M,n)}w(\pi)
 \quad\text{is computable in }(n,s),\qquad
 q_{n,s}\uparrow\Pr(M\Downarrow n)=(\den M)_n
\]
by adequacy. This proves the necessity.

For the converse let \(e\) enumerate a valid lower name of \(x\).
The construction of \cite[Theorem~46(b)]{suv17} gives, uniformly from
\(e\), a fair-bit machine with
\(\Pr(\text{machine outputs }n)=x_n\). Use a universal simulation
with initial configuration \(c_e\), computable from \(e\). Configurations
are natural numbers, and machine instructions are coded by total
computable functions \(\mathsf{kind},\mathsf{out},\mathsf{next},
\mathsf{left},\mathsf{right}:\N\to\N\). A kind is respectively
a return (\(0\)), a deterministic step (\(1\)), or a bit request (\(2\)).

For later use define strict ground binding, where \(Q:\tau\) and
the bound variable is fresh for \(M\), by
\[
 \mathsf{let}\ z=M\ \mathsf{in}\ Q
 :=\PurePCFIf{\PurePCFSucc(M)}{\Omega_\tau}{z.Q}.
\]
A run \(M\Downarrow\underline n\) selects \(Q[\underline n/z]\)
with the same probability, by the successor and positive conditional
rules. Primitive recursive functions on numeral inputs are definable
in deterministic PCF~\cite[Section~5, proof of Theorem~5.1]{plotkin77}.
In the present syntax a primitive recursion is implemented by a fixed
point, with the predecessor available in the positive branch; strict
binding forces its recursive result before applying the step function.
For composition, bind the intermediate results before calling the
outer function. To implement minimization of \(g(\vec x,n)\), take
the fixed point satisfying
\[
 S(\vec x,n)=\PurePCFIf{g(\vec x,n)}{n}{z.S(\vec x,\mathsf{succ}(n))}.
\]
On numeral inputs, inversion of the conditional rule and induction on
the number of positive tests give
\[
 S(\vec x,0)\Downarrow\underline m
 \iff g(\vec x,m)\Downarrow\underline0\ \land\
 (\forall j<m)(\exists k>0)\ g(\vec x,j)\Downarrow\underline k .
\]
Thus the instruction functions admit finite deterministic source definitions.

Let \(\mathcal U\) be the source functional at type
\((\iota\to\iota)\to(\iota\to\iota)\) given by the following cases
on the strictly bound \(z\) (finite branching on \(\mathsf{kind}(z)\)
expands into nested conditionals):
\[
 \mathcal U(u)(c)=\mathsf{let}\ z=c\ \mathsf{in}\
 \begin{cases}
  \mathsf{out}(z),&\mathsf{kind}(z)=0,\\
  u(\mathsf{next}(z)),&\mathsf{kind}(z)=1,\\
  u(\mathsf{left}(z))\oplus_{1/2}u(\mathsf{right}(z)),&\mathsf{kind}(z)=2.
 \end{cases}
\]
Let \(H_d(c,n)\) denote the return probability at \(n\) in at most
\(d\) machine instructions. Write \(u_d=\den{\mathcal U}^d(\bot)\).
We claim \(u_d(\delta_c)_n=H_d(c,n)\) for all \(d,c,n\). For \(d=0\)
both sides vanish. In the three successor cases the induction
hypothesis and the interpretation of \(\mathcal U\) give, respectively,
\[
 \mathbf1_{\{\mathsf{out}(c)=n\}},\qquad
 H_d(\mathsf{next}(c),n),\qquad
 \tfrac12 H_d(\mathsf{left}(c),n)+\tfrac12 H_d(\mathsf{right}(c),n).
\]
These are exactly the three values of \(H_{d+1}(c,n)\).
Taking suprema and using the fixed-point clause gives
\[
 \bigl(\den{(\mathsf{fix}\,\mathcal U)\,\underline{c_e}}\bigr)_n
 =\sup_d u_d(\delta_{c_e})_n=\sup_d H_d(c_e,n)=x_n.
\]
Only the initial numeral depends on \(e\). Proposition~\ref{ppcf:eff:ground-names}
identifies the coordinate lower names with the computable ground points.
\end{proof}

\subsection{Computable maps beyond the language}
\label{sec:function-effectivity}

At function types, a computable name can describe a map that the
language cannot implement. We first exhibit this failure on
\([X\to X]\) and then transport the witness to every arrow type.
At first order, the probabilistic coherence space (PCS) semantics
represents a program by a nonnegative power series
\cite[Section~2.6.1, Theorem~11]{ept18}. Along the ray \(p\delta_0\)
its coefficients have a direct operational meaning. Each demand for
the argument starts a fresh execution, and the coefficient of \(p^m\)
counts the terminating paths with exactly \(m\) successful demands.
This description gives uniform lower approximations to the coefficients.

\begin{lemma}\label{ppcf:eff:positive-support}
Let \(P:\iota\to\iota\) be a closed pPCF term and let \(n\in\N\).
There are uniformly left-c.e. coefficients \(a_m\geq0\), with
\(\sum_m a_m\leq1\), such that
\begin{equation}\label{ppcf:eff:positive-series}
 \bigl(\den P(p\delta_0)\bigr)_n
   =\sum_{m\geq0}a_m p^m
       \qquad(0\leq p\leq1).
\end{equation}
Consequently this observation either vanishes for every
\(p\in(0,1]\), or is positive for every \(p\in(0,1]\).
\end{lemma}

\begin{proof}
Introduce a marked constant \(b:\iota\) with sole edge
\(b\to\underline0\) of weight one. Let \(\mathcal B_m(n)\) be the
first-arrival paths \(\gamma:P b\to^*\underline n\) that contract
exactly \(m\) marked occurrences; ordinary substitution propagates
the mark to each copy. Write \(w_*(\gamma)\) for the product of the
unmarked edge weights. Define
\[
 a_{m,s}=\sum_{\substack{\gamma\in\mathcal B_m(n)\\|\gamma|\le s}}
        w_*(\gamma),\qquad a_m=\sup_s a_{m,s}.
\]
The sums at stage \(s\) are finite computable rationals, uniformly
in \(m,s\), since one can explore the entire finitely branching
reduction tree to depth \(s\).

For rational \(p\in[0,1]\), take
\(R_p=\PurePCFIf{\PurePCFCoin(p)}{\underline0}{z.\Omega_\iota}\).
In each active evaluation context \(E\), a successful marked demand
\(E[b]\to E[\underline0]\) expands into the segment
\[
 E[R_p]\xrightarrow{p}
 E[\PurePCFIf{\underline0}{\underline0}{z.\Omega_\iota}]
 \xrightarrow{1} E[\underline0].
\]
Selecting \(\underline1\) instead leads to \(E[\Omega_\iota]\),
which has no first-arrival path: the hole remains active at every
step of the divergent unfolding. Track the origins of the inserted
\(R_p\)'s by carrying their marks through substitution. At any prefix of a run from \(P R_p\), propagate the unique origin
annotation from the initial term, including when \(P\) already contains
a syntactically identical unmarked wrapper. The active position prescribes either an
ordinary edge (weights unchanged), or the displayed two-edge segment.
Induction on a marked path expands all marked edges; induction on an
instantiated terminating path contracts exactly those segments. The
two operations are inverse because ordinary edges preserve the origin
marks and a successful demand has just the displayed segment.
Consequently the first-arrival paths of \(P R_p\) to \(\underline n\)
are in bijection with
\[
 \coprod_{\substack{m\ge0\\p>0\ {\rm or}\ m=0}}\mathcal B_m(n),
 \qquad w(\operatorname{expand}_p(\gamma))=p^m w_*(\gamma).
\]
For \(p=0\) no positive-weight marked expansion exists when \(m>0\).
With \(0^0=1\), summation and adequacy give
\[
 (\den P(p\delta_0))_n
   =\Pr(P R_p\Downarrow n)
   =\sum_{m\ge0}a_m p^m .
\]
Taking \(p=1\) gives \(\sum_m a_m\le1\). For real \(p\in[0,1]\)
choose dyadics \(p_j\uparrow p\). Scott continuity of \(\den P\) and
monotone convergence for the nonnegative series give
\[
 (\den P(p\delta_0))_n=\sup_j\sum_m a_m p_j^m=\sum_m a_m p^m .
\]
For \(p>0\), the final sum is positive exactly when
\(\exists m\ (a_m>0)\), independently of \(p\).
\end{proof}

\paragraph{Two first-order obstructions.}\label{sec:first-order-definability}

Ehrhard, Pagani and Tasson already give a nondefinable polynomial
\(Q(x)=4x_0x_1\delta_0\) for the same pPCF language
\cite[Section~4.1]{ept18}. Indeed \(4x_0x_1\le(x_0+x_1)^2\le1\),
and multiplication of nonnegative reals preserves directed limits.
To transfer their example to the full Scott model, suppose a closed
\(P:\iota\to\iota\) denoted \(Q\). For each finite rational
\(b\in X\), take \(R_b\) from Lemma~\ref{ppcf:ord:rational-tests}.
Ground adequacy in both models
(Proposition~\ref{pure-pcf:prop:adequacy} and \cite[Theorem~22]{ept18})
gives \(\den{R_b}_{\rm PCS}=b\) and, for all \(n\),
\[
 \widehat{\den{P}_{\rm PCS}}(b)_n
 =\Pr(P\,R_b\Downarrow n)=(\den{P}_X(b))_n=Q(b)_n .
\]
For each \(x\in X\), the finite rational \(b\le x\) form a directed
family with supremum \(x\). Both maps preserve this supremum,
so \(\widehat{\den{P}_{\rm PCS}}=Q\) on \(X\).
By PCS extensionality \cite[Theorem~11]{ept18}, the PCS denotation
of \(P\) would be the nondefinable point of \cite[Section~4.1]{ept18},
a contradiction.

A second obstruction tests whether the probability of returning
zero exceeds a fixed rational threshold. Goubault-Larrecq proves
nondefinability of the termination-probability tester at
\(\mathrm{Unit}\to\mathrm{Unit}\) in his probabilistic prevision
models \cite[Proposition~8.6]{gl15}. For the numeral-zero tester on
\(X\), we compute its entire strict lower cut in a rational-step basis.

Use the standard rational-step basis of
\([\Delta_\N\to\Delta_\N]\).  For \(a,b\in B\), write
\[
 (a\Rightarrow b)(x)=
 \begin{cases}
  b,&a\ll x,\\
  0,&a\not\ll x.
 \end{cases}
\]
Finite compatible pointwise joins of these steps form a countable
basis of the function space. To see this, for a Scott map \(f\) take
the steps with \(b\ll f(a)\). Each is way below \(f\), by the
directed-evaluation argument in
Lemma~\ref{pure-pcf:lem:step-neighborhoods}. Their finite joins form
a directed family below \(f\). Given \(x\), the ground basis and
Scott continuity give
\[
 f(x)=\sup_{a\in B,\ a\ll x} f(a)
     =\sup_{a\in B,\ a\ll x}\sup_{b\in B,\ b\ll f(a)}b,
\]
so these finite joins have supremum \(f\).
Compatibility is effective: for each
subfamily, test whether its finitely many strict rational input
constraints can hold simultaneously, and, if so, whether the
coordinatewise maximum of its output vectors has mass at most one.
Both are finite rational tests.

This is an effective basis in the usual sense. For a finite rational
join \(H=\bigvee_i(a_i\Rightarrow b_i)\), choose effectively positive
dyadics \(\varepsilon_m\downarrow0\) with \(\varepsilon_1<1\) and
\((1+\varepsilon_1)\sum_n(a_i)_n<1\) for all \(i\), and put
\[
 H_m=\bigvee_i\bigl((1+\varepsilon_m)a_i
                 \Rightarrow(1-\varepsilon_m)b_i\bigr).
\]
Each generator is way below \(H\): its raised input lies in the
original step's activation set, and its lowered output is way below
the original output. Thus \(H_m\ll H\), and \(H_m\uparrow H\).
For finite rational joins \(G,H\), it follows that
\(G\ll H\) exactly when \(G\leq H_m\) for some \(m\).
Order between finite rational joins is decidable by partitioning their
finitely many input coordinates into activation regions; feasibility
and output comparison reduce to finite rational strict or weak linear
inequalities. Hence the basis way-below relation is computably
enumerable. As at ground type, a function is computable when its
strict lower set in this basis is computably enumerable. In particular the polynomial \(Q\) above is
computable in this function-space presentation. For \(a,b\in B\), the
test \(b\ll Q(a)\) is decidable by \eqref{ppcf:eff:ground-wb}, since
\(Q(a)\) is rational. The finite joins \(H\) of the selected steps are effectively enumerable,
directed, way below \(Q\), and have supremum \(Q\), by the basis
argument above. Thus \(G\ll Q\) iff \(G\le H\) for some such join.
The finite order test enumerates the strict lower cut.

Fix rational \(q\in(0,1)\), and put
\[
 \vartheta_q(x)=
 \begin{cases}
  \delta_0,&x_0>q,\\
  0,&x_0\leq q.
 \end{cases}
\]

\begin{theorem}\label{ppcf:eff:threshold}
The function \(\vartheta_q\) is a computable Scott-continuous
element of \([\Delta_\N\to\Delta_\N]\), but no closed pPCF term
of type \(\iota\to\iota\) denotes it.  Effective universality thus
holds at ground type and first fails at type order one.
\end{theorem}

\begin{proof}
For each directed \(D\subseteq X\),
\((\sup D)_0>q\) iff some \(x\in D\) satisfies \(x_0>q\). Together
with monotonicity of \(\vartheta_q\), this proves preservation of
directed suprema. For \(m\ge1\), set
\[
 t_m=q+(1-q)2^{-m},\qquad c_m=1-2^{-m},\qquad
 S_m=(t_m\delta_0\Rightarrow c_m\delta_0).
\]
Thus \(q<t_m\downarrow q\), \(c_m\uparrow1\) and
\(S_m(x)=\mathbf1_{\{x_0>t_m\}}c_m\delta_0\), whence
\(S_m\uparrow\vartheta_q\). Moreover \(S_m\ll\vartheta_q\): if
\(\vartheta_q\le\sup D'\) for directed \(D'\) in the function space,
then \(c_m\delta_0\ll\vartheta_q(t_m\delta_0)=\delta_0\) yields some
\(g\in D'\) with \(c_m\delta_0\le g(t_m\delta_0)\). For each active
\(x\) one has \(t_m\delta_0\le x\), and hence \(S_m(x)\le g(x)\).
At inactive \(x\), the same inequality follows from \(S_m(x)=0\).

For a finite compatible join \(G=\bigvee_i(a_i\Rightarrow b_i)\)
we obtain
\begin{equation}\label{ppcf:eff:threshold-lower-cut}
 G\ll\vartheta_q
 \quad\Longleftrightarrow\quad
 \bigl(\forall i:\ b_i\ne0\bigr)\
 \bigl[\operatorname{supp} b_i\subseteq\{0\}\ \land\ (a_i)_0>q\bigr].
\end{equation}
Indeed \(G\ll\vartheta_q\) yields \(G\le S_m\) for some \(m\).
For \(b_i\ne0\) and all sufficiently large \(k\),
\(x_k=(1+2^{-k})a_i\) satisfies
\(\sum_n x_k(n)<1\) and \(a_i\ll x_k\) by
\eqref{ppcf:eff:ground-wb}; these assertions include \(a_i=0\).
Thus \(0\ne b_i\le S_m(x_k)\), so
\(\operatorname{supp}b_i\subseteq\{0\}\) and
\((1+2^{-k})(a_i)_0>t_m\). Letting \(k\to\infty\) gives
\((a_i)_0\ge t_m>q\).
Conversely, under the right-hand condition choose one \(m\) with
\(t_m<(a_i)_0\) and \(c_m\ge(b_i)_0\) for every \(b_i\ne0\);
the finite list and \((b_i)_0<1\) ensure existence (any \(m\) works
for the empty list). Then
\(a_i\ll x\Rightarrow x_0>t_m\Rightarrow b_i\le S_m(x)\)
for all nonzero generators, so \(G\le S_m\ll\vartheta_q\).
The finite rational condition in \eqref{ppcf:eff:threshold-lower-cut}
decides the basis test and hence enumerates the lower name.

If \(\den P=\vartheta_q\), the function
\(h(p)=(\den P(p\delta_0))_0\) would satisfy
\(h(q/2)=0\) and \(h((q+1)/2)=1\). Both arguments are positive,
contradicting Lemma~\ref{ppcf:eff:positive-support}.
Theorem~\ref{ppcf:eff:ground-universality} gives universality at
order zero, and \(\iota\to\iota\) has order one.
\end{proof}

\paragraph{The effective presentation at all types.}
\label{sec:ambient-names}

The ground presentation extends to all types by the classical
ideal-completion and finite-step constructions for algebraic domains
\cite[Sections~2--4]{aj94}. We describe the codes and the retractions
explicitly to fix the meaning of \(\operatorname{Eff}_\tau\).

Let \(K_\iota=B\), ordered coordinatewise, and let
\(A_\iota=\operatorname{Idl}(B)\), the dcpo of nonempty directed lower
sets of \(B\), ordered by inclusion. For \(x\in X\) and \(J\in A_\iota\), put
\[
 e_\iota(x)=\{b\in B:b\ll x\},\qquad r_\iota(J)=\sup_X J.
\]
Then \(r_\iota e_\iota=\id_X\) and \(e_\iota r_\iota\leq\id_{A_\iota}\).
Indeed, if \(b\ll\sup J\), there is \(c\in J\) with \(b\leq c\), so
\(b\in J\). The basis property gives the first identity. For directed \((x_i)_i\subseteq X\), the finite strict inequalities
in \eqref{ppcf:eff:ground-wb} give \(e_\iota(\sup_i x_i)=\bigcup_i e_\iota(x_i)\).
For directed ideals \((J_i)_i\),
\(r_\iota(\bigcup_i J_i)=\sup_i r_\iota(J_i)\).
The principal ideals of \(B\) form an algebraic basis of \(A_\iota\). A finite family in \(B\) has a common upper
bound in \(B\) exactly when its coordinatewise maximum has mass
strictly less than one; in that case the maximum is its join.
For a family of ideals bounded by an ideal \(J\), its supremum is the
lower closure of all finite joins from its union (including the empty
join, zero). Each finite set of generators has a bound in \(J\), so
the joins exist in \(B\) and lie in \(J\). This proves bounded
completeness and gives the compact order and compatibility tests.

\begin{proposition}\label{ppcf:eff:full-names}
For each type \(\tau\), there are a computably presented
algebraic bounded-complete domain \(A_\tau\), a numbered set
\(K_\tau\) of its compact elements, and Scott-continuous maps
\[
 e_\tau:D_\tau\longrightarrow A_\tau,\qquad
 r_\tau:A_\tau\longrightarrow D_\tau,
 \qquad r_\tau e_\tau=\id,\quad e_\tau r_\tau\leq\id.
\]
The compact order, finite compatibility and bounded finite joins in
\(A_\tau\) are effective. The map \(P_\tau=e_\tau r_\tau\) is
computable on complete compact-ideal names. Define
\[
 I_\tau(x)=\{k\in K_\tau:k\leq e_\tau(x)\},\qquad
 \operatorname{Eff}_\tau=\{x:I_\tau(x)\text{ is c.e.}\}.
\]
Then \(I_\tau\) reflects order, preserves directed suprema as unions,
and is uniformly computably enumerable from the code of a closed
pPCF term denoting \(x\). In particular,
\(\operatorname{Def}_\tau\subseteq\operatorname{Eff}_\tau\).
At ground type and the first function type, this presentation agrees
on computable points with the presentations in the preceding subsections.
\end{proposition}
The proof in Appendix~\ref{app:compact-names} constructs the compact
tables for an exponential, computes the retraction on those tables,
and traces the interpretation of each source constructor on names.

The source-definable retractions \(E_\tau,R_\tau\) of
\eqref{ppcf:eff:arrow-retract} act effectively on the complete names of
Proposition~\ref{ppcf:eff:full-names}. Both maps preserve definability,
and \(E_\tau\) reflects it by the left-inverse identity.

\begin{corollary}\label{ppcf:eff:all-arrows}
For the uniform extensional presentation above,
\[
 \operatorname{Def}_\iota=\operatorname{Eff}_\iota,
 \qquad
 \operatorname{Def}_\tau\subsetneq\operatorname{Eff}_\tau
 \quad\text{for every arrow type }\tau.
\]
\end{corollary}
\begin{proof}
At \(\iota\), Proposition~\ref{ppcf:eff:full-names} and Theorem~\ref{ppcf:eff:ground-universality} identify both sets with the uniformly left-c.e. subdistributions. Fix an arrow type \(\tau\) and \(q\in\mathbb Q\cap(0,1)\). With \(x=E_\tau(\vartheta_q)\), computability of \(E_\tau\) gives \(x\in\operatorname{Eff}_\tau\). By \eqref{ppcf:eff:arrow-retract},
\[
 x\in\operatorname{Def}_\tau\ \Longrightarrow\
 R_\tau(x)\in\operatorname{Def}_{\iota\to\iota}
 \ \Longrightarrow\ \vartheta_q\in\operatorname{Def}_{\iota\to\iota},
\]
contrary to Theorem~\ref{ppcf:eff:threshold}. Thus \(x\) witnesses strictness of the inclusion in Proposition~\ref{ppcf:eff:full-names}.
\end{proof}

With the effective presentation above, currying identifies computable
maps \(D_\Gamma\to D_\tau\), for
\(\Gamma=(\gamma_1,\ldots,\gamma_r)\), with computable points at type
\(\gamma_1\to\cdots\to\gamma_r\to\tau\).
Consequently, effective universality for this hom-set holds if
and only if \(\Gamma\) is empty and \(\tau=\iota\). In every
other case the curried type is an arrow type, so the hom-set
contains an effective nondefinable map.

\subsection{Why the carrier order cannot identify programs}
\label{sec:intrinsic-definability}

A parameter-free condition on the bare carrier, whether expressed in
its order or its Scott topology, must be invariant under every
automorphism. Permuting the ground coordinates suffices to test
this requirement.

\begin{theorem}\label{ppcf:eff:automorphism}
For every type \(\tau\), \(\operatorname{Def}_\tau\)
is not invariant under order automorphisms of \(D_\tau\).
Consequently no parameter-free condition depending only on the
underlying order or Scott topology characterizes all its definable points.
\end{theorem}
\begin{proof}
Choose an infinite coinfinite non-c.e. set \(A\subseteq\N\) and a permutation \(\pi\) with \(\pi(2\N)=A\). Set \(\mu_{2n}=2^{-n-1}\), \(\mu_{2n+1}=0\) and \((T_\iota x)_k=x_{\pi^{-1}(k)}\). Coordinate permutations preserve the order and total mass; the inverse is induced by \(\pi^{-1}\). Theorem~\ref{ppcf:eff:ground-universality} gives \(\mu\in\operatorname{Def}_\iota\). If \(y\in\operatorname{Def}_\iota\) has uniform lower approximants \(q_{k,s}\uparrow y_k\), then
\[
 \operatorname{supp}(y)=\{k:\exists s\ q_{k,s}>0\}\text{ is c.e.},\qquad
 \operatorname{supp}(T_\iota\mu)=\pi(2\N)=A.
\]
Hence \(T_\iota\mu\notin\operatorname{Def}_\iota\). At arrow types define \(T_{\sigma\to\rho}f=T_\rho\circ f\circ T_\sigma^{-1}\). Conjugation preserves pointwise order, has inverse \(g\mapsto T_\rho^{-1}gT_\sigma\), and preserves Scott continuity because every order isomorphism of dcpos preserves directed suprema. For the constant embeddings, induction on the type gives, for every \(a\in D_\sigma\),
\[
 [T_{\sigma\to\rho}c_{\sigma\to\rho}(x)](a)
 = T_\rho c_\rho(x)=c_\rho(T_\iota x)
 =[c_{\sigma\to\rho}(T_\iota x)](a).
\]
Now \(c_\tau(\mu)\in\operatorname{Def}_\tau\), whereas
\(p_\tau T_\tau c_\tau(\mu)=p_\tau c_\tau T_\iota(\mu)=T_\iota\mu\notin\operatorname{Def}_\iota\).
Definability of \(p_\tau\) implies \(T_\tau c_\tau(\mu)\notin\operatorname{Def}_\tau\). Since each \(T_\tau\) is also a Scott homeomorphism, both invariance conditions fail.
\end{proof}

Thus recovering the type from its carrier leaves a second question
open: how can a name specify the order in which a program asks for
information? The next subsection records the successive queries of
each procedure and the variables available when it is called.

\subsection{Definable maps as effective sequential profiles}
\label{sec:sequential-definability}

Danos and Harmer assign probabilities to plays in game
semantics \cite{dh02}. Finite definability holds for probabilistic
innocent sheaves in the simply typed calculus of Tsukada and Ong
\cite[Theorem~84]{to14}, and for finite rational sequential innocent
pPCF strategies in the games of Castellan et al.~
\cite[Definition~4.6 and Theorem~4.7]{ccpw18}.
Sazonov had already characterized deterministic definability in the
standard continuous hierarchy through sequential strategies
\cite{saz76}, as recalled in \cite[Section~1]{saz07}. Here a name is a
possibly infinite table of terminal weights,
uniformly enumerable from below. Each entry records the preceding
queries and answers, and each argument procedure captures the
variables in scope at its query. We construct translations in both
directions between these names and source terms and prove that
they preserve interpretation at every Scott environment.

For example, \(x_0x_1\) can arise from a first query answered by zero
and a second answered by one, or from the reverse history. Each history
has a unit budget. This bounds their combined coefficient by two and
excludes \(4x_0x_1\delta_0\). Corollary~\ref{ppcf:eff:trace-characterization}
derives the coefficient comparison from the general representation.

\paragraph{Terminal weights and query budgets.}
Let \(J\) and \(O\) be effectively numbered countable query and output
label sets with decidable equality, and put \(H=(J\times\N)^*\).
The star denotes finite lists, including the empty history \(\epsilon\).
The coordinate \(a_{h,o}\) is an \emph{unconditional} terminal
weight: the measure in the private random choices of executions
that follow the specified answers in \(h\) and then return label
\(o\). It is not divided by the probability of reaching that history.
A deterministic answer strategy chooses one integer for every pair
consisting of a preceding history and a query.
A finite set of terminal coordinates \((h,o)\in H\times O\) is
\emph{compatible} if its histories never prescribe different answers
\(n,n'\) to the same query \(j\) at the same preceding history \(v\).
Thus it is compatible exactly when the finite prescriptions
\((v,j)\mapsto n\) extend to one deterministic answer strategy.
Set
\begin{equation}\label{ppcf:eff:capacity-domain}
 T(J,O)=\left\{a\in[0,1]^{H\times O}:
    \sum_{c\in S}a_c\leq1\text{ for every finite compatible }S\right\}.
\end{equation}
The order is coordinatewise. A related local response-weight bound
appears for probabilistic innocent strategies in
\cite[Definition~82]{to14}. Here the terminal weights determine the
least mass needed by each query via \eqref{ppcf:eff:query-budget}.
For example, take a single query
\(q\) to a ground variable and two possible terminal observations.
Give weight one to returning \(0\) after the answer \(0\), and weight
one to returning \(1\) after the answer \(1\). Give all other
terminals weight zero. These two histories prescribe different answers
at \((\epsilon,q)\), so every compatible set has weight at most one.
On input \(x\in X\) the output is
\(x_0\delta_0+x_1\delta_1\). The query has budget one even though
the two unconditional terminal weights sum to two.

We also record a standard domain class used in the next lemma.
A pointed dcpo is \emph{bifinite} if it admits a directed family
of finite-image Scott-continuous idempotents below the identity
with supremum the identity. An \emph{RB-domain} is a retract of
such a domain: there are Scott-continuous maps \(e:D\to B\),
\(r:B\to D\) with \(re=\id_D\).

\begin{lemma}\label{ppcf:eff:capacity}
The domain \(T(J,O)\) is bounded complete and has an effective
countable continuous basis of finite-support legal dyadic tables. Its
effective points are exactly the tables whose entries are uniformly
left-c.e. It is an RB-domain, hence an FS-domain. The same assertions
hold for an effectively indexed countable product of these domains.
For \(a\in T(J,O)\), define
\[
 A_a(h)=\sum_{o\in O}a_{h,o},\qquad
 B_a^0(h)=0,\qquad
 B_a^{d+1}(h)=A_a(h)+\sum_{j\in J}\sup_n B_a^d(h(j,n)),
\]
and \(B_a=\sup_d B_a^d\). The least query budget compatible with the
terminal weights is
\begin{equation}\label{ppcf:eff:query-budget}
 r_{h,j}=\sup_n B_a(h(j,n)),\qquad
 A_a(h)+\sum_jr_{h,j}\leq b_h,
 \quad b_\epsilon=1,\quad b_{h(j,n)}=r_{h,j}.
\end{equation}
The query weights are uniformly left-c.e. from an effective terminal
table.
\end{lemma}
Appendix~\ref{app:local-budgets} proves the domain and effectivity
assertions. For the budget formula, fix a terminal table and a
history. A deterministic strategy may select a separate answer for
each possible next query. Maximizing its total terminal weight
therefore takes a supremum over answers and a sum over queries, in
the order displayed above.

\paragraph{Scoped higher-type profiles.}
For a finite type context \(\Gamma\) and a type \(\tau\), form a
countable set of addresses \(U\) as follows. Write
\(\operatorname{args}(\rho)\) for the list of domains of the curried
type \(\rho\). The root \(\circ\) has local context
\(\Lambda_\circ=\Gamma,\operatorname{args}(\tau)\). At address \(u\)
put
\[
 J_u=\{(i,j):i<|\Lambda_u|,\ j\in\N\},\qquad
 H_u=(J_u\times\N)^*,\qquad O=\N\times\N.
\]
The number \(i\) specifies the head variable, and \(j\) distinguishes
occurrences with possibly different argument procedures. For each
\(h\in H_u\) and \(q=(i,j)\in J_u\), if the variable at \(i\) has
curried type \(\sigma_1\to\cdots\to\sigma_k\to\iota\), include a
child \(v=(u,h,q,l)\) for each \(1\leq l\leq k\), with local context
\(\Lambda_v=\Lambda_u,\operatorname{args}(\sigma_l)\). Addresses,
contexts and their local type checks are effectively given by this
inductive rule. The first coordinate of a terminal label \((m,j)\)
is the returned numeral; its second is a private occurrence label.
Define
\[
 T_{\Gamma,\tau}=\prod_{u\in U}T(J_u,O),\qquad
 T_{\Gamma,\tau}^{\rm eff}
 =\{a\in T_{\Gamma,\tau}:\text{the terminal coordinates are uniformly left-c.e.}\}.
\]
Legality at every address is part of the name: each finite compatible
set of terminals has total weight at most one. Uniformity refers to a single enumeration for
all addresses, histories and terminal labels of the given judgement.
Every address has its own unit budget. In particular, a parameter
procedure may be evaluated several times with fresh randomness; its
budget is not multiplied by the probability of the parent call.

We define an interpretation without reference to source definability.
Put \(\mathcal K=\prod_{u\in U}[D_{\Lambda_u}\to X]\).
For \(F\in\mathcal K\), \(\rho\in D_{\Lambda_u}\) and \(q=(i,j)\)
as above, let \(A_l^F(\rho)\) be the curried value of \(F_{(u,h,q,l)}\)
at the captured environment \(\rho\), of type \(\sigma_l\), and set
\[
 Q^F_{u,h,q}(\rho)=\rho_i(A_1^F(\rho))\cdots(A_k^F(\rho)).
\]
For a history \(h=((q_1,n_1),\ldots,(q_d,n_d))\), let
\[
 K^F_{u,h}(\rho)=\prod_{t=1}^d Q^F_{u,h_{<t},q_t}(\rho)(n_t),
 \qquad K^F_{u,\epsilon}(\rho)=1,
\]
where \(h_{<t}\) is the prefix of length \(t-1\). Put
\begin{equation}\label{ppcf:eff:profile-operator}
 \mathcal L(a,F)_u(\rho)(m)=\sum_{h\in H_u}\sum_{j\in\N}
           a_{u,h,(m,j)} K^F_{u,h}(\rho).
\end{equation}
To check the total output mass, suppress \(u,F,\rho\) and write
\(K_h=K^F_{u,h}(\rho)\). For every history \(h\),
\[
 K_h A_a(h)+\sum_{q,n}K_{h(q,n)}b_{h(q,n)}
 =K_h\!\left(A_a(h)+\sum_q r_{h,q}\sum_n Q^F_{u,h,q}(\rho)(n)\right)
 \leq K_h b_h .
\]
Summation over the first \(d\) levels gives, by induction on \(d\),
\[
 \sum_{|h|<d} K_h A_a(h)+\sum_{|h|=d}K_h b_h\le b_\epsilon=1.
\]
All terms are nonnegative, so \(\sum_h K_h A_a(h)\le1\).
For each fixed \(u,h,(m,j)\), the summand in
\eqref{ppcf:eff:profile-operator} is jointly Scott-continuous in
\((a,F,\rho)\) by evaluation, currying and finite multiplication.
For a directed family, a finite subsum preserves its supremum by the
common-upper-index property; taking the supremum over finite subsums
commutes with the directed supremum. Hence
\(\mathcal L:T_{\Gamma,\tau}\times\mathcal K\to\mathcal K\)
is Scott-continuous. Define the interpretation \(\Psi_{\Gamma,\tau}\) by
\begin{equation}\label{ppcf:eff:profile-interpretation}
 F_a=\sup_{d\geq0}\mathcal L(a,-)^d(\bot),\qquad
 \Psi_{\Gamma,\tau}(a)=\operatorname{curry}_{\operatorname{args}(\tau)}
                         (F_{a,\circ}).
\end{equation}
It is a Scott-continuous map into \([D_\Gamma\to D_\tau]\), by
parameterized Kleene iteration. The environments in this definition
range over the full Scott type domains.

For example, take a context with variables
\(f:(\iota\to\iota)\to\iota\) and \(y:\iota\). The term
\[
 f\,(\lambda x^\iota.\,\PurePCFIf{x}{y}{z.\Omega_\iota})
\]
queries \(f\) at the root. Its argument procedure captures \(y\)
and acquires a new variable \(x\). On a semantic environment
\((g,b)\in[[X\to X]\to X]\times X\) the argument denotes
\(v\mapsto v_0 b\), so the root denotes \(g(v\mapsto v_0 b)\).
This computes the interpretation for every Scott-continuous \(g\).

\begin{theorem}[Sequential representation]\label{ppcf:eff:profile-realization}
Let \(\operatorname{Def}_{\Gamma,\tau}\) be the set of maps
\(D_\Gamma\to D_\tau\) denoted by source judgments \(\Gamma\vdash M:\tau\).
Then for every finite context \(\Gamma\) and type \(\tau\),
\[
 \boxed{\operatorname{Def}_{\Gamma,\tau}
      =\Psi_{\Gamma,\tau}(T_{\Gamma,\tau}^{\rm eff}).}
\]
From a source term one can uniformly compute an effective legal
profile naming its denotation. Conversely, given an enumeration of
the lower coordinates of a promised legal profile, one can uniformly
produce a finite source term with the displayed interpretation.
Both translations preserve the complete Scott interpretation on all
of \(D_\Gamma\). Neither translation decides legality of an arbitrary
profile index.
\end{theorem}

For the forward direction, normalize a term to a typed procedure
tree. Let \(\Pi_{u,h,o}\) be the local paths that return \(o\) after
the answers in \(h\), and let \(k(p)\) count private fair bits on such
a path. For the reverse direction, allocate events \(E_{u,h,o}\) in
fair-bit space with measure \(\lambda\). The two constructions satisfy
\[
 a_{u,h,o}=\sum_{p\in\Pi_{u,h,o}}2^{-k(p)},\qquad
 \lambda(E_{u,h,o})=a_{u,h,o}.
\]
In the forward direction, compatible histories follow one fixed
answer strategy, so the returning paths for that strategy have
disjoint bit cylinders. In the reverse direction, the budgets in
\eqref{ppcf:eff:query-budget} supply disjoint events at every choice
and a copy of each query event at every possible answer. The finite
interpreter for the resulting tree is constructed in
Appendix~\ref{app:procedure-trees}. The path expansion and the proof
for nested parameter procedures are in
Appendix~\ref{app:profile-realization}.

\paragraph{First-order histories.}
With ground inputs only, a history is a word recording the variable
queried and the numeral received. There are no parameter procedures
to interpret, so the fixed-point formula reduces to an explicit sum.

\begin{corollary}\label{ppcf:eff:trace-characterization}
For \(k\geq0\), a Scott map \(f:X^k\to X\) is source-definable if and
only if there is a uniformly left-c.e. table \(t(w,m)\geq0\), with
\(w\in(\{1,\ldots,k\}\times\N)^*\), satisfying the terminal
compatibility budgets of \eqref{ppcf:eff:capacity-domain}, such that
\[
 f(x_1,\ldots,x_k)(m)=\sum_w t(w,m)
                         \prod_{(i,n)\text{ occurring in }w}x_i(n).
\]
The product counts repeated occurrences and the empty product equals
one. The representation requires an assignment to ordered histories
satisfying the stated budgets.
\end{corollary}
\begin{proof}
Let \(\pi\big( (((i_s,j_s),n_s))_{s=1}^d\big)=((i_s,n_s))_{s=1}^d\) forget private query labels (identify ground levels with \(1,\ldots,k\)). For a realizing profile \(a\) in Theorem~\ref{ppcf:eff:profile-realization} put
\[
 t(w,m)=\sum_{\pi h=w}\sum_j a_{\circ,h,(m,j)}.
\]
The countable nonnegative sum is uniformly left-c.e. If \(S\) is a finite compatible set of \((w,m)\), extend its prescriptions to a strategy \(s\). Then \(\widetilde s(h,(i,j))=s(\pi h,i)\) follows every fine terminal in \(U_S=\{(h,(m,j)):(\pi h,m)\in S\}\). Therefore
\[
 \sum_{(w,m)\in S}t(w,m)=\sup_{F\subseteq U_S,\ F\text{ finite}}
                   \sum_{c\in F}a_{\circ,c}\le1.
\]
Ground heads have no parameters, hence \(Q^F_{\circ,h,(i,j)}(x)=x_i\). In \eqref{ppcf:eff:profile-operator} group the terms by \(w=\pi h\): the common factor is \(\prod_{s=1}^{|w|}x_{i_s}(n_s)\). This gives the required formula.

Conversely let \(\ell(w)\) label each query in \(w\) with private index zero. Set \(a_{\circ,\ell(w),(m,0)}=t(w,m)\) and set every other entry to zero. On these coordinates \(\pi\ell=\id\), and compatible fine histories project to compatible histories because every private label is zero. The budget for a finite fine set is therefore bounded by the budget for its projected nonzero coordinates. The legal effective profile has the stated interpretation by the same substitution in \eqref{ppcf:eff:profile-operator}. Theorem~\ref{ppcf:eff:profile-realization} gives a finite defining term. At \(k=0\) only \(w=\epsilon\) occurs, with product one.
\end{proof}

For one input, put unit weight on the single terminal that returns
zero after receiving zero twice, and zero on every other terminal.
The table is legal and its denotation is \(x\mapsto x_0^2\delta_0\).
In contrast, the budget detects the polynomial \(Q(x)=4x_0x_1\delta_0\) of
\cite[Section~4.1]{ept18} directly. For \(k=1\) write words using
their answers. At \(x=u\delta_0+v\delta_1\), \(u,v>0\), \(u+v<1\),
the coefficient of \(uv\) at output zero is
\[
 t((0,1),0)+t((1,0),0)\le 1+1=2,
\]
by the budgets on singleton histories. The series converges absolutely
on \(|u|+|v|<1\), by domination at \((|u|,|v|)\). Uniqueness of
power-series coefficients would give coefficient \(4\) for \(Q\),
which is impossible.

\section{The category of definable maps}
\label{sec:l4-effective-category}

A context denotes a finite product of type domains. A morphism
between two such products is represented by a tuple of profiles,
one for each output. Theorem~\ref{ppcf:eff:profile-realization}
lets us compute composition, currying and least fixed points on
these names. Faithfulness follows directly from quotienting names
by equality of their interpreted maps. Effectivity of the operations
uses the two uniform translations of
Theorem~\ref{ppcf:eff:profile-realization}. The semantic functor takes values in
\(\omega\mathbf{FVA}\), where every Scott-continuous map between
two objects is an ambient morphism.

\subsection{Contexts and arrow names}

\begin{definition}\label{ppcf:l4:exact-category}
Objects are finite type contexts, including the empty context. For
\(A=(\alpha_1,\ldots,\alpha_r)\) and
\(B=(\beta_1,\ldots,\beta_s)\), let
\[
 D_A=\prod_{i=1}^rD_{\alpha_i},\qquad
 N(A,B)=\prod_{j=1}^s T_{\Gamma_A,\beta_j}^{\mathrm{eff}}.
\]
For \(a=(a_1,\ldots,a_s)\), put
\[
 J_0(a)=\langle\Psi_{\Gamma_A,\beta_1}(a_1),\ldots,
                 \Psi_{\Gamma_A,\beta_s}(a_s)\rangle:D_A\to D_B.
\]
Define \(a\equiv b\) when \(J_0(a)=J_0(b)\) on all of \(D_A\),
and set \(\mathcal E(A,B)=N(A,B)/{\equiv}\).
An effective operation on these names means an algorithm on indices
enumerating their lower coordinates, under the promise that the input
indices describe legal profiles.
\end{definition}

\subsection{Cartesian closed operations and recursion}

\begin{theorem}\label{ppcf:l4:effective-ccc}
The sets in Definition~\ref{ppcf:l4:exact-category} form a cartesian
closed category \(\mathcal E\). Identity, composition, pairing,
evaluation and currying are uniformly effective on legal names.
There are also uniformly effective parameterized least-fixed-point
operations. The interpretation induces a faithful strong cartesian
closed functor
\[
 J:\mathcal E\longrightarrow\omega\mathbf{FVA},\qquad
 J(A)=D_A,\qquad J([a])=J_0(a).
\]
For fixed contexts \(A,B\), its hom-set image is exactly the set of
source-definable tuple maps \(D_A\to D_B\). In particular
\(\mathcal E(1,(\tau))\cong\operatorname{Def}_\tau\).
The essential image on objects consists of the domains isomorphic
to finite context products, classified by finite forests in
Theorem~\ref{l4type:classification}. The functor is neither full
nor essentially surjective.
\end{theorem}

\begin{proof}
Write \(\mathsf T(A,B)\) for tuples of terms in context \(A\) with
result types \(B\), and \(\mathsf{Def}(A,B)=
\{\den t:t\in\mathsf T(A,B)\}\). Applied componentwise,
Theorem~\ref{ppcf:eff:profile-realization} gives uniform operations
\(C\) (compile) and \(E\) (extract) satisfying
\[
 \den{C(a)}=J_0(a),\qquad J_0(E(t))=\den t .
\]
Hence \(J_{A,B}:[a]\mapsto J_0(a)\) is onto \(\mathsf{Def}(A,B)\);
\(J_{A,B}([a])=J_{A,B}([b])\iff a\equiv b\) proves injectivity.

\emph{Identities and products.} At the level of names take
\(i_A=E(\vec x_A)\) and, for \(a:A\to B,\ b:B\to C'\), put
\(b*a=E(C(b)[C(a)/\vec x_B])\), with simultaneous
capture-avoiding substitution. Then
\[
 J_0(i_A)=\id_{D_A},\qquad J_0(b*a)=J_0(b)\circ J_0(a).
\]
Thus composition respects \(\equiv\); associativity and unit laws
follow by injectivity of \(J_{A,B}\) on each hom-set.
For each \(P\) there is one empty tuple in \(N(P,1)\).
For contexts \(A,B\), concatenate terms to pair two arrows; the
variable subtuples define \(\pi_A,\pi_B\). For all \(p\in D_P\),
\[
 J\langle f,g\rangle(p)=(Jf(p),Jg(p)),\qquad
 J\langle\pi_A h,\pi_B h\rangle(p)=Jh(p).
\]
The two projection identities and the displayed uniqueness identity
give the product universal property in the quotient.

\emph{Exponentials.} For \(A=(\alpha_i)_{i=1}^r\),
\(B=(\beta_j)_{j=1}^s\), put
\(B^A=(\alpha_1\to\cdots\to\alpha_r\to\beta_j)_j\) and use the
canonical isomorphism \(D_{B^A}\cong[D_A\to D_B]\).
On representatives, use the tuple
\((u_j\,x_1\cdots x_r)_j\) for evaluation and
\((\lambda x_1\cdots x_r.t_j)_j\) for currying \(t:P,A\to B\).
For \(p\in D_P,x\in D_A\), substitution and extensionality give
\[
 J(\mathrm{ev})(J(\Lambda t)(p),x)=Jt(p,x),\qquad
 J(\Lambda(\mathrm{ev}\circ\langle u\pi_P,\pi_A\rangle))(p)=Ju(p)
\]
for \(u:P\to B^A\). Injectivity on classes gives both inverse laws,
also for \(r=0\) or \(s=0\). All the displayed name operations
are compositions of \(C,E\) with finite syntactic constructions.
By Proposition~\ref{ppcf:struct:fva}, every \(D_A\) belongs to
\(\omega\mathbf{FVA}\). This full subcategory of \(\mathbf{DCPO}\)
contains the terminal domain and inherits finite products and the
full Scott exponential \([D_A\to D_B]\)
\cite[Definition~6.2 and Theorem~10.4(ii)--(iii)]{fva26}. Thus
\(J_0(a)\) is an ambient morphism. The product comparison is the
canonical regrouping of tuples, and the exponential comparison
\[
 D_{B^A}\ \cong\ \prod_{j=1}^{s}[D_A\to D_{\beta_j}]
          \ \cong\ [D_A\to D_B]
\]
is componentwise currying followed by tupling. Both comparisons and
their inverses are Scott-continuous, hence belong to
\(\omega\mathbf{FVA}\), and the evaluation identity above identifies
the second with the exponential comparison of \(J\). This proves
strong cartesian closedness. Composing \(J\) with the full inclusion
\(\omega\mathbf{FVA}\hookrightarrow\mathbf{FS}\) of
\cite[Theorem~10.4]{fva26} gives its FS-valued interpretation.

\emph{Parameterized fixed points.} We construct a name for
\(p\mapsto\mu_a f(p,a)\), uniformly in a name for \(f:P\times A\to A\),
by induction on the length of \(A\). For \(A=1\) take the empty tuple;
for \(A=(\tau)\) use \(\mathsf{fix}_\tau(\lambda a^\tau.f(p,a))\).
For \(A=B\times C'\) with both contexts nonempty and shorter,
apply Beki\'c's fixed-point decomposition \cite{bekic84}. Define
\[
\begin{aligned}
 h(p,b)&=\mu_c f_{C'}(p,b,c), & k(p,b)&=f_B(p,b,h(p,b)),\\
 b^*(p)&=\mu_b k(p,b), & c^*(p)&=h(p,b^*(p)).
\end{aligned}
\]
Apply the induction hypothesis first to \(f_{C'}\) with parameters
\((p,b)\), obtaining a name for \(h\). Composition gives a name for
\(k\); a second application with parameter \(p\) gives a name for
\(b^*\). Substituting \(b^*\) into \(h\) gives a name for \(c^*\).
Fix \(p\) and suppress it in the notation. Then
\(f_{C'}(b^*,c^*)=c^*\) and
\(f_B(b^*,c^*)=k(b^*)=b^*\).
For every prefixed point \((b,c)\) of \(f\), iteration from bottom
and monotonicity give
\[
\begin{aligned}
 f_{C'}(b,c)\le c
   &\ \Longrightarrow\ h(b)\le c,\\
 k(b)=f_B(b,h(b))\le f_B(b,c)\le b
   &\ \Longrightarrow\ b^*\le b,\\
 b^*\le b &\ \Longrightarrow\ c^*=h(b^*)\le h(b)\le c .
\end{aligned}
\]
Hence \((b^*,c^*)=\mu f\) for each \(p\). Lastly
\(J_{1,(\tau)}[\mathcal E(1,(\tau))]=\operatorname{Def}_\tau\).
By Theorem~\ref{ppcf:eff:threshold},
\(\vartheta_q\in[X\to X]\setminus\mathsf{Def}((\iota),(\iota))\);
so \(J_{(\iota),(\iota)}\) is not surjective. Finally, each finite
forest lists a context by reading its roots as types, and every
\(J(A)\) arises from that forest. For the two-element chain
\(2=\{0<1\}\), let \(e:2\to[0,1]\) include the endpoints and put
\(r(t)=\mathbf1_{\{t>1/2\}}\). A directed supremum exceeds \(1/2\)
exactly when some member does. Hence both maps are Scott-continuous
and \(re=\id_2\). Since \([0,1]\cong\Vsub 1\), the constant
factorization \(2\xrightarrow{e}\Vsub 1\xrightarrow{r}2\) witnesses
\(2\in\omega\mathbf{FVA}\). The empty context denotes a singleton.
Every nonempty product \(D_A\) contains a copy of the uncountable
domain \(X\), by taking iterated constant functions in one coordinate
and bottom elsewhere. Thus \(2\) is outside the essential image.
\end{proof}

\subsection{Equality of arrows and isomorphism of objects}

Sorting the finite forests decides whether two objects are isomorphic.
For equality of arrows the input presentation matters. Already on legal
closed ground names, equality has the following exact complexity.

\begin{proposition}[Complexity of closed ground equality]
\label{effect:ground-name-equality}
Under the promise that both indices name legal profiles, extensional
equality in \(\mathcal E(1,(\iota))\) is \(\Pi^0_2\)-complete. Here
the upper bound means agreement with a \(\Pi^0_2\) predicate on the
promised inputs. The many-one reductions for hardness always output
pairs of legal names.
\end{proposition}
\begin{proof}
There are no queries. For a legal index \(e\), its ground output at
\(n\) has mass \(\mu_e(n)=\sum_j a^e_{\circ,\epsilon,(n,j)}\).
Uniformly enumerate the set \(L_e\) of pairs \((n,q)\) with \(q\) a
positive dyadic rational strictly below this sum: dovetail finite
subtotals of lower approximations and enumerate a pair when a subtotal
exceeds \(q\). This enumeration is a procedure on arbitrary indices,
and gives the stated cuts on legal inputs. Two nonnegative coordinates
are equal exactly when their strict positive dyadic cuts coincide,
including at zero. If \(L_{e,s}\) is the finite set enumerated by
stage \(s\), equality on the promise is therefore expressed by
\[
 \forall z,s\;\exists t\quad
 \bigl(z\in L_{e,s}\Rightarrow z\in L_{f,t}\bigr)
 \ \land\
 \bigl(z\in L_{f,s}\Rightarrow z\in L_{e,t}\bigr).
\]

For hardness, write any \(\Pi^0_2\) predicate as
\(i\in P\iff\forall n\,\exists t\,R(i,n,t)\), with \(R\) decidable.
At stage \(s\), assign the root terminal \((n,0)\) weight
\(2^{-(n+1)}\) if \(n\le s\) and some \(t\le s\) satisfies
\(R(i,n,t)\); all remaining entries are zero. The finite tables
increase and have total mass at most \(\sum_n2^{-(n+1)}=1\).
Compare their limit with the fixed legal name assigning
\(2^{-(n+1)}\) to \((n,0)\) for every \(n\). These indices are
uniformly obtainable from \(i\), and the named distributions coincide
exactly when every \(n\) has a witness.
\end{proof}

\paragraph{Isomorphism classes of objects.}
Let \(\mathcal F(A)\) denote the finite forest of context \(A\).
Theorem~\ref{l4type:classification} and faithfulness of \(J\) give
\[
 A\cong_{\mathcal E} B\quad\Longleftrightarrow\quad
 D_A\cong D_B\quad\Longleftrightarrow\quad
 \mathcal F(A)\cong\mathcal F(B).
\]
Indeed, applying \(J\) preserves an inverse pair. Conversely, a forest
isomorphism gives mutually inverse definable tuple maps. Their names
exist by Theorem~\ref{ppcf:eff:profile-realization}, and faithfulness
makes their composites identities in \(\mathcal E\).
Sort the children at each node by their recursively computed codes,
and sort the roots by the same rule, retaining repetitions.
These canonical forests index an effective skeleton of
\(\mathcal E\). Decidability of object isomorphism is compatible with
the undecidability of arrow equality in
Proposition~\ref{effect:ground-name-equality}.

\section{Conclusion}\label{sec:conclusion}

In the full Scott model, a contextual equation between programs holds
precisely when their denotations agree on all semantic arguments.
The essential step is to turn a difference at an arbitrary argument
into a finite polynomial test expressible in the language. Inequalities
have a different boundary. Rational ground inputs detect every failure
of order at first order. At second order two polynomial inputs already
witness incomparable Scott values for a strictly contextually ordered
pair. For open judgements the boundary is the order of the type obtained
by abstracting the free variables.

The order of a type carrier determines its argument tree up to permutation
of siblings. The order-theoretic characterization reconstructs its
input and recursively identifying the input factors. For finite type
expressions, comparison of the resulting trees decides isomorphism.
For arbitrary posets, the criterion still quantifies over a common real
scale on the axes and all finite probability bounds.
On the fixed semantic carriers, effective sequential profiles determine
which maps admit programs, including their values at arbitrary Scott
inputs. The induced interpretation
\(J:\mathcal E\to\omega\mathbf{FVA}\) identifies each hom-set with its
definable tuple maps. Composition and currying act computably on names,
and extensional equality of legal closed ground names is \(\Pi^0_2\)-complete.

\section*{Acknowledgements}\addcontentsline{toc}{section}{Acknowledgements}
This article was prepared with substantial assistance from OpenAI's
ChatGPT. In preparing the manuscript, my role was to pose the research
questions, guide the AI's work, correct its direction when needed, and
ask for revisions that made its arguments clearer and easier to follow.
ChatGPT generated proposed mathematical arguments and drafted and
revised the exposition in response to that guidance.

The Lean code will be available at
\url{https://github.com/ChanYuxu/Recent-Progress-on--Domain-Theory}. 
After completing this article, I used GPT directly to explore sixteen
distinct approaches to the semantics of probabilistic programming
languages. Related results will be also available in the GitHub repository
linked above.

\appendix
\addtocontents{toc}{\protect\setcounter{tocdepth}{1}}

\section{Polynomial reflection for countable recursive systems}
\label{sec:reflection}\label{pure-pcf:sec:reflection}

Consider a countable system of ground equations that queries a finite
list of unknown functions. Theorem~\ref{pure-pcf:thm:countable-reflection}
recovers an invariant diagonal from equality of two outputs under
finite polynomial substitutions.
Theorem~\ref{pure-pcf:thm:cone-reflection} extends the resulting equality
to Scott functions whose values may have arbitrary mass. These two
theorems concern the system itself. Section~\ref{sec:source-equations}
supplies such a system for each pair of ground terms with external calls.

\subsection{Positive series and invariant diagonals}

Put \(X=\{x\in[0,\infty]^\N:\sum_n x_n\le1\}\) and
\(C=[0,\infty]^\N\), ordered coordinatewise.
A normalized positive series on \(X^I\) has nonnegative coefficients
and total output mass at most one for every independently chosen
\(u\in X^I\), as in Definition~\ref{pure-pcf:def:positive-series}.
A probe is a finite vector-valued coordinate polynomial with
nonnegative dyadic coefficients whose sum over all monomials and
output coordinates is at most one, as in
\eqref{pure-pcf:eq:refl-polynomial-probe}. The convention
\(0\cdot\infty=\infty\cdot0=0\) defines monomials on \(C\);
a factor of exponent zero contributes one.

\begin{lemma}\label[lemma]{pure-pcf:lem:extended-arithmetic}
Addition and multiplication of extended nonnegative scalars are jointly
Scott-continuous.  Multiplication distributes over nonnegative countable
sums, and these sums commute with directed suprema. 
\end{lemma}

\begin{proof}
Let \((a_t,b_t)_{t\in T}\) be directed with supremum \((a,b)\).
For \(u\in[0,\infty]\), put
\(L(u)=\{0\}\cup\{r\in\mathbb Q:0<r<u\}\).
For \(r\in L(a),s\in L(b)\), directedness gives a common \(t\) with
\(r\le a_t,\ s\le b_t\). For \(\star\in\{+,\cdot\}\), therefore,
\[
 a\star b=\sup_{r\in L(a),\,s\in L(b)}r\star s
          \le\sup_t(a_t\star b_t)\le a\star b.
\]
The scalar identity on the left follows by real approximation at finite
endpoints and unboundedness at an infinite endpoint. For a zero factor
both products are zero, including \(0\cdot\infty\).
For directed \((v^t)\subseteq[0,\infty]^J\), finite addition gives
\[
 \sum_{j\in J}\sup_t v_j^t
 =\sup_{F\subseteq_{\rm fin}J}\sup_t\sum_{j\in F}v_j^t
 =\sup_t\sup_{F\subseteq_{\rm fin}J}\sum_{j\in F}v_j^t
 =\sup_t\sum_{j\in J}v_j^t .
\]
For finite \(a\), continuity and finite distributivity give
\(a\sum_jv_j=\sup_F\sum_{j\in F}av_j=\sum_jav_j\).
For \(a=\infty\) both sides are zero if every \(v_j=0\), and are
infinite if some \(v_j>0\).
\end{proof}

Fix a finite set \(\mathcal L\) of labels and, for each
\(\ell\in\mathcal L\), a finite arity \(d_\ell\geq0\).  Let \(I\)
be a countable set equipped with a labelling map
\(\ell:I\to\mathcal L\).  For every \(i\in I\) and
\(1\leq j\leq d_{\ell(i)}\), let
\(A_{i,j}:\PurePCFX^I\to\PurePCFX\) be a normalized positive-series map.  Let
\(R_1,R_2:\PurePCFX^I\to\PurePCFX\) be two further such maps.  A tuple of Scott
maps \(f_\ell:\PurePCFX^{d_\ell}\to\PurePCFX\) determines the system
\begin{equation}\label{pure-pcf:eq:refl-oracle-system}
 F_f(u)_i
 =f_{\ell(i)}\bigl(A_{i,1}(u),\ldots,A_{i,d_{\ell(i)}}(u)\bigr),
 \qquad
 u^f=\PurePCFLfp(F_f)=\sup_{n\geq0}F_f^n(0).
\end{equation}
When \(d_\ell=0\), the map \(f_\ell\) is simply an element of
\(\PurePCFX\), and the argument tuple in~\eqref{pure-pcf:eq:refl-oracle-system} is
empty.

For a partition \(\pi\) of \(I\), set
\[
 D_\pi(\PurePCFX)
 =\{u\in\PurePCFX^I: u_i=u_{i'}\text{ whenever }i\sim_\pi i'\}.
\]

\begin{theorem}\label{pure-pcf:thm:countable-reflection}
Suppose that
\[
 R_1(u^p)=R_2(u^p)
\]
for every tuple of finite polynomial probes \((p_\ell)_{\ell\in\mathcal L}\).
There is a partition \(\pi\) of \(I\), refining the labelling, such
that, for every \(u\in D_\pi(\PurePCFX)\),
\begin{align}
 R_1(u)&=R_2(u),\label{pure-pcf:eq:refl-output-diagonal}\\
 A_{i,j}(u)&=A_{i',j}(u)
 \quad\bigl(i\sim_\pi i',\ 1\leq j\leq d_{\ell(i)}\bigr).
 \label{pure-pcf:eq:refl-query-diagonal}
\end{align}
Consequently \(R_1(u^f)=R_2(u^f)\) for every tuple of Scott maps
\(f_\ell:\PurePCFX^{d_\ell}\to\PurePCFX\).
\end{theorem}

For finite coupled-cell networks, Golubitsky, Stewart and T\"or\"ok
recover an invariant diagonal from persistence of a hyperbolic
equilibrium's synchrony pattern under small admissible
perturbations~\cite[Theorems~4.3 and~7.6]{gst05}.
The hypothesis here concerns equality of two outputs at polynomial
least fixed points, and the state set may be countable.

For an example, take three states \(a,b,c\) with one unary label and
outputs \(R_1(u)=u_a\), \(R_2(u)=u_b\). Set
\[
 A_a(u)=\tfrac12(u_a+u_c),\qquad
 A_b(u)=\tfrac12(u_b+u_c),\qquad A_c(u)=\delta_1 .
\]
The queries are normalized for all independent replies. Although the
first two query formulas differ when \(u_a\ne u_b\), they agree
on the diagonal \(u_a=u_b\). Starting at zero, every Kleene iterate
therefore satisfies this equality, for every choice of the common
Scott function. The partition \(\{\{a,b\},\{c\}\}\) witnesses the
conclusion. The general theorem obtains a suitable diagonal from
equality observed only at polynomial instances.

Lemma~\ref{pure-pcf:lem:refl-analytic-lfp} constructs an analytic
family \(\Psi\) whose positive real instances are least fixed points
obtained as increasing limits of polynomial instances.
Lemmas~\ref{pure-pcf:lem:refl-generic-density}
and~\ref{pure-pcf:lem:refl-resolvent-density} identify the weak
closure of the derivative range at a suitable parameter with the
linear space of the required diagonal.
Lemma~\ref{pure-pcf:lem:refl-all-jets} then propagates an identity
on the family to the whole diagonal. We use Banach-space
analytic calculus~\cite[Chapters~I--II and IV]{mujica86}, Baire
category and separation for weak topologies%
~\cite[Theorems~2.2, 3.5 and~3.10]{rudin91}.

\subsection{Analytic extensions and a separating dual pair}

A map between complex Banach spaces is \emph{analytic} when it
locally has a norm-convergent expansion in continuous homogeneous
polynomials. We write \(D^kP(u)\) for its \(k\)-th derivative,
a continuous \(k\)-linear map. The real derivatives below are the
restrictions of these derivatives to the real subspaces.

Assume for the moment that \(I\ne\varnothing\), and put
\[
 E_{\R}=\ell^\infty\bigl(I;\ell^1(\N;\R)\bigr),
 \qquad
 E=\ell^\infty\bigl(I;\ell^1(\N;\PurePCFComplex)\bigr),
 \qquad
 \|u\|=\sup_i\sum_r|u_{i,r}|.
\]
The positive closed unit ball of \(E_{\R}\) is \(\PurePCFX^I\).  Write
\(B_E=\{z\in E:\|z\|<1\}\).  We use the real testing space
\[
 Y=\ell^1\bigl(I;\ell^\infty(\N;\R)\bigr),
 \qquad
 \langle\lambda,u\rangle
 =\sum_i\sum_r\lambda_{i,r}u_{i,r}.
\]
The pairing is absolutely convergent and satisfies
\( |\langle\lambda,u\rangle|\leq\|\lambda\|_Y\|u\|\).
It separates points and is norming for \(E_{\R}\): one may test a
single block by the signs of its coordinates and then take the supremum
over blocks.  The argument uses the separating dual pair \((E_{\R},Y)\).  In particular, its inner factor is \(\ell^\infty\),
so it includes the total-mass functional on an input block.

Write \(\sigma(E_{\R},Y)\) for the weakest topology making every
functional \(u\mapsto\langle\lambda,u\rangle\), \(\lambda\in Y\),
continuous. Weak density and weak continuity in this section refer
to this topology. The \emph{annihilator} of a linear subspace is
the set of these functionals that vanish on it.

For a partition \(\pi\), let
\[
 S_\pi=\{u\in E_{\R}:u_i=u_{i'}\text{ whenever }i\sim_\pi i'\}.
\]
This is a norm-closed linear subspace and is closed for
\(\sigma(E_{\R},Y)\), since each coordinate equality is tested by
an element of \(Y\).  Its positive closed unit ball is
\(D_\pi(\PurePCFX)\).

\begin{lemma}\label[lemma]{pure-pcf:lem:refl-analytic-normal}
The coefficient series of a normalized positive-series map \(P\)
defines an analytic map \(B_E\to\ell^1(\N;\PurePCFComplex)\) with
norm at most one, agreeing with \(P\) on \(X^I\cap B_E\).
For a countable family the same assertion holds with the
\(\ell^\infty\)-product of the output spaces as target.

At every \(u\in E_{\R}\) with \(u\geq0\) and \(\|u\|<1\),
each scalar output coordinate has higher derivatives separately
continuous for \(\sigma(E_{\R},Y)\).
\end{lemma}

\begin{proof}
Write \(J=I\times\N\), and let \(p_{s,\alpha}\ge0\) be the
coefficient of the monomial \(z^\alpha\) in output \(s\).
For a family of maps take the following estimates in each output
block and use the supremum norm over the blocks. For \(m\ge0\), put
\[
 P_m(z)_s=\sum_{|\alpha|=m}p_{s,\alpha}z^\alpha.
\]
If \(\|z\|\le1\), then \(|z|\in X^I\) and
\(\sum_s|P_m(z)_s|\le\sum_s P(|z|)_s\le1\) in each block.

For \(|\alpha|=m\ge1\), list its occurrences as \(a_1,\ldots,a_m\in J\)
and set
\[
 L_\alpha(v_1,\ldots,v_m)=\frac1{m!}
    \sum_{\sigma\in\operatorname{Sym}(m)}\prod_{j=1}^m(v_{\sigma(j)})_{a_j}.
\]
For \(\|v_j\|\le1\) set \(w=m^{-1}\sum_j|v_j|\in X^I\).
The expansion of \(m^m w^\alpha\) includes all summands of
\(m!L_\alpha(|v_1|,\ldots,|v_m|)\), whence
\[
 \sum_s\sum_{|\alpha|=m}p_{s,\alpha}|L_\alpha(v_1,\ldots,v_m)|
 \le \frac{m^m}{m!}\sum_s P_m(w)_s \le \frac{m^m}{m!}.
\]
Thus \(B_m=(\sum_{|\alpha|=m}p_{s,\alpha}L_\alpha)_s\) is a
bounded symmetric \(m\)-linear form in each target, with the same
bound for the product target. Absolute convergence in each block
justifies multilinearity. Since \(P_m(z)=B_m(z,\ldots,z)\),
\(\sup_{\|z\|\le r}\|P_m(z)\|\le r^m\) for \(r<1\).
The series \(\sum_{m\ge0}P_m\) converges uniformly there and defines
an analytic extension on \(B_E\). The estimate
\(\sum_s\sum_\alpha p_{s,\alpha}|z|^\alpha\le1\) bounds its norm
by one throughout \(B_E\). On \(X^I\cap B_E\) the coefficient formula
is the given formula for \(P\). At a positive boundary point \(u\),
nonnegative summation gives \(P_s(u)=\sup_{0<t<1}P_s(tu)\) in
each output coordinate.

Fix \(u\ge0\) in \(B_E\), \(s\in\N\), \(k\ge1\), and real directions
\(v_1,\ldots,v_k\in E_{\R}\). Choose \(\delta>0\) satisfying
\(\|u\|+\delta\sum_j\|v_j\|<1\). Expand
\(P_s(u+\sum_jt_jv_j)\) for \(|t_j|\le\delta\). The series of
absolute monomial contributions is bounded by
\(P_s(u+\delta\sum_j|v_j|)\le1\).
Taking the coefficient of \(t_1\cdots t_k\) therefore gives
\begin{equation}\label{ppcf:reflection:scalar-derivative}
 D^kP_s(u)[v_1,\ldots,v_k]=
 \sum_{\alpha}p_{s,\alpha}
 \sum_{\substack{a_1,\ldots,a_k\in J\\ \beta\le\alpha}}
 \frac{\alpha!}{(\alpha-\beta)!}\,u^{\alpha-\beta}
 \prod_{j=1}^k(v_j)_{a_j},
\end{equation}
where \(\beta=[a_1]+\cdots+[a_k]\) and
\(\alpha!=\prod_{a\in\operatorname{supp}\alpha}\alpha_a!\).
Absolute convergence permits regrouping at the first direction as
\(\sum_{i,r} b_{i,r}(v_1)_{i,r}\). Let \(b^+_{i,r}\) be the
coefficients obtained with \(|v_2|,\ldots,|v_k|\); then
\(|b_{i,r}|\le b^+_{i,r}\). For finite \(F\subseteq I\) and
\((r_i)_{i\in F}\in\N^F\), choose \(v\) with
\(v_i=\delta_{r_i}\) on \(F\) and \(v_i=0\) elsewhere. Then
\[
 \sum_{i\in F}b^+_{i,r_i}
 =D^kP_s(u)[v,|v_2|,\ldots,|v_k|]
 \le\|D^kP_s(u)\|\prod_{j=2}^k\|v_j\|.
\]
Taking the supremum over the indices and then over \(F\) gives
\(\sum_i\sup_r|b_{i,r}|<\infty\). Hence \(b\in Y\) and the first
slot is weakly continuous. Symmetry gives the assertion in every slot.
\end{proof}

A countable matrix representation of an operator
\(K:E_{\R}\to E_{\R}\) means a family of coefficients such that
\[
 (Kv)_{i,r}=\sum_{b\in I}\sum_{s\in\N}k_{i,r;b,s}v_{b,s}
 \qquad(v\in E_{\R}),
\]
where the displayed scalar series is absolutely convergent for every
\(v\in E_{\R}\). For the positive operators used below, the entries
\(k_{i,r;b,s}\) are nonnegative. The matrix formula is required for every element of the space.

\begin{lemma}\label[lemma]{pure-pcf:lem:refl-matrix-transpose}
Let \(K:E_{\R}\to E_{\R}\) be a bounded positive operator with an
actual countable matrix representation.  There is a bounded operator
\(K_*:Y\to Y\) satisfying
\[
 \langle\lambda,Kv\rangle=\langle K_*\lambda,v\rangle,
 \qquad \|K_*\|\leq\|K\|.
\]
In particular, \(K\) is \(\sigma(E_{\R},Y)\)-continuous.  If
\(\|K\|=\kappa<1\), then \(J=\PurePCFId-K\) and \(J^{-1}\) are
homeomorphisms for this weak topology, and
\begin{equation}\label{pure-pcf:eq:refl-near-identity}
 \|J^{-1}-\PurePCFId\|\leq\frac{\kappa}{1-\kappa}.
\end{equation}
\end{lemma}

\begin{proof}
Write \(K_{i,b}:\ell^1\to\ell^1\) for the block with entries
\(k_{i,r;b,s}\ge0\). Testing on \(\delta_s\) and using the triangle
inequality for general inputs yields
\(\|K_{i,b}\|=\sup_s\sum_r k_{i,r;b,s}\).
For finite \(B\subset I\) and \((s_b)_{b\in B}\), set
\(v_b=\delta_{s_b}\) on \(B\) and zero elsewhere. Positivity gives
\[
 \sum_{b\in B}\sum_r k_{i,r;b,s_b}
 =\|(Kv)_i\|_1\le\|K\|.
\]
Taking the two suprema gives \(\sup_i\sum_b\|K_{i,b}\|\le\|K\|\).
Consequently \( (K_*\lambda)_b:=\sum_i K_{i,b}^{*}\lambda_i\)
converges in \(\ell^\infty\), and
\[
 \|K_*\lambda\|_Y
 \le\sum_{i,b}\|\lambda_i\|_\infty\|K_{i,b}\|
 \le\|K\|\,\|\lambda\|_Y .
\]
For \(v\in E_{\R}\), the sum of
\(|\lambda_{i,r}|k_{i,r;b,s}|v_{b,s}|\) over \(i,r,b,s\)
is bounded by \(\|K\|\|\lambda\|_Y\|v\|\). Reordering proves
\(\langle\lambda,Kv\rangle=\langle K_*\lambda,v\rangle\), hence weak
continuity. For \(\|K\|=\kappa<1\), the norm-convergent Neumann
series give
\[
 \langle\lambda,J^{-1}v\rangle
 =\sum_{n\ge0}\langle K_*^n\lambda,v\rangle
 =\langle(\id-K_*)^{-1}\lambda,v\rangle,\qquad
 \|J^{-1}-\id\|\le\sum_{n\ge1}\kappa^n .
\]
Thus \(J\) and \(J^{-1}\) are weakly continuous and
\eqref{pure-pcf:eq:refl-near-identity} follows.
\end{proof}

The matrix hypothesis in Lemma~\ref{pure-pcf:lem:refl-matrix-transpose} is
available for derivatives of the positive series above.  Positivity of
an abstract bounded operator on an outer \(\ell^\infty\)-space
would not by itself exclude singular linear functionals.

\subsection{A contractive analytic family of least fixed points}

For each label \(\ell\), enumerate all pairs of an output coordinate
and an input monomial as
\[
 (r_{\ell,k},\alpha_{\ell,k}),\qquad k\in\N,
 \qquad
 \alpha_{\ell,k}\in
 \mathcal M(\{1,\ldots,d_\ell\}\times\N).
\]
Take \(b_k=2^{-k-1}\), \(c=1/4\), and \(\varepsilon=1/128\).
For
\(\theta\in\Theta=\ell^\infty(\mathcal L\times\N;\PurePCFComplex)\),
define
\begin{equation}\label{pure-pcf:eq:refl-family}
 f_{\ell,\theta}(x)
 =c\delta_0+\varepsilon
 \sum_{k\geq0}b_k\theta_{\ell,k}x^{\alpha_{\ell,k}}
 \delta_{r_{\ell,k}}.
\end{equation}
Let \(\Theta_{\R}\) be the real parameter space and put
\[
 U=\{\theta\in\Theta_{\R}:\|\theta-\mathbf1\|_\infty<1/2\}.
\]
For \(\theta\in U\), all coefficients are positive and their total
mass is at most \(c+3\varepsilon/2<1\).  Hence these are Scott maps
\(\PurePCFX^{d_\ell}\to\PurePCFX\).  For its \(k\)-th summand, write \(a_k=\varepsilon b_k\theta_{\ell,k}\).
At stage \(m\), keep \(c\delta_0\) and replace \(a_k\) by
\(2^{-m}\lfloor2^m a_k\rfloor\) for \(k\leq m\), and by zero
otherwise. The resulting finite dyadic probes increase pointwise to
\(f_{\ell,\theta}\), since all coefficients increase to their targets
and have total sum at most one.

For \(\|\theta\|_\infty<2\) and \(z\in B_E\), set
\[
 \Phi(\theta,z)_i
 =f_{\ell(i),\theta}
   \bigl(A_{i,1}(z),\ldots,A_{i,d_{\ell(i)}}(z)\bigr),
\]
using the analytic extensions of the query maps.

\begin{lemma}\label[lemma]{pure-pcf:lem:refl-analytic-lfp}
The map \(\Phi\) is jointly analytic and has an analytic fixed-point
map \(\Psi\) on \(\{\theta:\|\theta\|_\infty<2\}\), with
\(\|\Psi(\theta)\|<1/2\).  For \(\theta\in U\),
\[
 \Psi(\theta)=u^{f_\theta}.
\]
Under the hypothesis of Theorem~\ref{pure-pcf:thm:countable-reflection},
\begin{equation}\label{pure-pcf:eq:refl-family-output-identity}
 R_1(\Psi(\theta))=R_2(\Psi(\theta))
 \qquad(\theta\in U).
\end{equation}
\end{lemma}

\begin{proof}
Put \(I_\ell=\{i:\ell(i)=\ell\}\) and \(B=\{\|\theta\|_\infty<2\}\).
By Lemma~\ref{pure-pcf:lem:refl-analytic-normal}, for each \(\ell,j,r\)
the array \(((A_{i,j}(z))_r)_{i\in I_\ell}\) is analytic in
\(\ell^\infty(I_\ell)\), with norm at most one.
Coordinatewise multiplication is bounded multilinear in that space.
Hence the monomial array of degree \(|\alpha_{\ell,k}|\) is analytic
and has norm at most one, including the constant array for degree zero.
Multiplying by \(\varepsilon b_k\theta_{\ell,k}\), inserting
\(\delta_{r_{\ell,k}}\), and joining the finitely many label blocks
gives a jointly analytic term of norm at most \(2\varepsilon b_k\).
Since \(\sum_k b_k=1\), uniform summation on \(B\times B_E\) yields
joint analyticity and
\begin{equation}\label{pure-pcf:eq:refl-phi-bounds}
 \|\Phi(\theta,z)-c\mathbf1_I\delta_0\|\le2\varepsilon,\qquad
 \|\Phi(\theta,z)\|\le c+2\varepsilon<\tfrac12.
\end{equation}
For \(\|z\|\le1/2,\ \|v\|=1,\ 0<a<1-\|z\|\), Cauchy's
estimate on \(|t|=a\) applied to
\(t\mapsto\Phi(\theta,z+tv)-c\mathbf1_I\delta_0\) gives
\[
 \|D_z\Phi(\theta,z)v\|\le2\varepsilon/a,\qquad
 \|D_z\Phi(\theta,z)\|\le 2\varepsilon/(1-\|z\|)
                       \le4\varepsilon=:\kappa<1/3 .
\]
Integration along line segments bounds the Lipschitz constant on
the closed half-unit ball by \(\kappa\). Set \(z_0=0\) and
\(z_{m+1}(\theta)=\Phi(\theta,z_m(\theta))\). Each \(z_m\) is analytic,
and for \(m\ge0,\ n\ge1\),
\[
 \sup_{\theta\in B}\|z_{m+n}(\theta)-z_m(\theta)\|
 \le (c+2\varepsilon)\sum_{j=m}^{m+n-1}\kappa^j
 \le (c+2\varepsilon)\kappa^m/(1-\kappa).
\]
Thus \(\Psi=\lim_m z_m\) is analytic on \(B\),
\(\Phi(\theta,\Psi(\theta))=\Psi(\theta)\), and
\(\|\Psi(\theta)\|\le c+2\varepsilon\). For \(\theta\in U\),
\(z_m(\theta)=F_{f_\theta}^{m}(0)\uparrow u^{f_\theta}\)
coordinatewise. Since norm convergence implies coordinate convergence,
\(\Psi(\theta)=u^{f_\theta}\).

Fix \(\theta\in U\), and write \(p_m\uparrow f_\theta\) for the
finite dyadic approximants defined above. For each \(j\),
\[
 F_{f_\theta}^j(0)=\sup_m F_{p_m}^j(0).
\]
The case \(j=0\) is equality at zero. Set \(x_m=F_{p_m}^{j}(0)\).
Using the induction hypothesis and Scott continuity of each query and
each \(p_m\), one obtains
\[
 F_{f_\theta}^{j+1}(0)
 =\sup_{a,b} F_{p_a}(x_b)
 =\sup_m F_{p_m}(x_m)=\sup_m F_{p_m}^{j+1}(0).
\]
Both indices are increasing, so \((m,m)\) is cofinal in the double
supremum.
Taking \(\sup_j\) and interchanging suprema yields
\(u^{f_\theta}=\sup_m u^{p_m}\). Scott continuity and the probe
hypothesis give
\(R_1(\Psi(\theta))=\sup_m R_1(u^{p_m})
=\sup_m R_2(u^{p_m})=R_2(\Psi(\theta))\).
\end{proof}

\subsection{The partition determined by queries}

A generic parameter below means a parameter avoiding the specified
countable family of nontrivial analytic zero sets. Its existence
will follow from the Baire category theorem.

Define the analytic query tuple
\[
 q_i(\theta)
 =\bigl(A_{i,1}(\Psi(\theta)),\ldots,
        A_{i,d_{\ell(i)}}(\Psi(\theta))\bigr).
\]
Declare \(i\sim_\pi i'\) when \(\ell(i)=\ell(i')\) and
\(q_i=q_{i'}\) on \(U\).  If \(i\sim_\pi i'\), the fixed-point equations at \(i,i'\)
apply the same \(f_{\ell,\theta}\) to the same query tuple.
Hence
\begin{equation}\label{pure-pcf:eq:refl-psi-diagonal}
 \Psi(U)\subseteq S_\pi.
\end{equation}
Restrict \(\Psi\) to the real open set \(U\).
With \(q:E_{\R}\to E_{\R}/S_\pi\) the real quotient, the inclusion
gives \(q\circ(\Psi|_U)=0\). Hence for \(k\ge1\), \(\theta\in U\)
and \(h_1,\ldots,h_k\in\Theta_{\R}\),
\[
 q\bigl(D^k(\Psi|_U)(\theta)[h_1,\ldots,h_k]\bigr)=0.
\]
All subsequent derivative and annihilator arguments are in the real
spaces unless a complex argument is specified.

\begin{lemma}\label[lemma]{pure-pcf:lem:refl-generic-density}
There exists \(\theta^0\in U\) such that, among rows with the same
label,
\[
 q_i(\theta^0)=q_{i'}(\theta^0)
 \quad\Longleftrightarrow\quad i\sim_\pi i'.
\]
Put \(z^0=\Psi(\theta^0)\) and
\(V=D_\theta\Phi(\theta^0,z^0):\Theta_{\R}\to E_{\R}\).
The range of \(V\) is dense in \(S_\pi\) for
\(\sigma(E_{\R},Y)\).
\end{lemma}

\begin{proof}
For each pair \(i,i'\) with \(\ell(i)=\ell(i')\) and
\(i\not\sim_\pi i'\), choose a scalar coordinate \(g_{ii'}\) of
\(q_i-q_{i'}\) nonzero somewhere on \(U\). The zero set
\(Z_{ii'}=g_{ii'}^{-1}(0)\) is relatively closed. If \(Z_{ii'}\)
contained an open ball about \(\theta'\), then for every \(\theta\in U\)
the real analytic function \(t\mapsto g_{ii'}(\theta'+t(\theta-\theta'))\)
would vanish near \(0\). Its parameter domain
\(\{t\in\R:\theta'+t(\theta-\theta')\in U\}\) is an open interval
containing \([0,1]\), so the one-variable identity theorem would give
\(g_{ii'}(\theta)=0\). This contradicts the
choice of \(g_{ii'}\). Since \(I^2\) is countable and \(U\) is an open
subset of a real Banach space, Baire's theorem gives
\(\theta^0\in U\setminus\bigcup_{i,i'}Z_{ii'}\).
For the resulting \(\xi_i=q_i(\theta^0)\), equality
\((\ell(i),\xi_i)=(\ell(i'),\xi_{i'})\) is equivalent to
\(i\sim_\pi i'\).

Differentiation with \(z=z^0\) fixed gives, for \(h\in\Theta_{\R}\),
\begin{equation}\label{pure-pcf:eq:refl-direct-directions}
 (Vh)_i=\varepsilon\sum_{k\ge0} b_k h_{\ell(i),k}
                \xi_i^{\alpha_{\ell(i),k}}\delta_{r_{\ell(i),k}}.
\end{equation}
In particular \(\operatorname{ran}V\subseteq S_\pi\).
Let \(\lambda\in Y\) annihilate \(\operatorname{ran}V\). For
\(\ell,r,\alpha\), choose \(k\) indexing \((r,\alpha)\) for label
\(\ell\). Setting \(h\) equal to the coordinate vector at \((\ell,k)\)
in \eqref{pure-pcf:eq:refl-direct-directions} gives
\begin{equation}\label{pure-pcf:eq:refl-moments}
 0=(\varepsilon b_k)^{-1}\langle\lambda,Vh\rangle
   =\sum_{i:\ell(i)=\ell}\lambda_{i,r}\xi_i^\alpha .
\end{equation}
By linearity the last sum vanishes with any finite-coordinate
polynomial in place of the monomial.

Fix \(\zeta\in X^{d_\ell}\). When \(d_\ell>0\), enumerate its coordinate
positions by \(a\in\N\). For \(m\ge1\) put
\[
 p_m(x)=\left(1-\sum_{a=0}^{m}2^{-a-1}(x_a-\zeta_a)^2\right)^m.
\]
Then \(0\le p_m\le1\) and \(p_m(\zeta)=1\). If \(x_{a_0}\ne\zeta_{a_0}\),
then \(p_m(x)\le(1-2^{-a_0-1}(x_{a_0}-\zeta_{a_0})^2)^m\to0\)
for \(m\ge a_0\). Since \(\sum_i|\lambda_{i,r}|\le\|\lambda\|_Y\),
dominated convergence in \eqref{pure-pcf:eq:refl-moments} gives
\[
 \sum_{\substack{i:\ell(i)=\ell\\ \xi_i=\zeta}}\lambda_{i,r}
 =\lim_{m\to\infty}\sum_{i:\ell(i)=\ell}\lambda_{i,r}p_m(\xi_i)=0.
\]
For \(d_\ell=0\) the same identity follows from the constant monomial.
The fibers of \(i\mapsto(\ell(i),\xi_i)\) are the blocks of \(\pi\), so
\begin{equation}\label{pure-pcf:eq:refl-block-annihilator}
 \sum_{i\in B}\lambda_{i,r}=0\qquad(B\in I/\pi,\ r\in\N).
\end{equation}
Write \(u_i=w_B\) on each block of \(u\in S_\pi\). Absolute
summability in the dual pairing gives
\(\langle\lambda,u\rangle=\sum_{B,r}(w_B)_r\sum_{i\in B}\lambda_{i,r}=0\).
Thus \((\operatorname{ran}V)^\perp\subseteq S_\pi^\perp\); the reverse
inclusion follows from \(\operatorname{ran}V\subseteq S_\pi\).
Writing \(\overline{(\cdot)}^{\,w}\) for closure in \(\sigma(E_{\R},Y)\),
separation for the dual pair gives
\(\overline{\operatorname{ran}V}^{\,w}
=((\operatorname{ran}V)^\perp)^\perp
=(S_\pi^\perp)^\perp=S_\pi\).
\end{proof}

\begin{lemma}\label[lemma]{pure-pcf:lem:refl-resolvent-density}
The range of \(T=D\Psi(\theta^0):\Theta_{\R}\to E_{\R}\)
is dense in \(S_\pi\) for \(\sigma(E_{\R},Y)\).
\end{lemma}

\begin{proof}
Set \(K=D_z\Phi(\theta^0,z^0)\) and \(J=\id-K\).
Fix a row \(i\) and an output \(r\). Write \(\ell=\ell(i)\),
\(\alpha_k=\alpha_{\ell,k}\), and \(A_{i,a}(z)=(A_{i,j}(z))_s\)
for \(a=(j,s)\). The scalar monomial
\(H_{i,k}(z)=\prod_a A_{i,a}(z)^{(\alpha_k)_a}\) has modulus at most
one on \(B_E\). For \(0<t<1-\|z^0\|\), Cauchy's estimate gives
\(\|D H_{i,k}(z^0)\|\le t^{-1}\), uniformly in \(i,k\).
Thus \(\sum_k b_k|\theta^0_{\ell,k}|\|D H_{i,k}(z^0)\|<\infty\);
the derivative series converges absolutely on every direction.
The product rule at \(z^0\), with \(\xi_i=q_i(\theta^0)\), yields
\[
 (Kv)_{i,r}=\varepsilon
  \sum_{k:r_{\ell,k}=r} b_k\theta^0_{\ell,k}
     \sum_{a\in\operatorname{supp}\alpha_k}
       (\alpha_k)_a\,\xi_i^{\alpha_k-[a]}\,D A_{i,a}(z^0)[v].
\]
By \eqref{ppcf:reflection:scalar-derivative} at derivative order one, each
\(D A_{i,a}(z^0)[v]\) is a coordinate series with nonnegative
coefficients, since \(z^0=u^{f_{\theta^0}}\ge0\).
For \(v\ge0\), Tonelli's theorem regroups the displayed formula as \((Kv)_{i,r}=\sum_{b,s}k_{i,r;b,s}v_{b,s}\) with
\(k_{i,r;b,s}\ge0\). For real \(v\) the sum converges absolutely
because its absolute sum is bounded by \((K|v|)_{i,r}<\infty\).
Thus \(K\) satisfies the matrix hypothesis of
Lemma~\ref{pure-pcf:lem:refl-matrix-transpose} on all of \(E_\R\).

The chain rule in \(\Psi(\theta)=\Phi(\theta,\Psi(\theta))\) gives
\(T=V+KT\). Lemma~\ref{pure-pcf:lem:refl-analytic-lfp} gives
\(\|K\|\le\kappa<1/3\), so \(T=J^{-1}V\). Equation
\eqref{pure-pcf:eq:refl-psi-diagonal} gives
\(\operatorname{ran}T\subset S_\pi\). By the weak homeomorphism
in Lemma~\ref{pure-pcf:lem:refl-matrix-transpose} and the preceding
density lemma,
\[
 J^{-1}(S_\pi)=J^{-1}(\overline{\operatorname{ran}V}^{\,w})
    =\overline{\operatorname{ran}T}^{\,w}\subseteq S_\pi .
\]
The restriction \(H=J^{-1}|_{S_\pi}\) is therefore an endomorphism
of the norm-closed Banach subspace \(S_\pi\), and
\(\|\id_{S_\pi}-H\|\le\kappa/(1-\kappa)<1\).
The Neumann series \(\sum_{n\ge0}(\id_{S_\pi}-H)^n\) gives its
two-sided inverse on \(S_\pi\). Hence
\(\overline{\operatorname{ran}T}^{\,w}=H(S_\pi)=S_\pi\).
\end{proof}

\subsection{Equality on the invariant diagonal}

\begin{lemma}\label[lemma]{pure-pcf:lem:refl-all-jets}
Let \(Q\) be the difference of scalar coordinates of two normalized
positive-series maps on \(\PurePCFX^I\).  If
\(Q(\Psi(\theta))=0\) for all \(\theta\in U\), then \(Q\)
vanishes on \(S_\pi\cap B_E\), with real inputs.  Its two
positive-series constituents agree on \(D_\pi(\PurePCFX)\).
\end{lemma}

\begin{proof}
Write \(M=\operatorname{ran}T\) and \(Q=Q_1-Q_2\) for the two
scalar positive-series constituents. By hypothesis \(Q(z^0)=0\).
We prove \(D^rQ(z^0)|_{S_\pi^r}=0\) by induction on \(r\ge1\).
Fix \(h_1,\ldots,h_r\in\Theta_\R\); for nonempty
\(B\subseteq\{1,\ldots,r\}\) put
\(v_B=D^{|B|}\Psi(\theta^0)[h_j:j\in B]\in S_\pi\), by
\eqref{pure-pcf:eq:refl-psi-diagonal} and differentiation of the
quotient map. The chain rule indexed by set partitions gives
\[
 0=D^r(Q\circ\Psi)(\theta^0)[h_1,\ldots,h_r]
   =\sum_{\mathcal P}D^{|\mathcal P|}Q(z^0)[v_B:B\in\mathcal P].
\]
When \(1\le|\mathcal P|<r\), the induction hypothesis annihilates
the summand. The singleton partition has \(v_{\{j\}}=Th_j\).
Consequently \(D^rQ(z^0)|_{M^r}=0\), also for \(r=1\).

For \(0\le j\le r\), let \(H_j\) assert vanishing on
\(S_\pi^j\times M^{r-j}\). The preceding identity proves \(H_0\).
Given \(H_j\) with \(j<r\), fix the \(j\) initial and \(r-j-1\)
final arguments. The functional in slot \(j+1\) vanishes on \(M\)
by \(H_j\) and is weakly continuous by
Lemma~\ref{pure-pcf:lem:refl-analytic-normal}. Since
\(\overline M^{\,w}=S_\pi\) by Lemma~\ref{pure-pcf:lem:refl-resolvent-density},
the functional vanishes on \(S_\pi\), proving \(H_{j+1}\).
Thus \(H_r\) completes the order induction.

For \(z\in S_\pi\cap B_E\), let
\(g(t)=Q(z^0+t(z-z^0))\). The set
\(\{t\in\R:\|z^0+t(z-z^0)\|<1\}\) is an open interval containing
\([0,1]\), and \(g\) is real analytic there. For every \(r\ge1\),
\(g^{(r)}(0)=D^rQ(z^0)[z-z^0,\ldots,z-z^0]=0\); also \(g(0)=0\).
The analytic identity theorem gives \(Q(z)=g(1)=0\).
For \(u\in D_\pi(X)\) let \(t_n=1-2^{-n}\). Then \(t_nu\uparrow u\)
and \(t_nu\in S_\pi\cap B_E\) for all \(n\). Scott continuity gives
\(Q_1(u)=\sup_n Q_1(t_nu)=\sup_n Q_2(t_nu)=Q_2(u)\).
\end{proof}

\begin{proof}[Proof of Theorem~\ref{pure-pcf:thm:countable-reflection}]
If \(I=\varnothing\), then \(X^I\) is a singleton, the zero-probe
tuple tests the sole output pair and the empty partition suffices.
Suppose \(I\ne\varnothing\). Use the partition defined by equality
of labels and of the analytic query functions on \(U\).
For every \(s\in\N\),
\[
 \begin{aligned}
 (R_{1,s}-R_{2,s})\circ\Psi|_U&=0,
       &&\text{by \eqref{pure-pcf:eq:refl-family-output-identity}},\\
 (A_{i,j,s}-A_{i',j,s})\circ\Psi|_U&=0,
       &&i\sim_\pi i',\quad 1\le j\le d_{\ell(i)} .
 \end{aligned}
\]
Here \(R_{a,s}=(R_a)_s\), \(A_{i,j,s}=(A_{i,j})_s\);
the second equality is the defining property of \(\pi\).
Lemma~\ref{pure-pcf:lem:refl-all-jets} applied to each difference
gives \eqref{pure-pcf:eq:refl-output-diagonal}
and~\eqref{pure-pcf:eq:refl-query-diagonal}.

Let \(f=(f_\ell)_\ell\) be any Scott helper tuple and write
\(A_i(u)=(A_{i,j}(u))_j\). For \(u\in D_\pi(X)\) and
\(i\sim_\pi i'\),
\[
 (F_f(u))_i=f_{\ell(i)}(A_i(u))
 = f_{\ell(i')}(A_{i'}(u))=(F_f(u))_{i'} .
\]
Thus \(0\in D_\pi(X)\) and \(F_f(D_\pi(X))\subseteq D_\pi(X)\).
Induction yields \(F_f^n(0)\in D_\pi(X)\) for every \(n\).
The coordinate equalities defining \(D_\pi(X)\) persist under directed
suprema; hence \(u^f=\sup_n F_f^n(0)\in D_\pi(X)\) and
\(R_1(u^f)=R_2(u^f)\).
\end{proof}

\begin{remark}
Weak density in Lemma~\ref{pure-pcf:lem:refl-resolvent-density}
concerns a linear space of derivatives. One can see the distinction
from pointwise approximation on the threshold map
\(H(x)=\delta_0\) for \(x_0>0\) and \(H(x)=0\) otherwise. A unary
probe \(p\leq H\) has zero constant coefficient. On input
\(t\delta_0\), \(0<t<1\), every surviving monomial has positive degree,
so \(p(t\delta_0)_0\leq t\sum_{r,\alpha}c_{r,\alpha}\leq t\).
The probe \(q(x)=x_0\delta_0\) lies below \(H\) and attains this
bound. Thus \(\sup_{p\le H}p(t\delta_0)_0=t<1=H(t\delta_0)_0\),
where the supremum ranges over unary probes.
\end{remark}

\subsection{Extension to nonnegative vectors of arbitrary mass}

For a partition \(\pi\) of \(I\), write \(J=I/\pi\), and let
\[
 d_\pi:\PurePCFCone^J\to\PurePCFCone^I,
 \qquad d_\pi(w)_i=w_{[i]}.
\]
Its image is \(D_\pi(\PurePCFCone)\). We use the same notation for
its restriction to \(\PurePCFX^J\). Uniqueness of coefficients can
be tested on finite sets of coordinates, as in~\cite[Theorem~11]{ept18}.
Here we first collect coefficients that coincide on the diagonal.

\begin{lemma}\label[lemma]{pure-pcf:lemma:diagonal-extension}
Let \(P,Q:\PurePCFX^I\to\PurePCFX\) be normalized positive-series maps.  If
\[
 P(d_\pi(w))=Q(d_\pi(w))\qquad(w\in\PurePCFX^J),
\]
then
\[
 P^+(d_\pi(w))=Q^+(d_\pi(w))\qquad(w\in\PurePCFCone^J).
\]
\end{lemma}

\begin{proof}
For \(\alpha\in\mathcal M(I\times\N)\) define
\((\pi_*\alpha)_{B,r}=\sum_{i\in B}\alpha_{i,r}\), and put
\[
 \bar p_{s,\beta}=\sum_{\pi_*\alpha=\beta}p_{s,\alpha},\qquad
 \bar q_{s,\beta}=\sum_{\pi_*\alpha=\beta}q_{s,\alpha}
 \quad(\beta\in\mathcal M(J\times\N)).
\]
First suppose every coordinate of \(w\in C^J\) is finite. Then
\(d_\pi(w)^\alpha=w^{\pi_*\alpha}\). Grouping nonnegative terms
yields the extended-valued equalities
\begin{equation}\label{pure-pcf:eq:refl-grouped-series}
 P_s^+(d_\pi(w))=\sum_\beta\bar p_{s,\beta}w^\beta,\qquad
 Q_s^+(d_\pi(w))=\sum_\beta\bar q_{s,\beta}w^\beta .
\end{equation}
For \(\rho_{B,r}=2^{-r-1}\), one has \(\rho\in X^J\) and
\(\rho^\beta>0\) for every finite \(\beta\). Thus
\(\rho^\beta\bar p_{s,\beta}\le P_s(d_\pi(\rho))\le1\) and
\(\rho^\beta\bar q_{s,\beta}\le1\); all grouped coefficients are finite.

Fix \(\beta\), and let \(F=\operatorname{supp}\beta\). If
\(F=\varnothing\), evaluation at zero identifies the two constant
coefficients. Otherwise set \(\delta=1/(|F|+1)\) and embed
\([0,\delta]^F\) into \(X^J\) by zero extension. For
\(|z_a|\le\delta\) on \(F\),
\[
 \sum_{\operatorname{supp}\gamma\subseteq F}
       \bar p_{s,\gamma}|z|^\gamma
 \le P_s(d_\pi(\delta\mathbf1_F))\le1,
\]
and the same estimate holds for \(Q_s\). Hence both restricted series
are analytic in the open complex polydisc with radii \(\delta\).
By hypothesis they agree on \((0,\delta)^F\). Applying the
one-variable identity theorem successively in the coordinates of \(F\)
gives equality throughout the polydisc. Taking the Taylor coefficient
at \(\beta\) gives \(\bar p_{s,\beta}=\bar q_{s,\beta}\).
Substitution in \eqref{pure-pcf:eq:refl-grouped-series} proves
the equality whenever all input coordinates are finite, including
the case of an infinite output sum. Now take arbitrary \(w\in C^J\), and set
\(w^{(n)}_{B,r}=\min\{w_{B,r},n\}\). Since
\(d_\pi(w^{(n)})\uparrow d_\pi(w)\), Scott continuity of the
coefficient extensions (Lemma~\ref{pure-pcf:lem:extended-arithmetic})
gives, for every \(s\),
\[
 P^+_s(d_\pi(w))=\sup_n P^+_s(d_\pi(w^{(n)}))
 =\sup_n Q^+_s(d_\pi(w^{(n)}))=Q^+_s(d_\pi(w)).\qedhere
\]
\end{proof}

\begin{theorem}\label{pure-pcf:thm:cone-reflection}
Retain the normalized query and output maps of
Theorem~\ref{pure-pcf:thm:countable-reflection}, and extend each by its same
nonnegative coefficients to \(\PurePCFCone\).  For Scott maps
\(k_\ell:\PurePCFCone^{d_\ell}\to\PurePCFCone\), let
\[
 G_k(u)_i
 =k_{\ell(i)}
   \bigl(A_{i,1}^+(u),\ldots,A_{i,d_{\ell(i)}}^+(u)\bigr),
 \qquad
 v^k=\PurePCFLfp(G_k)\in\PurePCFCone^I.
\]
Interpret each finite polynomial probe on \(\PurePCFCone\) by its same
polynomial formula.  If
\[
 R_1^+(v^p)=R_2^+(v^p)
\]
for every tuple of such probes, then
\[
 R_1^+(v^k)=R_2^+(v^k)
\]
for every tuple of Scott maps \(k_\ell:\PurePCFCone^{d_\ell}\to\PurePCFCone\).
\end{theorem}

\begin{proof}
By Lemma~\ref{pure-pcf:lem:extended-arithmetic}, each monomial and
each nonnegative sum defining \(A_{i,j}^+\) preserves directed suprema.
Hence each \(G_k\) is Scott-continuous and its least fixed point is
\(\sup_n G_k^n(0)\).
Let \(e:X^I\hookrightarrow C^I\) be the coordinate inclusion and
let \(p\) be a finite polynomial tuple. Since
\(A_{i,j}^+(e u)=A_{i,j}(u)\in X\) and \(p_\ell(X^{d_\ell})\subseteq X\),
one has \(G_p e=eF_p\). As \(e(0)=0\), induction gives
\(G_p^n(0)=eF_p^n(0)\). Taking coordinatewise suprema gives
\[
 v^p=\sup_n G_p^n(0)=e\!\left(\sup_n F_p^n(0)\right)=e(u^p).
\]
The probe hypothesis therefore gives \(R_1(u^p)=R_2(u^p)\) for all
\(p\). Choose \(\pi\) by Theorem~\ref{pure-pcf:thm:countable-reflection}.
Applying Lemma~\ref{pure-pcf:lemma:diagonal-extension} to the output
pair and each within-block pair of queries yields, for \(u\in D_\pi(C)\),
\[
 R_1^+(u)=R_2^+(u),\qquad
 (A^+_{i,j}(u))_j=(A^+_{i',j}(u))_j\quad(i\sim_\pi i').
\]
Inserting the last equality into the defining formula for \(G_k\)
gives \(G_k(u)_i=G_k(u)_{i'}\), since \(\ell(i)=\ell(i')\).
Thus \(G_k^n(0)\in D_\pi(C)\) by induction, and
\(v^k=\sup_n G_k^n(0)\in D_\pi(C)\) by coordinatewise suprema.
The first displayed output equality on the diagonal now gives
\(R_1^+(v^k)=R_2^+(v^k)\).
\end{proof}

\begin{remark}
The coefficient extension in Theorem~\ref{pure-pcf:thm:cone-reflection}
is fixed by the normalized series. Equality on finite coordinate cubes
identifies the grouped coefficients, and directed truncation evaluates
the resulting identity at inputs with infinite coordinates.
\end{remark}

\subsection{Proofs for the source-language application}
\label{app:source-equation-proofs}

Section~\ref{sec:source-equations} reduces evaluation of a ground term
with external calls to the countable systems studied above. The first
proof identifies the least solution of the head equations with the
Scott interpretation. The second eliminates the pure equations and
establishes normalization of the resulting coefficient series.

\begin{proof}[Proof of Lemma~\ref{pure-pcf:lem:head-exactness}]
For a type \(\tau\), let \(\mathcal T_\tau\) contain the terms of type
\(\tau\) closed except for the external symbols. For \(P,Q\in\mathcal T_\tau\)
put
\[
 P\equiv_S Q\quad\Longleftrightarrow\quad
 (\forall\text{ closing spines }\vec N)\ S(P\vec N)=S(Q\vec N).
\]
For \(\tau=\tau_1\to\cdots\to\tau_m\to\iota\), a closing spine
here means \(N_i\in\mathcal T_{\tau_i}\) for \(1\le i\le m\);
the ground spine is empty. Concatenation gives
\(P\equiv_S Q\Rightarrow PN\equiv_S QN\) for every well-typed
argument \(N\) closed except for the fixed external symbols.
Equations \eqref{pure-pcf:eq:head-beta}--\eqref{pure-pcf:eq:head-if},
applied with each admissible spine, give
\[
 (\lambda y.U)N\equiv_S U[N/y],\qquad
 \mathsf{fix}\,P\equiv_S P(\mathsf{fix}\,P),\qquad
 (\PurePCFIf{A}{B}{z.Q})N\equiv_S\PurePCFIf{A}{BN}{z.QN}
\]
for \(z\) fresh for \(N\) and the appended spine.

For \(P\in\mathcal T_\tau\) define subsets \(L_\tau(P)\subseteq C_\tau\) by
\[
 L_\iota(P)={\downarrow}S(P),\qquad
 L_{\sigma\to\tau}(P)=
 \bigcap_{\substack{N\in\mathcal T_\sigma\\v\in L_\sigma(N)}}
              \operatorname{ev}_{v}^{-1}\bigl(L_\tau(PN)\bigr).
\]
Each \(L_\tau(P)\) contains bottom and is closed under directed
suprema: at an arrow apply continuity and bottom preservation of
\(F\mapsto F(v)\) to the result-type property. Type induction also gives
\(P\equiv_S Q\Rightarrow L_\tau(P)=L_\tau(Q)\), using
\(PN\equiv_S QN\) at every arrow.

Three closure calculations suffice for the term induction.
First, write \(d=d_\ell\). For \(v_j\in L_\iota(N_j)\),
\[
 k_\ell(\vec v)\le k_\ell(S(N_1),\ldots,S(N_d))
                 =S(f_\ell N_1\cdots N_d).
\]
Thus the curried \(k_\ell\) belongs to \(L_{\iota^d\to\iota}(f_\ell)\),
also for \(d=0\).
Second, for \(a\le S(A),\ p\in L_\tau(B)\) and
\(q_n\in L_\tau(Q[\underline n/z])\), put
\(m_\tau=a_0p+\sum_n a_{n+1}q_n\).
We claim \(m_\tau\in L_\tau(\PurePCFIf{A}{B}{z.Q})\). For
\(\tau=\iota\), \eqref{pure-pcf:eq:head-if} gives
\[
 m_\iota\le S(A)_0S(B)+\sum_n S(A)_{n+1}S(Q[\underline n/z])
          =S(\PurePCFIf{A}{B}{z.Q}).
\]
For \(\tau=\sigma\to\nu\) and \(v\in L_\sigma(N)\), the result-type
claim and spine identity give
\[
\begin{aligned}
 m_\tau(v)&=a_0p(v)+\sum_n a_{n+1}q_n(v)\\
 &\in L_\nu(\PurePCFIf{A}{BN}{z.QN})
    =L_\nu((\PurePCFIf{A}{B}{z.Q})N).
\end{aligned}
\]
Third, if \(F\in L_{\sigma\to\sigma}(P)\) and \(Y=\mathsf{fix}\,P\), then
\[
 \bot\in L_\sigma(Y),\qquad
 v\in L_\sigma(Y)\Rightarrow F(v)\in L_\sigma(PY)=L_\sigma(Y).
\]
Induction and directed closure give \(\mu F=\sup_j F^j(\bot)\in L_\sigma(Y)\).

For a term \(\Gamma\vdash U:\tau\) in the language with externals
and simultaneous substitution \(\theta(x)\in\mathcal T_\sigma\)
for \(x:\sigma\in\Gamma\), prove by structural induction that
\[
 [\,\forall x:\sigma\in\Gamma,\ \eta(x)\in L_\sigma(\theta(x))\,]
 \quad\Longrightarrow\quad \den U_C[k,\eta]\in L_\tau(U[\theta]).
\]
Ordinary variables use the hypothesis, external symbols the first
calculation, and numerals and coins their constant rows.
For successor use monotonicity of shift and \eqref{pure-pcf:eq:head-beta}.
Application is the membership condition at an arrow. For \(\lambda y.B\),
extend \((\eta,\theta)\) by any \(v\in L_\sigma(N)\); the body hypothesis
has target \(L_\nu(B[\theta,N/y])=L_\nu((\lambda y.B[\theta])N)\)
after fresh renaming. The conditional uses the second calculation and
\(\delta_n\in L_\iota(\underline n)\) for each branch substitution.
The fixed-point clause is the third calculation. At \(\Gamma=\varnothing\)
and \(t:\iota\), the induction yields \(\den t_C[k]\le S(t)\).
The opposite inequality is \eqref{pure-pcf:eq:head-denot-bound}.
\end{proof}

\begin{proof}[Proof of Proposition~\ref{pure-pcf:prop:source-normal-form}]
Let \(K=G\setminus I\) and \(Z_0(u)=0,\ Z_{j+1}(u)=P(Z_j(u),u)\).
For \(t\in K,r\in\N\) first allow coefficients
\(c^{j}_{t,r,\alpha}\in[0,\infty]\). We construct them so that,
on \(C^I\),
\[
 (Z_j(u)_t)_r=\sum_\alpha c^j_{t,r,\alpha}u^\alpha,\qquad
 0=c^0_{t,r,\alpha}\le c^j_{t,r,\alpha}\le c^{j+1}_{t,r,\alpha}.
\]
Represent each input coordinate by its unit monomial. Constants and
shifts act on output coordinates, and a coordinate sum or product
acts on coefficient arrays \(a,b\) by
\[
 (\textstyle\sum_l a^l)_\alpha=\sum_l a^l_\alpha,\qquad
 (a*b)_\alpha=\sum_{\beta+\gamma=\alpha}a_\beta b_\gamma .
\]
Lemma~\ref{pure-pcf:lem:extended-arithmetic} and reindexing of
nonnegative sums identify these operations with sums and products of
the evaluated series even on \(C^I\). All coefficient operations are
monotone. Induction from the zero array proves the two assertions.

Set \(c_{t,r,\alpha}=\sup_jc^j_{t,r,\alpha}\).
Take \(v_{i,n}=2^{-n-1}\) for all \(i,n\). Every \(v^\alpha>0\).
By Lemma~\ref{pure-pcf:lem:independent-replies},
\(c^j_{t,r,\alpha}v^\alpha\le (Z_j(v)_t)_r\le1\), whence
\(c_{t,r,\alpha}\le1/v^\alpha<\infty\). For all \(u\in C^I\),
\[
 \sum_\alpha c_{t,r,\alpha}u^\alpha
 =\sup_j\sum_\alpha c^j_{t,r,\alpha}u^\alpha
 =(\sup_j Z_j(u)_t)_r .
\]
The first equality follows by directed continuity of extended
multiplication and summation. For \(u\in X^I\), the sum over \(r\)
is at most one by the same lemma and directed closure of \(X\).
Thus \(Z(u)=\sup_j Z_j(u)=\mu_z P(z,u)\) on \(C^I\) is the
coefficient extension of normalized maps, and is Scott continuous.
Define \(A_{i,j}\) and \(R\) on \(X^I\) by projecting the designated
argument and output coordinates from \((Z(u),u)\). Their extensions
are the same projections on \(C^I\).

We apply Beki\'c's identity for simultaneous least fixed
points~\cite{bekic84}. Write \(H(u,z)\) for the external right-hand
sides and set \(u^*=\mu_u H(u,Z(u))\). The fixed-point equations give
\[
 Z(u^*)=P(Z(u^*),u^*),\qquad u^*=H(u^*,Z(u^*)).
\]
For any prefixed pair \(P(w,v)\le w,\ H(v,w)\le v\), leastness
against prefixed points and monotonicity give
\[
 Z(v)\le w,\qquad H(v,Z(v))\le H(v,w)\le v,\qquad
 u^*\le v,\qquad Z(u^*)\le Z(v)\le w .
\]
Therefore \((u^*,Z(u^*))\) is the least joint solution. Its output
coordinate \(R^+(u^*)\) equals the denotation by
Lemma~\ref{pure-pcf:lem:head-exactness}.
\end{proof}

\section{Reduction paths and approximations of type domains}\label{app:semantics-details}

\subsection{From finite evaluations to first-arrival paths}\label{app:operational-proof}

The finite derivations used in Section~\ref{sec:big-step} are generated
by the following rules, modulo renaming of bound variables.
\[
 \frac{}{V\Downarrow^{1}V}\;(\mathrm{Val})
 \qquad
 \frac{p>0}{\PurePCFCoin(p)\Downarrow^{p}\PurePCFNum0}\;(\mathrm{Coin}_0)
 \qquad
 \frac{p<1}{\PurePCFCoin(p)\Downarrow^{1-p}\PurePCFNum1}\;(\mathrm{Coin}_1)
\]
\[
 \frac{F\Downarrow^a\lambda x^\sigma.R \qquad R[A/x]\Downarrow^b V}
      {F\,A\Downarrow^{ab}V}\;(\mathrm{App})
 \qquad
 \frac{M\Downarrow^a\PurePCFNum n}
      {\PurePCFSucc(M)\Downarrow^a\PurePCFNum{n+1}}\;(\mathrm{Succ})
\]
\[
 \frac{M\Downarrow^a\PurePCFNum0 \qquad P\Downarrow^b V}
      {\PurePCFIf{M}{P}{z.Q}\Downarrow^{ab}V}\;(\mathrm{If}_0)
 \qquad
 \frac{M\Downarrow^a\PurePCFNum{n+1} \qquad Q[\PurePCFNum n/z]\Downarrow^b V}
      {\PurePCFIf{M}{P}{z.Q}\Downarrow^{ab}V}\;(\mathrm{If}_+)
\]
\[
 \frac{F(\PurePCFFix_\tau F)\Downarrow^a V}
      {\PurePCFFix_\tau F\Downarrow^a V}\;(\mathrm{Fix})
\]
For a single evaluation frame, a first-arrival path admits a unique
split into two paths joined by a deterministic root step.

A single evaluation frame \(G\) has one of the forms in the first
column below. For a value \(W\) of its hole type, denote by
\(\kappa_G(W):G[W]\to B_G(W)\) the indicated edge of weight one.
\[
\begin{array}{lll}
 G & W & B_G(W)\\ \hline
 [-]\,A                       & \lambda x.R       & R[A/x] \\
 \mathsf{succ}([-])           & \underline n      & \underline{n+1} \\
 \mathsf{if}([-],P,z.Q)       & \underline 0      & P \\
 \mathsf{if}([-],P,z.Q)       & \underline{n+1}  & Q[\underline n/z].
\end{array}
\]
For a path \(\pi\) evaluating the active subterm, \(G[\pi]\) denotes
the path obtained by lifting each of its edges under the frame.
Juxtaposition of paths denotes concatenation in execution order.

\begin{lemma}[Unique factorization at an evaluation frame]
\label{op:frame-factorization}
Let \(M:\sigma\) be closed, let \(G\) be a frame making \(G[M]:\tau\)
closed, and let \(V:\tau\) be a closed value. There is a bijection
\[
 \coprod_{W\in\mathrm{Val}_\sigma}
     \mathcal P(M,W)\times\mathcal P(B_G(W),V)
       \;\longrightarrow\;\mathcal P(G[M],V),\qquad
 (W,\pi,\eta)\longmapsto G[\pi]\,\kappa_G(W)\,\eta ,
\]
where \(\mathrm{Val}_\sigma\) is the set of closed values of type
\(\sigma\). The image has length \(|\pi|+1+|\eta|\) and weight
\(w(\pi)w(\eta)\).
\end{lemma}
\begin{proof}
Let \(\mathrm{Out}(L)\) be the set of positive-weight reduction edges
with source \(L\). Inversion of the three frame rules gives
\[
 \mathrm{Out}(G[L])=
 \begin{cases}
   \{G[e]:e\in\mathrm{Out}(L)\},&L\notin\mathrm{Val}_\sigma,\\
   \{\kappa_G(L)\},&L\in\mathrm{Val}_\sigma.
 \end{cases}
\]
In the first case \(G[e]\) determines \(e\) by removing the outer
frame and \(w(G[e])=w(e)\). In the second case the canonical forms at
the hole type select the row of the frame table.

Fix \(\gamma=(e_1,\ldots,e_l)\in\mathcal P(G[M],V)\). Put
\(j=\min\{i:e_i\text{ contracts at the root}\}\). The minimum
exists: if all \(e_i\) were lifted edges, induction on \(i\) would
give a state \(G[M_i]\) after every prefix, including the value \(V\),
whereas no term of the form \(G[M_i]\) is a value. For \(i<j\)
there is a unique \(e'_i:M_{i-1}\to M_i\) with \(e_i=G[e'_i]\)
and \(M_0=M\). The two cases of the displayed equality give
\[
 M_i\notin\mathrm{Val}_\sigma\ (0\le i<j-1),\quad
 W=M_{j-1}\in\mathrm{Val}_\sigma,\quad e_j=\kappa_G(W).
\]
Consequently \(\pi=(e'_1,\ldots,e'_{j-1})\in\mathcal P(M,W)\)
and \(\eta=(e_{j+1},\ldots,e_l)\in\mathcal P(B_G(W),V)\).
Conversely the first root contraction in \(G[\pi]\kappa_G(W)\eta\)
occurs at index \(|\pi|+1\); splitting there recovers
\((W,\pi,\eta)\), including both empty-path cases. Finally
\[
 |\gamma|=|\pi|+1+|\eta|,\qquad
 w(\gamma)=\Bigl(\prod_{i<j}w(e'_i)\Bigr)\,1\,
                    \Bigl(\prod_{i>j}w(e_i)\Bigr)=w(\pi)w(\eta).\qedhere
\]
\end{proof}

\begin{proof}[Proof of Proposition~\ref{op:big-small-agreement}]
Write \(G\langle W;\pi,\eta\rangle=G[\pi]\kappa_G(W)\eta\).
Lemma~\ref{op:frame-factorization} gives unique arguments for this
notation for each fixed frame. Denote an empty path by \(\epsilon_W\),
a coin edge of outcome \(i\) by \(e_p^i\), and the unfolding edge
of \(\mathsf{fix}_\tau F\) by \(u_F\).

\emph{Construction.} In the table below read each row left to right to
define \(\Phi\) by structural recursion on the derivation. Read it
right to left to define \(\Psi\) by strong induction on path length.
In the forward direction \(\pi_i=\Phi(d_i)\); in the reverse direction
\(d_i=\Psi(\pi_i)\).
\[
\begin{array}{ll}
 \text{derivation}&\text{path}\\ \hline
 \mathrm{Val}_W & \epsilon_W\\
 \mathrm{Coin}_i & e_p^i\quad(w(e_p^i)>0)\\
 \mathrm{Fix}(d_1)&u_F\,\pi_1\\
 \mathrm{Succ}(d_1)&G\langle\underline n;\pi_1,\epsilon_{\underline{n+1}}\rangle\\
 R(d_1,d_2)&G\langle W;\pi_1,\pi_2\rangle
 \quad(R=\mathrm{App},\mathrm{If}_0,\mathrm{If}_+).
\end{array}
\]
For a binary rule, \(W\) is the result of its first premise and
\(B_G(W)\) is the initial term of its second premise.
For a conditional, \(W=\underline0\) selects \(\mathrm{If}_0\),
and \(W=\underline{n+1}\) selects \(\mathrm{If}_+\) with second
initial term \(Q[\underline n/z]\). For successor, \(B_G(W)\)
is already a value, so its only terminating suffix is empty. The
outer constructor selects the row for every nonempty path; every
recursive path argument has length strictly below that of the row's
path by Lemma~\ref{op:frame-factorization} or by removal of \(u_F\).

\emph{Inverse laws.} For a binary rule \(R\), structural induction on
\(d=R(d_1,d_2)\) and strong induction on
\(\gamma=G\langle W;\pi_1,\pi_2\rangle\), respectively, give
\[
\begin{aligned}
 \Psi\Phi(d)&=R(\Psi\Phi(d_1),\Psi\Phi(d_2))=d,\\
 \Phi\Psi(\gamma)&=G\langle W;\Phi\Psi(\pi_1),\Phi\Psi(\pi_2)\rangle
                  =\gamma .
\end{aligned}
\]
For successor the second argument is \(\epsilon_{\underline{n+1}}\)
in both compositions. For \(\mathrm{Fix}\) the unary equations are
\(\Psi\Phi(d)=\mathrm{Fix}(\Psi\Phi(d_1))\) and
\(\Phi\Psi(u_F\pi_1)=u_F\Phi\Psi(\pi_1)\). Each nullary row
pairs a single rule instance with its specified path.

\emph{Length and weight.} The value row has \((|\Phi(d)|,w(\Phi(d)))=(0,1)\);
the coin row has \((1,w(e_p^i))\). For any remaining row with premises
\((d_i)_{i=1}^r\), the inserted edge has weight one, so induction gives
\[
 \bigl(|\Phi(d)|,w(\Phi(d))\bigr)
   =\bigl(1+\textstyle\sum_i c(d_i),\ \prod_i w(d_i)\bigr)
   =(c(d),w(d)).
\]
Restriction to \(c(d)\le k\) gives the bounded sum by reindexing.
Taking \(\sup_k\) gives the unrestricted sum, since every finite
path has finite length and all summands are nonnegative.
\end{proof}

\subsection{Ground approximants and closure under type formation}\label{app:type-approximation}

The two constructions approximate a subdistribution from below.
The first gives a finite separator for each ground endomap.
The second factors coordinate truncations through valuations on finite
discrete posets.

\begin{proof}[Proof of Proposition~\ref{ppcf:struct:fs}]
For \(F\subseteq_{\rm fin}\N\), \(m\in\N\), put
\(\varepsilon=2^{-m}\). Define two vectors by
\[
 a_{F,m}(x)_n=\mathbf1_F(n)(x_n-\varepsilon)^+,
 \qquad b_{F,m}(x)_n=\mathbf1_F(n)\varepsilon\lfloor x_n/\varepsilon\rfloor ,
 \qquad t^+=\max(t,0).
\]
Order the indices by inclusion in \(F\) and by the usual order in
\(m\). Since \(t\mapsto(t-\varepsilon)^+\) preserves increasing
suprema, each \(a_{F,m}\) preserves directed suprema coordinatewise.
For all \(x\in X\),
\[
 a_{F,m}(x)\le b_{F,m}(x)\le x,\qquad
 b_{F,m}(x)\in X\cap\bigl(\{0,\varepsilon,\ldots,1\}^{F}\times\{0\}^{\N\setminus F}\bigr),
 \qquad \sup_{F,m}a_{F,m}(x)=x .
\]
Here the finite grid is understood as a set of vectors indexed by
\(\N\). If \(F\subseteq F'\) and \(m\le m'\), the coordinate formula gives
\(a_{F,m}\le a_{F',m'}\). Thus the finite grid separates each map
from the identity, and the family is directed with supremum \(\id_X\).

For \(x\in X\), let \(B_x\) consist of the finite-support nonnegative
rational vectors \(b\) with \(b_i<x_i\) on \(\operatorname{supp} b\).
Then \(0\in B_x\), \(b,c\in B_x\Rightarrow b\vee c\in B_x\), and
\(\sup B_x=x\) coordinatewise. If \(x\le\sup D\) for a directed
\(D\subseteq X\), choose \(y^i\in D\) with \(b_i<y^i_i\) for each
\(i\in\operatorname{supp} b\). A common upper bound in \(D\) of
the finite family \((y^i)_i\) dominates \(b\). Hence \(b\ll x\).
The sets \(B_x\) lie in a single countable set of rational vectors
and supply the asserted basis. For \(H\subseteq\downarrow u\),
\(v_n=\sup_{x\in H}x_n\) (with \(\sup\varnothing=0\)) satisfies
\(\sum_n v_n\le\sum_n u_n\le1\) and \(v=\bigvee H\).

Induct on \(\tau\). The ground case has just been proved. If
\(D_\sigma,D_\rho\) are pointed bounded-complete FS-domains, then
\([D_\sigma\to D_\rho]\) is their full FS exponential by
\cite[Theorem~4.2.11]{aj94}; bounded completeness follows from
\cite[Proposition~4.1.5]{aj94}. This is the assertion at \(\sigma\to\rho\).
\end{proof}

\begin{proof}[Proof of Proposition~\ref{ppcf:struct:fva}]
Let \(P_n=\{0,\ldots,n\}\) have the discrete order. For a valuation
\(\nu\in\Vsub P_n\) and any \(A\subseteq P_n\), finite additivity
gives \(\nu(A)=\sum_{k\in A}\nu(\{k\})\). Thus \(\nu\le\mu\) iff
\(\nu(\{k\})\le\mu(\{k\})\) for every \(k\le n\).
Define \(p_n(x)=\sum_{k\le n}x_k\delta_k\) and
\(e_n(\nu)_k=\nu(\{k\}\cap P_n)\).
Both maps preserve directed suprema in each coordinate. Moreover
\[
 (e_np_nx)_k=\mathbf1_{\{k\le n\}}x_k,\qquad
 e_np_n\le e_{n+1}p_{n+1}\le\id_X,\qquad \sup_ne_np_n=\id_X.
\]
The finite-valuation criterion gives \(D_\iota\in\omega\mathbf{FVA}\).
Closure under Scott exponentials and binary products~\cite[Theorem~10.2(i)--(ii)]{fva26}
gives the inductive implications
\[
 D_\sigma,D_\rho\in\omega\mathbf{FVA}\Rightarrow
 D_{\sigma\to\rho}\in\omega\mathbf{FVA},\qquad
 D_\Gamma,D_\sigma\in\omega\mathbf{FVA}\Rightarrow
 D_{\Gamma,x:\sigma}\in\omega\mathbf{FVA}.
\]
For the empty context the composite
\(1\xrightarrow{*\mapsto0}\Vsub 1\to1\) is \(\id_1\).
\end{proof}

\section{Reconstructing function spaces and products from their orders}
\label{app:order-reconstruction}

Section~\ref{sec:carrier-recognition} uses three reconstruction results.
The first identifies a scalar function lattice, the second assembles
its output axes subject to a common mass bound, and the third
extracts a finite product from its incompatible axes.

\subsection{Scalar function lattices}

\begin{proof}[Proof of Lemma~\ref{l4type:scalar}]
We specialize the strict hypograph representation of lower
semicontinuous functions~\cite[Example~I-1.22]{gierz03} to the
closed unit interval. Put \(S=[0,1)^{\rm op}\). Directed suprema in \(S\) are real
infima. In this order \(s\ll_S t\) iff \(t<s<1\): the strict
inequality is detected by a member of any directed set whose real
infimum is at most \(t\), and a sequence decreasing strictly to \(t\)
rules out \(s=t\). Thus \(S\) is continuous, with nonempty Scott
opens \([0,a)\) for \(0<a\le1\). For a continuous dcpo \(D\), define
\[
 U_f=\{(d,t):t<f(d)\},\qquad
 f_U(d)=\sup\bigl(\{0\}\cup\{t:(d,t)\in U\}\bigr).
\]
The Scott topology of \(D\times S\) is the product topology: the
way-below relation on a finite product of continuous dcpos is
coordinatewise, so its basic opens are products. For \(t<f(d)\)
choose \(t<a<f(d)\); then
\((d,t)\in\{f>a\}\times[0,a)\subseteq U_f\).
Conversely, for \(U\in\mathcal O(D\times S)\) every vertical section
is a Scott open of \(S\), hence \(U_d=[0,f_U(d))\), including
\(U_d=\varnothing\). For every \(a\in[0,1)\),
\(\{d:f_U(d)>a\}=\{d:(d,a)\in U\}\) is Scott open.
It follows that \(f_{U_f}=f\), \(U_{f_U}=U\), and
\(L(D)\cong\mathcal O(D\times S)\).
The dcpo \(D\times S\) is continuous, so its Scott-open lattice is
completely distributive by~\cite[Theorem~7.2.28]{aj94}. For pointed \(D\),
Lemma~\ref{l4type:input} gives
\[
 C(L(D))=\{p_{\bot,t}:0\le t<1\},\quad K=\{p_{d,0}:d\in D\},
 \quad \kappa(p_{d,t})=p_{d,0},\quad \lambda(p_{d,t})=p_{\bot,t}.
\]
These identities verify the remaining scalar conditions.

Conversely, suppose the scalar conditions hold for \(L\). The assignment
\(p\mapsto L\setminus\downarrow p\) is an anti-isomorphism from
proper meet-primes to completely prime filters ordered by inclusion.
Its inverse sends a filter \(G\) to \(\bigvee(L\setminus G)\):
the complement is a lower set closed under arbitrary joins, and
meet-closure of \(G\) gives primality. By the open-set/point duality for continuous dcpos and completely
distributive lattices~\cite[Theorem~7.2.28]{aj94},
\[
 Q=P(L)^{\rm op}\ \text{is continuous},\qquad
 b\longmapsto\{p:b\not\le p\}\ \text{identifies }L\text{ with }\mathcal O(Q).
\]
The prime decomposition and the calibration identify \(Q\cong D_L\times S\).
The greatest element \(q\) of \(K\) is least in \(D_L\). Fix
\(s_0\in S\). For directed \(H\subseteq D_L\), let
\((d,s)=\sup_Q(H\times\{s_0\})\). Since \((d,s_0)\) also bounds
the set, \(s_0\le_S s\le_S s_0\); comparison with each upper bound
\((d',s_0)\) gives \(d=\sup H\). Thus \(D_L\) is a dcpo and
\(e(d)=(d,s_0)\), \(r(d,s)=d\) are Scott maps with \(re=\id\).
For \(u\ll e(d)\), if \(d\le\sup H\) then \(u\le e(h)\) for some
\(h\in H\), whence \(r(u)\ll d\) and
\[
 d=r\bigl(\sup_{u\ll e(d)}u\bigr)=\sup_{u\ll e(d)}r(u).
\]
This directed approximation proves continuity of \(D_L\). The
vertical section of \(\{p:b\not\le p\}\) over \(d\) is
\(\{t:b\not\le p_{d,t}\}\); its inverse under \(U\mapsto f_U\)
is \(e_v(b,d)\), as asserted.
\end{proof}

\subsection{Probability-valued function spaces}

\begin{proof}[Proof of Theorem~\ref{l4type:prob-recognition}]
For a family \((f_i)_i\) bounded in \(F(D)\) by \(u\), put
\(g(x)_n=\sup_i f_i(x)_n\). Each coordinate lies in \(L(D)\), and
\(\sum_n g(x)_n\le\sum_n u(x)_n\le1\). Thus \(g=\bigvee_i f_i\) in
\(F(D)\). By Lemma~\ref{l4type:axes},
\(\downarrow f\cong\prod_n\downarrow_{L(D)} f_n\), a product of
principal ideals of the frame \(L(D)\); hence every principal ideal is
a frame. Use the constant axes \(c_n\), the
reference axis \(c_0\), and the coordinate transfers
\(h_{c_n}(b)(d)=b(d)_n\delta_0\). For \(v(t)=p_{\bot,t}\) one has
\(e_v(h_{c_n}(b),d)=b(d)_n\). For distinct axes indexed by a finite
\(S\) and \(b_n\le c_n\), put \(g(d)=\sum_{n\in S}b_n(d)\).
The bounds \(b_n\le u\in F(D)\) imply
\(\sum_{n\in S}b_n(d)_n\le\sum_n u(d)_n\le1\).
Conversely that finite sum bound gives \(g\in F(D)\) and
\(b_n\le g\) for every \(n\in S\). This verifies the budget and
the remaining conditions.

Conversely, assume the four conditions and enumerate \(M(A)=\{c_n:n\in\N\}\).
Write \(E_n(b)=e_v(h_{c_n}(b),-)\), an isomorphism
\(\downarrow c_n\to [D_L\to I]\). If \(i\ne j\), put
\(z=c_i\wedge c_j\). Since \(c_i\) bounds the pair consisting of
\(c_i\) on axis \(i\) and \(z\) on axis \(j\), the budget yields
\[
 1+E_j(z)(d)=E_i(c_i)(d)+E_j(z)(d)\le1\quad(d\in D_L).
\]
Thus \(z=\bot\). Define \(\Phi(a)(d)_n=E_n(a\wedge c_n)(d)\).
Every finite coordinate sum is at most one by the upper bound \(a\);
coordinatewise Scott continuity gives \(\Phi(a)\in F(D_L)\).
The axis decomposition in condition~(ii) implies
\[
 \Phi(a)\le\Phi(b)\iff
 (\forall n)\ a\wedge c_n\le b\wedge c_n\iff a\le b .
\]
Given \(g\in F(D_L)\), put \(b_n=E_n^{-1}(g(-)_n)\).
For finite nonempty \(S\), the budget gives a common upper bound
of the \(b_n\), \(n\in S\), so bounded completeness gives the join
\(a_S=\bigvee_{n\in S}b_n\). Put \(a_\varnothing=\bot\). Their directed supremum \(a=\sup_Sa_S\) exists. Distribute the meet
with \(a\wedge c_n\) in the frame \(\downarrow a\); orthogonality
then gives
\[
 a\wedge c_n=\bigvee_S\bigvee_{j\in S}(b_j\wedge c_n)=b_n .
\]
Hence \(\Phi(a)=g\). Uniqueness of the input up to isomorphism
follows from Corollary~\ref{l4type:cancellation}.
\end{proof}

\subsection{Finite products of argument factors}

\begin{proof}[Proof of Lemma~\ref{l4type:factor-test}]
For \(a,d\in A\), the join of their common lower bounds exists below
\(a\) and equals \(a\wedge d\). For \(E\subseteq\downarrow u\) and
\(d\in A\), distributivity in the frame \(\downarrow u\) gives
\[
 d\wedge\bigvee E=(d\wedge u)\wedge\bigvee E
     =\bigvee_{e\in E}(d\wedge e).
\]
Index coordinates by \(c\in M(A)\) and write \(a_c=a\wedge c\).
For any class \(B\) and \(d\in M(A)\), orthogonality gives
\[
 (\rho_B a)_d=\bigvee_{c\in B}(a\wedge c\wedge d)=
 \begin{cases}a_d,&d\in B,\\ \bot,&d\notin B.\end{cases}
\]
Since \(a=\bigvee_c a_c\), the coordinate map is order-reflecting.
It follows that \(\rho_B^2=\rho_B\le\id\) and
\[
 A_B=\{a\in A:(\forall c\notin B)\ a_c=\bot\}.
\]
In particular \(A_B\) is a lower set. For every bounded family
\((a_j)_j\), the frame law gives
\((\bigvee_j a_j)_c=\bigvee_j(a_j)_c\). Hence \(A_B\) is closed
under bounded joins and directed suprema, and
\(\rho_B(\bigvee_j a_j)=\bigvee_j\rho_B(a_j)\).

For \(a\in A_B\), the maps
\[
 \downarrow a\ \longleftrightarrow\
   \prod_{c\in B}\downarrow a_c,\qquad
 x\longmapsto(x_c)_{c\in B},\qquad
 (y_c)_{c\in B}\longmapsto\bigvee_{c\in B} y_c
\]
are inverse. Indeed, \(y_c\le a_c\le a\) for all \(c\), and
\((\bigvee_c y_c)_d=\bigvee_c(y_c\wedge d)=y_d\) for \(d\in B\).
Thus every \(a\in J(A_B)\) has exactly one nonzero coordinate and
lies below its unique axis \(c\in B\). For each \(c\in B\),
\(\downarrow_{A_B}c=\downarrow_A c\), so \(c\in J(A_B)\).
No two distinct axes are comparable by orthogonality. It follows
that \(M(A_B)=B\).

For \(a_i\in A_{B_i}\), boundedness of the tuple gives
\(b=\bigvee_i a_i\in A\). For \(c\in B_j\),
\(b_c=\bigvee_i (a_i)_c=(a_j)_c\); thus \(\rho_{B_j}b=a_j\).
Conversely, \(\bigvee_i\rho_{B_i}a=\bigvee_{c\in M(A)}a_c=a\).
Both tuple maps preserve order, which proves the product isomorphism.

Finally suppose \(A_B\cong U\times V\), with least elements \(0_U,0_V\).
For \(c\in M(A_B)\) with coordinates \((u_c,v_c)\),
\(\downarrow c\cong\downarrow u_c\times\downarrow v_c\); hence
\(u_c=0_U\) or \(v_c=0_V\). Axes in opposite faces would have the
common upper bound \((u_c,v_{c'})\), contrary to incompatibility in
\(B\). Since \(B\ne\varnothing\), relabel so all axes lie in
\(U\times\{0_V\}\). For \(a=(u,v)\), every \(a_c\), \(c\in B\),
lies below \((u,0_V)\). Their join is \(a\), so \(v=0_V\).
Thus \(V\) is a singleton.
\end{proof}

\section{Effective names and realization of sequential profiles}
\label{app:effective-profiles}

The first two proofs establish the effective presentations used in
Section~\ref{sec:function-effectivity} and in
Section~\ref{sec:sequential-definability}. The last two subsections
prove Theorem~\ref{ppcf:eff:profile-realization} by translating
between terms, typed procedure trees and tables of terminal weights.

\subsection{Compact names in the full type hierarchy}\label{app:compact-names}

\begin{proof}[Proof of Proposition~\ref{ppcf:eff:full-names}]
\emph{Compact tables.} At ground type identify \(b\in B\) with the compact \(\downarrow b\) of \(A_\iota\). Assume the assertion for \(\sigma,\tau\). Put \(A_{\sigma\to\tau}=[A_\sigma\to A_\tau]\). For \(T\subseteq K_\sigma\times K_\tau\) finite, write \(T_1,T_2\) for its two projections and \(S\mathord\uparrow\) for the existence of a common upper bound of \(S\). Define
\[
 \mathrm{legal}(T)\iff (\forall S\subseteq T)\,(S_1\mathord\uparrow\Rightarrow S_2\mathord\uparrow),\qquad
 f_T(x)=\bigvee\{b:(a,b)\in T,\ a\le x\}.
\]
For legal \(T\) the active outputs are bounded; the empty join is bottom. If \(x=\sup_i x_i\) with \((x_i)_i\) directed, compactness of the finitely many active inputs gives an index \(j\) with the same active rows at \(x_j\) and \(x\). Hence \(f_T(x)=\sup_i f_T(x_i)\). For any Scott map \(g\),
\[
 f_T\le g\iff (\forall(a,b)\in T)\ b\le g(a).
\]
Applying this equivalence to \(g=\sup_i g_i\) and using compactness of the finitely many \(b\)'s gives \(f_T\le g_j\) for some \(j\); thus \(f_T\) is compact. For any \(g\), the finite subrelations of \(\{(a,b):b\le g(a)\}\) are legal and directed by union. Algebraicity and continuity give
\[
 g(x)=\sup_{a\in K_\sigma,\ a\le x}\;\sup_{b\in K_\tau,\ b\le g(a)} b
     =\sup_{T:\ f_T\le g} f_T(x).
\]
A compact \(g\) therefore equals some \(f_T\). For a finite family \((T_j)_j\), compatibility is equivalent to legality of \(\bigcup_jT_j\): any upper map bounds jointly activated rows at a common upper input; conversely the legal union denotes their join. The row criterion with \(g=f_U\) decides compact order. Legality, order and union use finitely many tests at the two constituent types. For an arbitrary bounded family of maps, the pointwise join preserves directed suprema by interchanging the two suprema; hence \(A_{\sigma\to\tau}\) is bounded complete.

\emph{Embedding and names.} Set
\[
 e_{\sigma\to\tau}(f)=e_\tau f r_\sigma,\quad
 r_{\sigma\to\tau}(g)=r_\tau g e_\sigma,\quad
 P_{\sigma\to\tau}(g)=P_\tau g P_\sigma.
\]
Composition is Scott-continuous. Substitution of \(r_\nu e_\nu=\id\) and \(P_\nu\le\id\), \(\nu\in\{\sigma,\tau\}\), gives \(r_{\sigma\to\tau}e_{\sigma\to\tau}=\id\) and \(P_{\sigma\to\tau}\le\id\). Write \(K(y)=\{c:c\text{ compact},\ c\le y\}\) in the appropriate algebraic domain. The rules for evaluation and currying are
\[
\begin{aligned}
 c\in K(g(x))&\iff\exists f_T\in K(g)\ \exists a\in K(x)\quad c\le f_T(a),\\
 f_T\in K(\operatorname{curry}G(x))&\iff
       (\forall (a,b)\in T)\ b\in K(G(x,a)).
\end{aligned}
\]
The first equivalence follows from compactness of \(c\) and the directed supremum of the evaluations \(f_T(a)\); the second is the row criterion. Principal compact names are computable, and finite conjunctions of c.e. tests are c.e. Both operations, and hence composition, are uniformly computable. By \eqref{ppcf:eff:ground-wb},
\(b\in P_\iota(J)\iff(\exists c\in J)\ b\ll c\). The displayed formula for \(P_{\sigma\to\tau}\) proves computability of all projections by induction.

\emph{Source operations.} In an algebraic environment \(z\in A_\Gamma\), the induction invariant for a judgement \(\Gamma\vdash M:\nu\) is the uniform enumeration of
\(K(e_\nu(\den M(r_\Gamma z)))\), where \(r_\Gamma\) acts componentwise. For \(M=x_i\) enumerate \(K(P_{\Gamma_i}(z_i))\). For application and abstraction respectively use
\[
 e_{\sigma\to\tau}(f)(e_\sigma x)=e_\tau(f(x)),\qquad
 e_{\sigma\to\tau}(f)(a)=e_\tau(f(r_\sigma a)).
\]
The second equation applies the body induction hypothesis at \((z,a)\), followed by currying. Numerals and coins have rational lower names. Successor shifts coordinates. At a ground-result conditional, the \(m\)th output has form \(s_m=\sum_n p_n y_{n,m}\), with the positive branch evaluated at the known predecessor. For every rational \(0\le q<s_m\) some finite partial sum of rational lower approximations exceeds \(q\); conversely every such witness implies \(q<s_m\). Apply \eqref{ppcf:eff:ground-wb} to these coordinate tests. At arrow results, evaluation at further arguments gives the same ground mixture, followed by currying. For a fixed point, set \(v_0=e_\sigma(\bot)\), \(v_{j+1}=e_{\sigma\to\sigma}(f)(v_j)\). Induction gives \(v_j=e_\sigma(f^j(\bot))\); consequently
\[
 K(e_\sigma(\operatorname{lfp} f))
  =K(\sup_j v_j)=\bigcup_j K(v_j).
\]
Dovetailing enumerates the union. The same compactness argument yields \(I_\tau(\sup_i x_i)=\bigcup_iI_\tau(x_i)\) for directed families. Algebraicity and \(re=\id\) give \(I_\tau(x)\subseteq I_\tau(y)\iff e_\tau x\le e_\tau y\iff x\le y\).

\emph{Comparison of presentations.} For \(\tau=\iota\), \(I_\iota(x)=\{b\in B:b\ll x\}\). For \(f:X\to X\) the row test becomes
\[
 f_T\in I_{\iota\to\iota}(f)\iff (\forall(a,b)\in T)\ b\ll f(a).
\]
Let \(\mathcal H_f\) consist of finite joins of \(a\Rightarrow b\) satisfying these row tests. By the rational-step basis construction, \(H\ll f\) for \(H\in\mathcal H_f\), and \(\mathcal H_f\) is directed with supremum \(f\). Enumerating the single rows therefore enumerates \(\mathcal H_f\), and for every rational basis join \(G\),
\[
 G\ll f\iff(\exists H\in\mathcal H_f)\ G\le H.
\]
The finite rational order test decides \(G\le H\). Conversely the enumeration of rational basis joins \(H\ll f\) yields the row tests by
\[
 b\ll f(a)\iff(\exists H\ll f\text{ in the rational basis})\ b\ll H(a),
\]
since their evaluations increase to \(f(a)\) and \(b\) has finitely many strict coordinate requirements. These requirements are decidable at rational \(H(a)\). Dovetailing the row tests on legal tables computes \(I_{\iota\to\iota}(f)\).
\end{proof}

\subsection{Local capacities and least query budgets}\label{app:local-budgets}

\begin{proof}[Proof of Lemma~\ref{ppcf:eff:capacity}]
\emph{Order and basis.} Let \(S\subseteq H\times O\) be finite and compatible. For a directed family \((a_i)_i\) of legal tables,
\[
 \sum_{c\in S}\sup_i(a_i)_c=\sup_i\sum_{c\in S}(a_i)_c\le 1.
\]
Thus directed suprema are coordinatewise. If \(U\) is bounded by a legal table \(u\), the coordinatewise supremum of \(U\) lies below \(u\) and is legal. Write \(a|F\) for extension by zero of the restriction of \(a\) to a finite set \(F\). The family \(((1-2^{-m})a|F)_{m,F}\) is directed with supremum \(a\). Therefore
\[
 b\ll a\iff |\operatorname{supp}(b)|<\infty\ \text{ and }\
 (\forall c\in\operatorname{supp}(b))\ b_c<a_c.
\]
Necessity follows by choosing an approximant above \(b\); sufficiency follows by choosing one common upper index for the strict tests in any directed family with supremum above \(a\). The finite dyadic approximants specified by this criterion are directed by coordinatewise maximum and approximate every coordinate. For a finite dyadic table, testing all subsets of its support decides legality. A basis cut is c.e. from uniform lower names by the finite strict tests. Conversely the one-coordinate tests \(q\mathbf1_c\ll a\), \(0<q<1\) dyadic, enumerate the positive dyadic lower bounds for \(a_c\); allowing zero recovers every coordinate as a supremum.

\emph{Retraction.} Let \(B_T\) be the finite legal dyadic tables and \(L=\operatorname{Idl}(B_T)\). For \(a\in T(J,O)\) and \(I\in L\) define
\[
 e(a)=\{b\in B_T:b\ll a\},\qquad r(I)=\sup I.
\]
The preceding strict tests commute with directed unions, so \(e\) is continuous; \(r(\bigcup_i I_i)=\sup_i r(I_i)\) for directed ideals. The basis identity gives \(re=\id\). Enumerate \(B_T=(b_i)_i\), set \(F_N(I)=\{b_i\in I:i\le N\}\), and put \(p_N(I)=\downarrow\bigvee F_N(I)\) (empty join zero). Directedness of \(I\) bounds \(F_N(I)\) in \(I\); its coordinatewise maximum belongs to \(I\). Hence
\[
 p_N(I)\subseteq I,\quad F_N(p_N(I))=F_N(I),\quad
 p_N^2=p_N,\quad |p_N(L)|\le2^{N+1}.
\]
For directed ideals \((I_j)_j\), finiteness gives \(F_N(\bigcup_j I_j)=F_N(I_k)\) for some \(k\). Thus \(p_N\) is continuous, \(p_N\le p_{N+1}\) and \(\bigcup_N p_N(I)=I\). This proves bifiniteness of \(L\). The finite image of \(r p_N e\) separates \(r p_N e\) from \(\id\), and \(\sup_N r p_N e=\id\), proving the FS assertion. For a countable product use the disjoint union of local coordinate sets and require legality separately in each factor. Finite supports meet finitely many factors, so the same strict tests, finite maxima and ideal maps apply effectively.

\emph{Least budgets.} For \(h\in H\), let \(\mathcal S_d(h)\) be the finite compatible sets of terminals whose histories extend \(h\) by fewer than \(d\) queries. Put \(M_d(h)=\sup_{S\in\mathcal S_d(h)}\sum_{c\in S}a_c\), with \(M_0=0\). Every \(S\in\mathcal S_{d+1}(h)\) is the disjoint union of a finite set of terminals at \(h\) and sets \(S_j\in\mathcal S_d(h(j,n_j))\) for finitely many distinct first queries \(j\). Compatibility forces one answer \(n_j\) for each \(j\). Conversely any such family has compatible union, since its groups have distinct first queries. Taking finite suprema of partial sums gives
\[
 M_{d+1}(h)=A_a(h)+\sum_j\sup_n M_d(h(j,n)),\quad
 M_d=B_a^d,\quad B_a(\epsilon)=\sup_d M_d(\epsilon)\le1.
\]
The second identity is induction on \(d\). Monotone convergence and commutation of the suprema in \(d,n\) give
\(B_a(h)=A_a(h)+\sum_j r_{h,j}\), and \(B_a(h(j,n))\le r_{h,j}\).
Thus \(b_\epsilon=1\), \(b_{h(j,n)}=r_{h,j}\) satisfy \eqref{ppcf:eff:query-budget}. For any other completion \(r',b'\), \(B_a^0\le b'\) and
\[
 B_a^d\le b'\ \Longrightarrow\ \sup_n B_a^d(h(j,n))\le r'_{h,j}
 \ \Longrightarrow\ B_a^{d+1}(h)\le A_a(h)+\sum_j r'_{h,j}\le b'_h.
\]
Taking the supremum over \(d,n\) yields \(r_{h,j}\le r'_{h,j}\). Uniform enumeration of \(d,S\in\mathcal S_d(h)\) and finite dyadic lower bounds for \(\sum_{c\in S}a_c\) supplies a lower name for \(B_a(h)\); dovetailing over \(n\) supplies one for \(r_{h,j}\).
\end{proof}

\subsection{Normalization and finite interpretation of procedure trees}\label{app:procedure-trees}
\label{ppcf:l4:typed-normalization}

The deterministic constructors below are those of the nested sequential
procedures (PCF B\"ohm trees) studied by Longley and Normann \cite{ln15}.
The explicit grammar appears in \cite[Section~2.2]{longley19}. We add a fair-choice node and use
the fair-coin translation of Section~\ref{sec:language}.

Write a type as $\tau=\tau_1\to\cdots\to\tau_k\to\iota$.
A \emph{procedure tree} of type $\tau$ in a finite context $\Gamma$
consists of this fixed block of $k$ binders followed by a ground tree
in $\Gamma,\tau_1,\ldots,\tau_k$.  Ground constructors are
\[
 \bot,\qquad \underline n,\qquad
 \mathsf{fair}(s,t),\qquad
 \mathsf{case}_i(p_1,\ldots,p_l;(t_n)_{n\in\N}).
\]
In the last constructor the variable at position $i$ has type
$\sigma_1\to\cdots\to\sigma_l\to\iota$, and $p_j$ is a
procedure of type $\sigma_j$ in the current context.  Each $t_n$
is a ground continuation in that same context.  The answer $n$ is
already a value; it is not a computation to be rerun.  Bound variables
are recorded by their zero-based positions in the growing variable
context, called \emph{de Bruijn levels}.  The implicit binder block adds fresh
levels, and an argument procedure captures the context where it occurs.
The bottom procedure at a function type is its fixed binder block
followed by a bottom body.

Let $P_{\Gamma,\tau}$ denote these possibly infinite trees, ordered by
inclusion of their labelled information, and put $E_\Gamma=P_{\Gamma,\iota}$.
A label determines its constructor and its available child slots.
The countably many answer slots of a case node do not themselves
constitute infinitely many nonbottom labels.
A finite partial tree is compact, every tree is the directed union of
its finite restrictions, and consistent trees have their union as a
join.  Finite tree validity and compatibility are decidable from the
finite type codes.  Thus these are effective bounded-complete algebraic
domains.  Equivalently, an effective tree has a partial recursive node
reader which returns the label at each present nonbottom address and
diverges at absent addresses.  This equivalence follows by enumerating
labelled addresses in one direction and waiting for all the finitely
many labels of a proposed finite restriction in the other.

The interpretation $d$ is given by currying at the binder blocks and
\begin{align*}
 d(\bot)(\rho)&=0,&
 d(\underline n)(\rho)&=\delta_n,\\
 d(\mathsf{fair}(s,t))(\rho)&=\tfrac12d(s)(\rho)+\tfrac12d(t)(\rho),\\
 d(\mathsf{case}_i(\vec p;(t_n)))(\rho)
  &=\sum_n[\rho_i(d(p_1)(\rho))\cdots(d(p_l)(\rho))](n)
                                                     d(t_n)(\rho).
\end{align*}
Finite restrictions have mass at most one, and their directed supremum
defines $d$ for arbitrary trees.  Evaluation, currying and nonnegative
summation make $d$ jointly Scott-continuous in the tree and environment.
Every external head $\rho_i$ ranges over the full Scott function space.

\begin{lemma}[Effective full Scott normalization]
\label{ppcf:l4:normalization}
From a source judgment $\Gamma\vdash M:\tau$ one can uniformly
construct an effective tree $\mathcal B(M)\in P_{\Gamma,\tau}$ such that
\[
 d(\mathcal B(M))=\den M:D_\Gamma\longrightarrow D_\tau.
\]
The source term may use internal auxiliary types, including
fixed-point types, outside the subtype closure of its external
judgement.
\end{lemma}
\begin{proof}
\emph{Binding and the value domains.} For \(t\in E_\Gamma\), \(k\in E_\Gamma^{\N}\), define \(B(t,k)\) by the following equations, extending from finite restrictions by directed suprema:
\[
\begin{aligned}
 B(\bot,k)&=\bot,& B(\underline n,k)&=k_n,\\
 B(\mathsf{fair}(s,t),k)&=\mathsf{fair}(B(s,k),B(t,k)),\\
 B(\mathsf{case}_i(\vec p;(t_j)_j),k)&=\mathsf{case}_i(\vec p;(B(t_j,k))_j).
\end{aligned}
\]
At a case node set \(z=\rho_i(d(p_1)(\rho))\cdots(d(p_l)(\rho))\). Induction on finite restrictions gives
\begin{equation}\label{ppcf:l4:tree-bind}
 d(B(t,k))(\rho)=\sum_n d(t)(\rho)(n)\,d(k_n)(\rho).
\end{equation}
The bottom and numeral equations give zero and \(d(k_n)(\rho)\); the fair equation distributes a binary average. For the case equation the induction step is the nonnegative sum identity
\[
 \sum_j z(j)\sum_n d(t_j)(\rho)(n)d(k_n)(\rho)
 =\sum_n\Big(\sum_j z(j)d(t_j)(\rho)(n)\Big)d(k_n)(\rho).
\]
Pass to the directed supremum, using continuity of \(d\), of evaluation at \(\rho_i\), and of nonnegative summation. A reader for \(B\) follows the requested address in \(t\); upon reaching a bound output \(n\) it sends the remaining address to the reader of \(k_n\). Inside a case-argument subtree it sends the remaining address to that subtree unchanged.

Let \(i:\Gamma\hookrightarrow\Delta\) range over increasing type-preserving injections of positions. Write \(W_i\) for renaming along \(i\); under a binder, extend \(i\) by sending the new position to the new position. Define
\[
\begin{aligned}
 V_\iota(\Gamma)&=E_\Gamma,\\
 V_{\sigma\to\nu}(\Gamma)&=\{(F_i)_i:F_i\in[V_\sigma(\Delta)\to V_\nu(\Delta)],\
 W_j(F_i(a))=F_{ji}(W_j a)\ \text{for all }j,a\}.
\end{aligned}
\]
Pointwise directed suprema and bottom satisfy the naturality equation. Set \((W_h F)_j=F_{jh}\) and \(\operatorname{app}(F,a)=F_{\id}(a)\). Extend binding to all result types by
\[
 B_\iota=B,\qquad B_{\sigma\to\nu}(t,k)_i(a)=B_\nu(W_i t,((k_n)_i(a))_n).
\]
The constructor equations give \(W_i B(t,k)=B(W_it,(W_i k_n)_n)\); induction on the result type gives the same identity for \(B_\nu\).

Let \(\eta\) assign normalization values at \(\Gamma\) to the source variables and write \(\widehat n=\underline n\) for a numeral tree. Interpret variables by lookup, numerals by \(\widehat n\), fair coin by \(\mathsf{fair}(\widehat0,\widehat1)\), and set
\[
\begin{aligned}
 \den{\lambda x.M}^V(\eta)_i(a)&=\den M^V((W_i\eta)[x:=a]),\\
 \den{MN}^V(\eta)&=(\den M^V(\eta))_{\id}(\den N^V(\eta)),\\
 \den{\mathsf{succ}(M)}^V(\eta)&=B(\den M^V(\eta),(\widehat{n+1})_n),\\
 \den{\PurePCFIf M P{z.Q}}^V(\eta)&=B_\nu(\den M^V(\eta),k),\\
 k_0&=\den P^V(\eta),\qquad k_{n+1}=\den Q^V(\eta[z:=\widehat n]),\\
 \den{\mathsf{fix}_\nu F}^V(\eta)&=\sup_j((\den F^V(\eta))_{\id})^j(\bot).
\end{aligned}
\]
Each right-hand side is continuous. Naturality follows from \(W_jW_i=W_{ji}\) for abstraction, from naturality of \(F\) for application, and from the binding identity for ground elimination. For fixed points, naturality at iterate \(j+1\) follows from naturality of application and the identity at \(j\); \(W_i\) preserves bottom and the supremum of the iterates.

\emph{Reflection, reification and correctness.} A neutral \(h=x_l p_1\cdots p_m\) denotes \(d(h)(\rho)=\rho_l(d(p_1)(\rho))\cdots(d(p_m)(\rho))\). Define \(r_\nu\) on neutrals and \(q_\nu\) on normalization values by simultaneous induction on the type:
\[
\begin{aligned}
 r_\iota(x_l\vec p)&=\mathsf{case}_l(\vec p;(\widehat n)_n),&q_\iota(v)&=v,\\
 r_{\sigma\to\nu}(h)_i(a)&=r_\nu((W_i h)q_\sigma(a)),&
 q_{\sigma\to\nu}(v)&=\lambda x^\sigma.q_\nu(v_{i_\Gamma}(r_\sigma(x))).
\end{aligned}
\]
Here \(i_\Gamma:\Gamma\hookrightarrow(\Gamma,\sigma)\); successive abstractions form one binder block. The four clauses are continuous by type induction. To check commuting with weakening, let \(j:\Gamma\hookrightarrow\Delta\) and \(j^+i_\Gamma=i_\Delta j\) with \(j^+\) preserving the new binder. For a fresh \(x'\) in \((\Delta,\sigma)\),
\[
 W_{j^+}(v_{i_\Gamma}(r_\sigma(x)))
 =v_{j^+i_\Gamma}(W_{j^+}r_\sigma(x))
 =(W_jv)_{i_\Delta}(r_\sigma(x')).
\]
Reification at \(\nu\) gives \(W_jq_{\sigma\to\nu}(v)=q_{\sigma\to\nu}(W_jv)\). For reflection, both arrow families at \(k:\Delta\hookrightarrow\Lambda\) and \(a\in V_\sigma(\Lambda)\) equal \(r_\nu((W_{kj}h)q_\sigma(a))\). The reflected arrow satisfies the defining naturality equation itself.
Indeed, for \(h:\sigma\to\nu\), \(i:\Gamma\hookrightarrow\Delta\),
\(j:\Delta\hookrightarrow\Lambda\), the result-type induction
hypothesis and naturality of \(q_\sigma\) give
\[
 W_j(r_{\sigma\to\nu}(h)_i(a))
 =r_\nu\big((W_{ji}h)\,q_\sigma(W_ja)\big)
 =r_{\sigma\to\nu}(h)_{ji}(W_ja).
\]
At ground type renaming preserves each constructor.

Write \(v\mathrel{\mathcal R_{\Gamma,\iota}}f\) for \(d(v)=f\), and write \(v\mathrel{\mathcal R_{\Gamma,\sigma\to\nu}}f\) if
\[
 (\forall i:\Gamma\hookrightarrow\Delta)\ (\forall a\mathrel{\mathcal R_{\Delta,\sigma}}g)\quad
  v_i(a)\mathrel{\mathcal R_{\Delta,\nu}}
   [\rho\mapsto f(\rho|i)(g(\rho))].
\]
Here \(f:D_\Gamma\to D_{\sigma\to\nu}\) and \(g:D_\Delta\to D_\sigma\) are Scott maps. By type induction each relation contains the bottom pair and is closed under directed suprema: at ground type use continuity of \(d\), at an arrow apply the result-type closure to the evaluations at fixed \(i,a,g\). Weakening preserves related pairs, with \(f\) replaced by \(\rho\mapsto f(\rho|i)\), since restrictions compose. Write \(\mathcal R\) when the indices are determined by the expressions. Simultaneous type induction gives
\[
 r_\nu(h)\mathrel{\mathcal R}d(h),\qquad
 v\mathrel{\mathcal R}f\ \Longrightarrow\ d(q_\nu(v))=f.
\]
At ground type use \(\sum_n d(h)(\rho)(n)\delta_n=d(h)(\rho)\) and \(q_\iota=\id\). At an arrow, suppose \(a\mathrel{\mathcal R}g\). Then \(d(q_\sigma(a))=g\), so the reflection hypothesis at \(\nu\) applied to \((W_i h)q_\sigma(a)\) gives the arrow relation. For reification, \(r_\sigma(x)\mathrel{\mathcal R}[(\rho,b)\mapsto b]\); the arrow relation at \(i_\Gamma\) gives
\[
 d(q_\nu(v_{i_\Gamma}(r_\sigma(x))))(\rho,b)=f(\rho)(b)
 \qquad(\rho\in D_\Gamma,\ b\in D_\sigma).
\]
The fresh variable is interpreted by the full projection
\((\rho,b)\mapsto b\), so the displayed identity ranges over every
\(b\in D_\sigma\), including those without a source term. Currying
proves the assertion at \(\sigma\to\nu\). Also, by \eqref{ppcf:l4:tree-bind} and pointwise induction at arrow results,
\[
 t\mathrel{\mathcal R}g,\quad(\forall n)\ k_n\mathrel{\mathcal R}f_n
 \quad\Longrightarrow\quad B_\nu(t,k)\mathrel{\mathcal R}
 [\rho\mapsto\textstyle\sum_n g(\rho)(n)f_n(\rho)].
\]

For \(\Xi\vdash M:\nu\), \(\eta_x\mathrel{\mathcal R} f_x\) for \(x\in\Xi\), let \(f_\eta(\rho)=(f_x(\rho))_{x\in\Xi}\). Structural induction yields
\[
 \den M^V(\eta)\mathrel{\mathcal R_{\Gamma,\nu}}\den M\circ f_\eta .
\]
Variables use the environment hypothesis. Numerals and the fair coin satisfy the ground equation for \(d\). Application uses the arrow clause at \(\id_\Gamma\); abstraction uses the body hypothesis at \(((W_i\eta),a)\), related to \(\rho\mapsto (f_\eta(\rho|i),g(\rho))\). Successor and conditional use the binding implication above, with \(\widehat n\mathrel{\mathcal R}(\rho\mapsto\delta_n)\) in the positive branch. For \(v\mathrel{\mathcal R}f\) at an endomap type, bottom and the application clause imply by induction
\((v_{\id})^j(\bot)\mathrel{\mathcal R}[\rho\mapsto f(\rho)^j(\bot)]\); directed closure yields the fixed-point clause. Take \(\Gamma=\Xi\), \(\eta_x=r(x)\). Then \(f_\eta=\id\) and
\[
 \mathcal B(M)=q_\nu(\den M^V((r(x))_{x\in\Xi})),\qquad d(\mathcal B(M))=\den M.
\]

\emph{Effective reader.} A ground realizer is a partial recursive node reader. An arrow realizer returns a code for a result realizer on input an injection and a legal argument realizer. Weakening, \(r,q,B\) and the recursion-free source clauses above are uniform operations on these codes: renaming changes level indices, ground constructors dispatch on addresses, and abstraction returns a program parameterized by the saved environment and supplied injection. Generating a child-reader code defers all calls to that reader. Structural induction on recursion-free terms therefore gives total code production on legal inputs; queries to missing ground labels may diverge.

For \(n\ge0\) approximate subterms recursively and put \((\mathsf{fix}\,F)^{[n]}=(F^{[n]})^n(\bot)\), with \(\bot\) implemented by the empty reader at ground type and a constant bottom realizer at each arrow type. In either interpretation the approximants increase. For \(F_n\uparrow F\), continuity of evaluation and induction on \(j\) give \(F^j(\bot)=\sup_n F_n^j(\bot)\); monotonicity gives \(F_n^j(\bot)\le F_m^m(\bot)\) for \(m\ge\max(n,j)\). Hence
\[
 \operatorname{lfp}F=\sup_{j,n}F_n^j(\bot)=\sup_n F_n^n(\bot),\qquad
 \mathcal B(M)=\sup_n\mathcal B(M^{[n]}).
\]
The second equality uses term induction and continuity of \(q\). At any requested address dovetail the approximant readers and return the first available label. The labelled prefix is compact, so a label appears exactly when the limit tree contains it, and all successful readers agree. Finally, by the procedure-tree grammar each new binder type is an argument type of the root result or of an in-scope head. Induction on addresses therefore puts all binder types in the external subtype closure, independently of the internal types used to compute the normalized tree.
\end{proof}

For deterministic PCF, Abramsky, Jagadeesan and Malacaria give
a type-indexed PCF term realizing each recursive strategy from its
index up to observational equivalence
\cite[Theorem~5.1]{ajm00}, and Sazonov gives a typed PCF functional
enumerating the computable sequential functionals
\cite[Theorem~7.2]{saz07}. The interpreter here realizes a reader
for a tree with fair nodes, with equality on all external Scott inputs.

\begin{lemma}[One finite typed interpreter]
\label{ppcf:l4:tree-interpreter}
From the reader of a promised legal effective tree
$t\in P_{\Gamma,\tau}$ one can uniformly produce a finite term
$\Gamma\vdash M_t:\tau$ satisfying $\den{M_t}=d(t)$ on all
$D_\Gamma$.  No effective name for an external higher-type value is
used by the generated program.
\end{lemma}
\begin{proof}
\emph{Finite source code.} Fix a tree reader \(e\) and the finite subtype closure \(S=\{\theta_1,\ldots,\theta_s\}\) of \(\Gamma,\tau\). Use one table \(\eta_\theta:\iota\to\theta\) per \(\theta\in S\). At numeral levels define
\[
 \mathsf{upd}_\theta(\eta,i,z)=\lambda t.\mathsf{let}\ n=t\ \mathsf{in}\ \mathsf{ifEq}(n,i,z,\eta\,n),\qquad
 \mathsf{upd}_\theta(\eta,i,z)(\underline j)=
 \begin{cases}z&j=i,\\ \eta(\underline j)&j\ne i.\end{cases}
\]
The second formula is a denotational identity for numeral inputs, including arbitrary values of \(z\) at higher types. Initialize from bottom tables by successive updates at free-variable levels. Write \(\operatorname{ext}(\eta,l,\vec z)\) for the updates installing \(z_1,\ldots,z_k\) at fresh levels \(l,\ldots,l+k-1\). Set
\[
\begin{aligned}
 R&=\iota\to\iota\to(\iota\to\theta_1)\to\cdots\to(\iota\to\theta_s)\to\iota,\\
 V_\sigma[u](c,l,\eta)
  &=\lambda z_1^{\sigma_1}\cdots z_k^{\sigma_k}.
         u\,c\,(l+k)\,\operatorname{ext}(\eta,l,\vec z),
 \qquad \sigma=\sigma_1\to\cdots\to\sigma_k\to\iota.
\end{aligned}
\]
Here \(u:R\) and the tuple of tables denotes \(s\) curried arguments. Every \(\sigma_j\in S\); the update keeps the type \(\iota\to\sigma_j\) of its table. Thus \(u\) always has type \(R\), every saturated recursive call has result type \(\iota\), and \(V_\sigma[u]\) has result type \(\sigma\). Auxiliary type \(R\) never occurs as a tree binder.

For each ground-body address \(c\) compute its list \(L(c)\) from its ancestor labels, starting with \(L(\circ)=\Gamma,\operatorname{args}(\tau)\). For fair children and answer continuations put \(L(c')=L(c)\). At a case head level \(i\) with \(L(c)_i=\sigma_1\to\cdots\to\sigma_k\to\iota\), set
\[
 L(c[p_j])=L(c),\operatorname{args}(\sigma_j)\quad(1\le j\le k).
\]
Induction on \(|c|\) identifies \(L(c)\) with the local typing context. The enriched partial reader \(e'\) replaces \(\mathrm{case}_i\) at \(c\) by \(\mathrm{case}(L(c)_i,i)\). All ancestor reads terminate at a present address; an invalid slot or a missing label yields divergence. Computing \(e'\) needs only \(e\) and the external typing judgement, independently of \(u\).

Let \(C(c')=u\,c'\,l\,\eta\), and for a case of the displayed signature let \(Z_j=V_{\sigma_j}[u](c[p_j],l,\eta)\). The following equations specify \(\Phi_e:R\to R\) after a strict read of \(e'(c)\):
\[
 \Phi_e(u)\,c\,l\,\eta=
 \begin{cases}
  \underline m,& e'(c)=\mathrm{num}(m),\\
  C(c0)\oplus_{1/2}C(c1),&e'(c)=\mathrm{fair},\\
  \mathsf{let}\ n=(\eta_\theta\,\underline i)\,Z_1\cdots Z_k\
              \mathsf{in}\ C(c[n]),&e'(c)=\mathrm{case}(\theta,i),\\
  \Omega_\iota,&e'(c)\text{ undefined}.
 \end{cases}
\]
The undefined clause specifies divergence of strict reading. The signature dispatch is finite since \(\theta\in S\); finite tags, address extension, arithmetic and \(e'\) are deterministic ground computations. Set \(U_e=\mathsf{fix}_R\Phi_e\). If \(\eta^\Gamma\) installs the free variables, the generated term is \(M_t=V_\tau[U_e](\circ,|\Gamma|,\eta^\Gamma)\).

\emph{Semantic invariant.} Put \(U_n=\den{\Phi_e}^{\,n}(\bot_R)\), and write
\(\eta\Vdash_L\rho\iff(\forall i<|L|)\ \eta_{L_i}(\delta_i)=\rho_i\).
Lookup is tested at numeral level codes, while the entries \(\rho_i\)
can be arbitrary semantic values. The strict binding at a case node
evaluates its head application once and passes the returned numeral to
the deterministic address computation. The update identities imply
\(\eta\Vdash_L\rho\Rightarrow\operatorname{ext}(\eta,|L|,\vec b)\Vdash_{L,\vec\sigma}(\rho,\vec b)\) for all typed values \(\vec b\). Let \(t_c|n\) retain at most \(n\) ground constructors on every path from \(c\), including paths into parameter bodies. We prove by induction on \(n\) that, simultaneously for every reachable ground slot \(c\),
\[
 \eta\Vdash_{L(c)}\rho\ \Longrightarrow\
 U_n(\delta_c)(\delta_{|L(c)|})(\eta)=d(t_c|n)(\rho).
\]
The zero stage gives \(0=0\). At stage \(n+1\), an absent label gives zero and a numeral \(m\) gives \(\delta_m\). At a fair node the induction hypothesis at \(c0,c1\) gives \((d(t_{c0}|n)(\rho)+d(t_{c1}|n)(\rho))/2\). At a case node, for each argument procedure \(p_j\) and each tuple \(\vec b\) of its formal arguments, the extension identity gives
\[
 \den{V_{\sigma_j}[U_n](c[p_j],l,\eta)}(\vec b)
       =d(t_{c[p_j]}|n)(\rho,\vec b),\qquad l=|L(c)|.
\]
Here the notation on the left evaluates the finite macro with \(u\) interpreted by \(U_n\). Currying identifies this parameter with \(d(p_j|n)(\rho)\). Therefore, with \(z=\rho_i(d(p_1|n)(\rho))\cdots(d(p_k|n)(\rho))\), strict ground binding gives
\[
 U_{n+1}(\delta_c)(\delta_l)(\eta)
  =\sum_m z(m)\,U_n(\delta_{c[m]})(\delta_l)(\eta)
  =\sum_m z(m)\,d(t_{c[m]}|n)(\rho)=d(t_c|(n+1))(\rho).
\]
Every finite restriction is contained in some constructor cut. Thus \(\sup_n t_c|n=t_c\). Since \(\den{U_e}=\sup_n U_n\), continuity of \(d\), root installation and currying give \(\den{M_t}=d(t)\) on every \(\rho\in D_\Gamma\).
\end{proof}

\begin{remark}[The three approximation indices]
\label{ppcf:l4:three-approximations}
The source index \(n\) bounds fixed-point unfoldings in
Lemma~\ref{ppcf:l4:normalization}. The interpreter index \(k\) bounds
ground constructors on a path in Lemma~\ref{ppcf:l4:tree-interpreter}.
The profile index \(d\) in \eqref{ppcf:eff:profile-interpretation}
counts nested procedure bodies. Successive queries within a body
consume constructors while leaving its body budget unchanged.
Every finite tree restriction has finite constructor depth and
crosses finitely many body boundaries, so both tree truncations
have the whole tree as supremum.

\end{remark}

\subsection{Allocation and realization of profiles}\label{app:profile-realization}
For a fixed local history the procedure may either return a label
or pose a query. After a query the environment chooses an answer.
The following lemma allocates events for all these alternatives from
unconditional weights. It uses the nested allocation method for
ordinary binary-tree semimeasures
\cite[Section~5.1, proof of Theorem~76]{suv17}, with an extra rule
for copying a query event to each possible answer.

\begin{lemma}[Effective allocation with answer branches]
\label{ppcf:eff:allocation}
Let an effectively presented countably branching rooted tree have
uniformly left-c.e. node weights \(w_v\in[0,1]\), with root weight one.
At a choice node the sum of the child weights is at most the parent
weight. At an answer node every child has the parent weight.
There are uniformly effectively open events \(E_v\subseteq 2^\N\)
of fair-bit measure \(w_v\), nested along each edge. The root event
is the whole space, choice siblings have disjoint events, and each
answer child has its parent's event.
\end{lemma}
\begin{proof}
Let \(\lambda\) be fair-bit measure. Choose uniform dyadics \(t_{v,s}\uparrow w_v\) and a computable increasing finite prefix-closed exhaustion of the nodes. Construct increasing clopen sets \(C_{v,s}\), taking \(C_{\mathrm{root},s}=2^\N\) and the empty set at inactive nodes. At stage \(s\) process parents before children. At an answer parent \(p\) assign \(C_{v,s}=C_{p,s}\) to each active child. At a choice parent process the active children in a fixed order. For the current child \(v\), take the current sets of already updated or retained children \(C_u\) and put
\[
 D=C_{p,s}\setminus\bigcup_{u\text{ child of }p}C_u,\qquad
 \delta=\min\{t_{v,s}-\lambda C_v,\ \lambda D\}.
\]
Choose a dyadic mesh refining the finite cylinder description of \(D\) and the denominator of \(\delta\). Add the first \(2^m\delta\) mesh cylinders of length \(m\) in \(D\) to \(C_v\). Induction on updates gives \(\lambda C_v\le t_{v,s}\) for choice children, hence \(\delta\ge0\); all active children remain nested inside \(C_{p,s}\) and choice siblings remain disjoint. All comparisons at this stage are between dyadic rationals obtained
from the finite clopen descriptions and the current lower bounds.

Set \(E_v=\bigcup_s C_{v,s}\). We prove \(\lambda E_v=w_v\) by induction on depth. The root identity is immediate from its definition. For an answer child, eventual activity gives \(E_v=E_p\) and \(w_v=w_p\). For a choice child set \(P_s=\lambda C_{p,s}\), \(S_s=\sum_{u\ne v}\lambda C_u\) immediately before its update. Every sibling receives at most its target, so \(S_s\le\sum_{u\ne v}w_u\le w_p-w_v\). For every active stage,
\[
 \min\{t_{v,s},\max(0,P_s-w_p+w_v)\}
 \ \le\ \lambda C_{v,s}=\min\{t_{v,s},P_s-S_s\}\ \le\ w_v .
\]
The two outer bounds converge to \(w_v\) because \(P_s\uparrow w_p\) by the depth induction hypothesis. Continuity from below gives \(\lambda E_v=w_v\). Nesting and sibling disjointness pass to the increasing unions, and the clopen enumeration makes each \(E_v\) uniformly effectively open.
\end{proof}

\smallskip

\begin{proof}[Proof of Theorem~\ref{ppcf:eff:profile-realization}]
\emph{Path expansion.} At a local body address \(u\), let \(\Pi_{u,h,o}\) be the set of finite paths to a first return of label \(o=(m,j)\) with answer history \(h=((q_t,n_t))_{t=1}^l\). Such a path traverses fair edges and answer continuations; parameter subtrees are interpreted separately. Write \(\beta(p)\) for its word of private fair bits. Suppose each query \((u,v,q)\) on such a path has fixed parameter subtrees indexed by \((u,v,q,l')\), and fix a family \(F\in\mathcal K\) interpreting those bodies. Define
\[
 a_{u,h,o}=\sum_{p\in\Pi_{u,h,o}}2^{-|\beta(p)|},\qquad
 W_F(p,\rho)=2^{-|\beta(p)|}K^F_{u,h}(\rho).
\]
For fixed \(F\) and \(\rho\), each fair edge multiplies its prefix weight by \(1/2\), and each answer edge \((q,n)\) after prefix \(v\) multiplies it by \(Q^F_{u,v,q}(\rho)(n)\). Numeral leaves have residual weight one and absent labels zero. Induction on a main-path depth bound, followed by monotone convergence, gives the local output at \(m\):
\[
 \sum_{h,j}\sum_{p\in\Pi_{u,h,(m,j)}}W_F(p,\rho)
 =\sum_{h,j}a_{u,h,(m,j)}K^F_{u,h}(\rho)=\mathcal L(a,F)_u(\rho)(m).
\]
The head and parameter subtrees are fixed by \((u,v,q)\), so every summand over the same \(h\) has the same answer factor. Now cut the tree at parameter-body boundaries: retain no local body at depth \(0\); at depth \(d+1\) retain the entire current main body with all parameter bodies cut at depth \(d\). Write \(F^{[d]}\) for the resulting body interpretations at all addresses. For extraction from a single tree use empty bodies at unused addresses; for realization from a profile use the generated body at every address, whether reachable from the root or not. The expansion implies
\[
 F^{[0]}=\bot,\qquad F^{[d+1]}=\mathcal L(a,F^{[d]}),\qquad
 \sup_dF^{[d]}=F_a.
\]
Every finite tree restriction crosses only finitely many parameter boundaries. Thus the increasing cuts exhaust the original tree, and the root denotation after currying is \(\Psi_{\Gamma,\tau}(a)\).

\emph{Extraction.} Given \(\Gamma\vdash M:\tau\), compute \(t=\mathcal B(M)\) by Lemma~\ref{ppcf:l4:normalization}. Label every case and numeral occurrence by a code for its finite address in \(t\). In particular \(q=(i,j)\) records a head level and a case address, which determine each parameter subtree. Enumerate the finite paths \(p\in\Pi_{u,h,o}\) by dovetailing the finitely many reader tests along each candidate path, enumerating each candidate once. For each proposed local body address \(u\), compute a partial locator
\(L(u)\) in \(t\), starting with the root body. Given \(L(u)\) and a
child \((u,h,(i,j),l)\), decode \(j\) as a tree address \(c\).
Require that the segment from \(L(u)\) to \(c\) uses only fair and
answer edges. Read its finitely many labels; each answer edge at an
ancestor case contributes that case's tagged query and its answer.
Require that the resulting list be exactly \(h\), that \(c\) have
head \(i\), and that \(l\) be a parameter slot of that head.
Only then set \(L(u,h,(i,j),l)=c[p_l]\). A missing label or failed
test leaves the locator undefined. The recursion is on the length
of the profile address, so the locator is uniformly partial recursive.
Enumerating terminal paths only after finding \(L(u)\) gives zero
entries at unused addresses and uniformly left-c.e. entries elsewhere. For a finite compatible set \(S\) of local coordinates extend its prescriptions to a deterministic answer strategy. Distinct paths contributing to \(S\) yield disjoint cylinders: the strategy and a stream determine every edge up to the first return. Consequently
\[
 \sum_{(h,o)\in S}a_{u,h,o}
 =\lambda\!\left(\mathop{\dot\bigcup}_{(h,o)\in S}\
                     \mathop{\dot\bigcup}_{p\in\Pi_{u,h,o}}[\beta(p)]\right)\le1,
\]
where \(\lambda\) is fair-bit measure. The expansion gives \(a\in T_{\Gamma,\tau}^{\rm eff}\) and \(\Psi_{\Gamma,\tau}(a)=d(t)=\den M\).

\emph{Realization.} Start from an index for a legal effective \(a\). Compute \(b_h,r_{h,q}\) at each \(u\) by Lemma~\ref{ppcf:eff:capacity}. At the history node of weight \(b_h\) give the terminal children weights \(a_{u,h,o}\) and the query children weights \(r_{h,q}\). Under each query put an answer child for every \(n\), of weight \(r_{h,q}\). Equation~\eqref{ppcf:eff:query-budget} verifies the hypotheses of Lemma~\ref{ppcf:eff:allocation}. Denote the resulting terminal and query events by \(E_{u,h,o}\) and \(E_{u,h,q}\), respectively (with terminal and query tags distinguished).

At address \(u\) use states \((h,\alpha,s)\), where \(\alpha\) is the word already read from the private stream and \(s\) the local enumeration stage. The initial state is \((\epsilon,\epsilon,0)\). Let \(D_{u,h,s}(\alpha)\) be the set of child tags for which a cylinder word enumerated by stage \(s\) is a prefix of \(\alpha\). Sibling disjointness gives \(|D_{u,h,s}(\alpha)|\le1\). Generate the local ground tree by the following recursion, with \(T_u(h,\alpha,s)\) denoting its body at the current state:
\[
\begin{array}{ll}
 D=\varnothing &\mathsf{fair}\big(T_u(h,\alpha0,s+1),T_u(h,\alpha1,s+1)\big),\\
 D=\{\mathrm{return}(m,j)\} &\underline m,\\
 D=\{\mathrm{query}(q)\},\ q=(i,j)&
 \mathsf{case}_i\big((p_l)_l;(T_u(h(q,n),\alpha,0))_n\big).
\end{array}
\]
The procedure \(p_l\) binds \(\operatorname{args}(\sigma_l)\) in the captured environment and starts its own body at \(T_{(u,h,q,l)}(\epsilon,\epsilon,0)\). The answer continuation retains the entire word \(\alpha\), including bits read beyond a successful certificate. In particular, occurrences with the same query tag use the same
curried argument in the captured environment, independently of the
parent's private prefix. Dovetail the tagged cylinder enumerations
over all children so that each stage emits a finite list.
Computing \(D\) tests only the prefixes on the list through stage
\(s\). Simulating the displayed clauses along a finite address therefore produces a uniform partial recursive reader, with the ordinary type check on child slots.

Fix \(u,h,o\) and a strategy extending \(h\). Returning with \((h,o)\) implies membership in \(E_{u,h,o}\) by the successful cylinder test. Conversely let a stream lie in \(E_{u,h,o}\). Nesting gives its membership in the query event at each preceding prefix of \(h\); disjointness rules out every wrong tag. A cylinder certificate \(\gamma\) enumerated by stage \(t\) is detected by local stage \(\max(t,|\gamma|)\) if recognition has not occurred earlier, since each unsuccessful stage consumes one bit. Induction along \(h\) gives a finite path ending at \(o\). Therefore
\[
 E_{u,h,o}=\mathop{\dot\bigcup}_{p\in\Pi_{u,h,o}}[\beta(p)],\qquad
 \sum_{p\in\Pi_{u,h,o}}2^{-|\beta(p)|}=\lambda E_{u,h,o}=a_{u,h,o}.
\]
Here the extraction tags on the generated tree are the tags of the displayed recursion; one tag can occur after several private prefixes, but its argument subtrees depend only on \((u,h,q,l)\). Thus the hypotheses of the path expansion hold. Parameter-boundary induction yields \(d(t)=\Psi_{\Gamma,\tau}(a)\) on the full environment domain. Lemma~\ref{ppcf:l4:tree-interpreter} now computes \(M_t\) with \(\den{M_t}=d(t)\). Each operation on the term or profile index is uniform in \((\Gamma,\tau)\).
\end{proof}

\begingroup
\small
\setlength{\bibsep}{1.7pt plus .5pt minus .5pt}

\endgroup
\end{document}